\documentclass[pdflatex,sn-nature]{sn-jnl}

\usepackage{graphicx}
\graphicspath{{./figs/}}
\usepackage{amsmath,amssymb}
\usepackage{booktabs}
\usepackage{tabularx}
\usepackage{microtype}
\usepackage{placeins}
\usepackage{si-navigation}
\usepackage{tikz}
\usetikzlibrary{arrows.meta,positioning}
\setcitestyle{super,open={},close={}}

\makeatletter
\renewcommand{\figurecaptionfont}{\reset@font\fontfamily{\rmdefault}\fontsize{11}{13}\selectfont}
\makeatother

\begin{document}

\title{Automatic adjoints from a differentiable general circulation model enable global 4D-Var assimilation}

\author[1]{\fnm{Sencan} \sur{Sun}} 
\author[1]{\fnm{Hongkai} \sur{Guo}} 
\author[1]{\fnm{Wenhao} \sur{Dong}} 
\author*[1]{\fnm{Yanluan} \sur{Lin}}\email{yanluan@tsinghua.edu.cn} 

\affil[1]{\orgdiv{Ministry of Education Key Laboratory for Earth System Modeling, Department of Earth System Science}, \orgname{Tsinghua University}, \orgaddress{\city{Beijing}, \postcode{100084}, \country{China}}}

\abstract{
Forecasting and state estimation are two halves of one problem: a model that predicts the future should also be able to infer its state from observations. Four-dimensional variational data assimilation (4D-Var), the backbone of leading operational forecasting systems, embodies this ideal, but depends on a hand-coded adjoint model that must be re-derived whenever the model dynamics and physics representation change. Here we present PlaSTiC, a physics-based general circulation model in PyTorch that is differentiable end to end: a spectral dynamical core coupled to surface-flux, turbulence, radiation, convection, land and ocean components, with its adjoint generated automatically by reverse-mode differentiation rather than derived by hand. In a six-month global observing-system simulation experiment, PlaSTiC 4D-Var outperformed two widely used methods, 4D-LETKF and 3D-FGAT, reducing analysis RMSE by 9.1-15.2\% and 2.9-55.1\% for key atmospheric variables, respectively. It also reconstructed diverse high-impact weather systems more faithfully than either alternative, and single-observation experiments yielded flow-dependent, dynamically coherent increments. These gains carried directly into forecasts, where PlaSTiC 4D-Var sustained lower biases than both established methods at every lead time. Differentiable programming thus facilitates the automatic generation of adjoint models, making 4D-Var easier to develop and maintain.
}

\maketitle

\section{Introduction}

Accurate numerical weather prediction begins with an optimal estimate of the global state at initialization, and modern climate reanalyses assemble decades-long sequences of such analyses\cite{bauer2015,hersbach2020,carrassi2018}.
Among assimilation methods, four-dimensional variational data assimilation (4D-Var) has proved the most influential: it fits a model trajectory to observations at their measurement times, using the model as a dynamical constraint that implicitly propagates background-error covariances\cite{ledimet1986,talagrand1987,courtier1994}.
Made tractable by its incremental formulation\cite{courtier1994}, 4D-Var became a cornerstone of operational forecasting at major centers, such as the European Centre for Medium-Range Weather Forecasts (ECMWF), and underpins reanalyses such as ERA5\cite{rabier2000,hersbach2020}.

Despite its operational impact, 4D-Var carries a formidable barrier: evaluating the gradient of the assimilation objective $J$ with respect to the initial state, $\nabla_{\mathbf{x}_0} J$, requires the adjoint of the linearized forecast model to propagate observation sensitivities backward along the nonlinear trajectory.
Historically, operational centres have had to hand-code, validate and maintain separate tangent-linear and adjoint codebases\cite{zou2001}.
It is reasonable to expect that the fidelity of the linearized physics plays a critical role in determining analysis quality\cite{courtier1994,rabier2000}.
At ECMWF, adding linearized moist physics, radiation and improved vertical diffusion markedly improved wind and precipitation forecasts in cycling experiments\cite{mahfouf2000}.
However, even a single component of the forward model, such as the semi-Lagrangian scheme, can take several person-years to adjoin\cite{wedi2015}.
What's more, whenever the forward model is upgraded (which happens frequently in operational practice), its tangent-linear and adjoint counterparts must be manually rewritten and re-verified in lockstep, creating a persistent trade-off between completeness and maintainability (Supplementary Fig.~\ref{si:fig:adjoint-target}).

To obtain $\nabla_{\mathbf{x}_0} J$ without hand-coding and maintaining separate tangent-linear and adjoint models, several strategies have been explored.
Source-to-source algorithmic differentiation compilers, such as TAMC/TAF\cite{giering1998} and Tapenade\cite{hascoet2013}, automatically transform legacy Fortran forward code into adjoint routines, enabling multi-decadal global ocean state estimation\cite{heimbach2005,forget2015} and assisting adjoint generation for regional weather models such as WRFPLUS\cite{zhang2013}, yet they still produce a separate auxiliary codebase that requires manual directives and human intervention.

Meanwhile, reverse-mode automatic differentiation (AD) frameworks, built and heavily optimized for training neural networks, offer a single-codebase alternative\cite{baydin2018}.
By decomposing a forward computation into elementary operations and applying the chain rule in reverse, AD propagates sensitivities from a scalar objective back to its inputs; for a time-stepping forecast, this backward pass is precisely the adjoint integration along the trajectory\cite{gelbrecht2023,shen2023}.
Initial applications of native reverse-mode AD have largely differentiated data-driven or hybrid neural weather models, including FengWu-4DVar\cite{xiao2024}, FuXi-En4DVar\cite{li2024} and 4D-Var\cite{hakim2026} with the hybrid NeuralGCM\cite{kochkov2024}.
Although fast, neural adjoints face structural limitations in interpretability, generalization and extensibility.
Because pure data-driven models entangle dynamics and physics in black-box weights---and even hybrid models encapsulate subgrid physics in learned networks---sensitivities cannot be fully attributed to specific physical mechanisms or regularized selectively at the equation level; indeed, tangent-linear and adjoint tests of both GraphCast\cite{lam2023} and NeuralGCM expose overly localized sensitivities and spurious vertical noise relative to physics-based models\cite{tian2026}.
Extending learned components to out-of-distribution regimes, new prognostic variables or coupled Earth-system modules likewise requires generating fresh training data from legacy reanalyses and retraining.
To retain physical transparency, the community has recently begun developing differentiable physics-based atmospheric models and couplers---including the JAX Circulation Model (JCM)\cite{davenport2026}, the regional WRF-JAX\cite{yuan2026}, the Jax-esm coupler\cite{hsu2026} and Enzyme-enabled Julia models such as SpeedyWeather.jl\cite{klower2024,moses2026}---to support gradient-based sensitivity analysis, parameter calibration and uncertainty quantification\cite{gelbrecht2023,shen2023}.
However, this field remains nascent: although native-AD 4D-Var has been tested on idealized toy models such as Lorenz--96 and quasi-geostrophic dynamics\cite{solvik2025}, a mature, physics-based GCM has not yet been demonstrated as the adjoint for sustained global 4D-Var.

\begin{figure}[!htbp]
\centering
\includegraphics[width=\linewidth,height=\textheight,keepaspectratio]{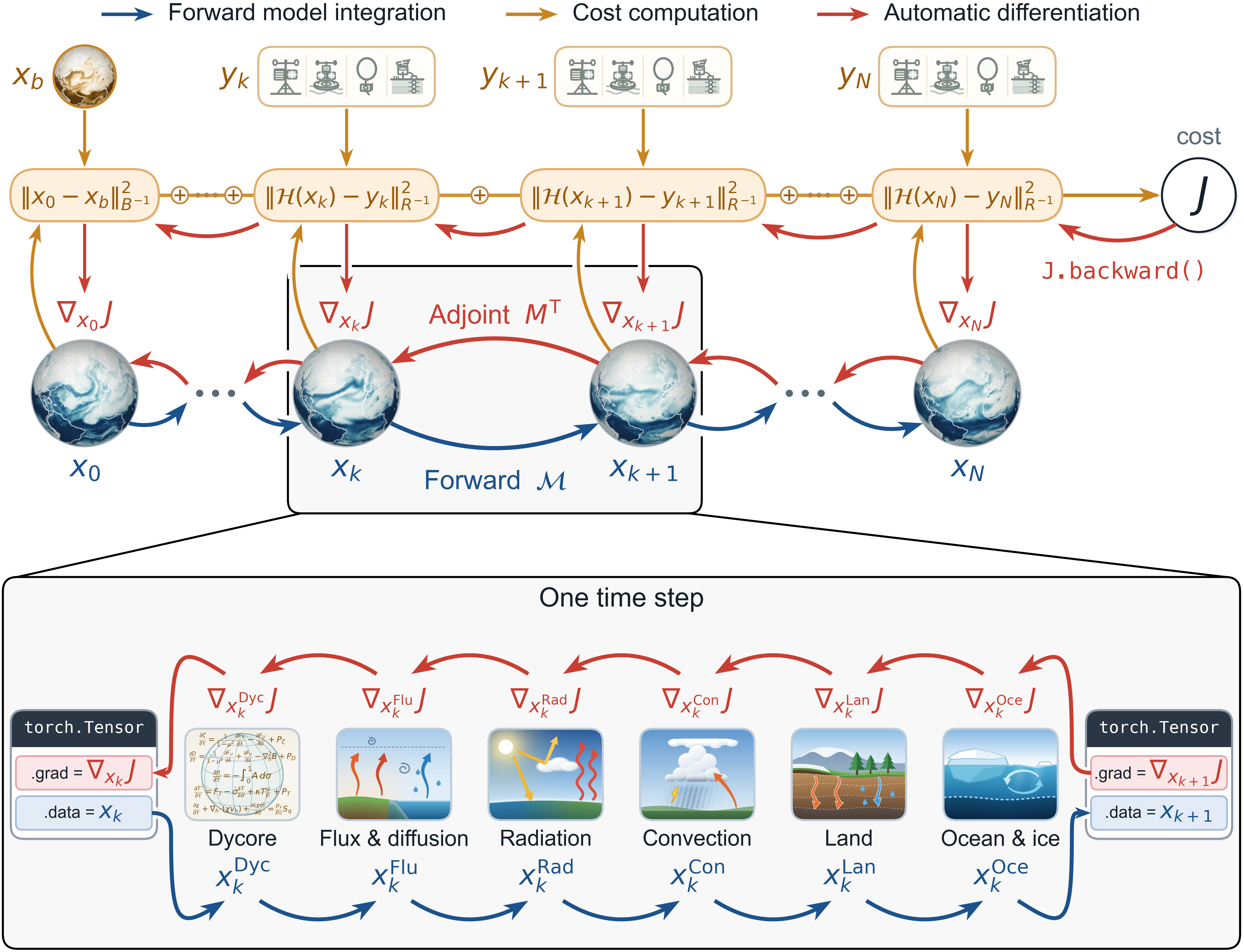}
\caption{\textbf{Automatic differentiation of PlaSTiC for 4D-Var data assimilation.}
Top: over each assimilation window, the forward integration $\mathcal{M}$ advances the initial state $\mathbf{x}_0$ across successive observation times to evaluate the background and observation cost terms ($J$).
Calling reverse-mode automatic differentiation (\texttt{J.backward()}) propagates observation sensitivities backward through the model steps as the adjoint $\mathbf{M}^\top$, yielding the initial-state gradient $\nabla_{\mathbf{x}_0} J$ for optimization.
Bottom: within one time step, forward states and reverse gradients flow through six explicit differentiable modules.}
\label{fig:workflow}
\end{figure}

Here we introduce PlaSTiC, a differentiable physics-based GCM in PyTorch\cite{paszke2019}, and use its native reverse-mode AD to cycle global 4D-Var at T170 spectral truncation ($256\times 512$ Gaussian grid, 37 vertical levels; Fig.~\ref{fig:workflow}).
Within a single codebase, PlaSTiC couples a primitive-equation spectral dynamical core and explicit parametrizations for surface fluxes, turbulence, radiation and convection to interactive land, sea-ice and ocean components, directly supplying $\nabla_{\mathbf{x}_0} J$ without separate adjoint software.
Our tangent-linear and adjoint implementations pass the classical Taylor and inner-product consistency tests (Supplementary Section~\ref{si:sec:tlm-adjoint}).
We evaluate PlaSTiC 4D-Var in a six-month global observing-system simulation experiment (OSSE)\cite{hoffman2016}, in which an unperturbed PlaSTiC trajectory serves as the reference truth, noisy synthetic observations are generated at real-world station locations (land surface meteorological stations, ocean buoys, radiosondes and soil-temperature sites; Supplementary Fig.~\ref{si:fig:observation-network}), and these observations are assimilated across consecutive 6~h assimilation windows under added structured model error (see Methods~\ref{sec:structured-model-error}).
We benchmark PlaSTiC 4D-Var against two widely-used methods: a four-dimensional local ensemble transform Kalman filter (4D-LETKF)\cite{hunt2007} and three-dimensional variational assimilation with first guess at appropriate time (3D-FGAT)\cite{fisher2001,lawless2010}.
Across all windows, reverse-mode AD reliably supplies descent gradients that reduce the assimilation cost, yielding lower window-end error than two alternatives across all core atmospheric variables.
Beyond bulk metrics, PlaSTiC 4D-Var more faithfully reconstructs synoptic extremes such as a North Pacific atmospheric river and, in single-observation tests, generates physically coherent, flow-dependent upstream increments that advect cleanly onto late-window observations.
These gains also carried directly into forecasts: PlaSTiC 4D-Var consistently outperformed two alternatives, showing that better analyses translate into better forecasts.

\section{Results}

\subsection{Differentiable GCM enables stable 4D-Var cycling}

\begin{figure}[!htbp]
\centering
\includegraphics[width=\linewidth,height=\textheight,keepaspectratio]{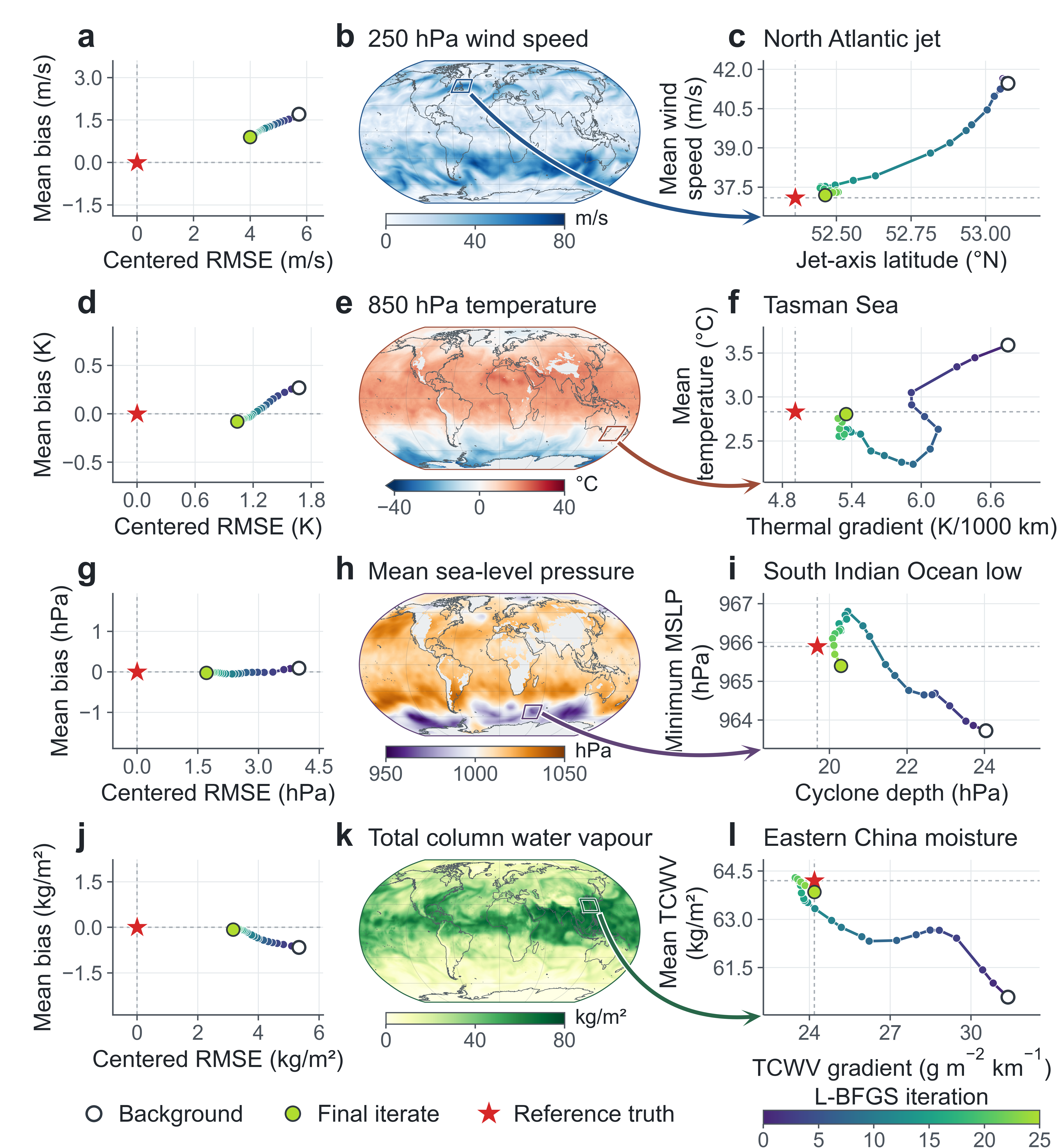}
\caption{\textbf{Automatic differentiation gradients drive 4D-Var optimization toward the reference truth.}
Trajectories of the 25 accepted L-BFGS iterates in Cycle~1 (00--06~UTC), each integrated to window end (06~UTC), for 250-hPa wind speed (\textbf{a}--\textbf{c}), 850-hPa temperature (\textbf{d}--\textbf{f}), MSLP (\textbf{g}--\textbf{i}) and TCWV (\textbf{j}--\textbf{l}).
Open circles, background (iteration~0); green circles, final iterate (iteration~25); red stars with dashed crosshairs, reference truth; colour, iteration index.
\textbf{a},\textbf{d},\textbf{g},\textbf{j}, Global area-weighted centred RMSE versus mean bias.
\textbf{b},\textbf{e},\textbf{h},\textbf{k}, Final-iterate global fields; boxes mark the regions shown in the right column; grey masks cells below model terrain at 850~hPa (\textbf{e}) or with terrain above 500~m (\textbf{h}).
\textbf{c},\textbf{f},\textbf{i},\textbf{l}, Regional synoptic trajectories (defined in Methods): jet-axis latitude versus mean 250-hPa wind speed for the North Atlantic jet (\textbf{c}), mean 850-hPa thermal gradient versus mean temperature for the Tasman Sea (\textbf{f}), cyclone depth versus minimum MSLP for the South Indian Ocean low (\textbf{i}), and mean TCWV gradient versus mean TCWV for eastern China (\textbf{l}).}
\label{fig:lbfgs-trajectory}
\end{figure}

4D-Var has no closed-form solution: the initial state is found by iteratively minimizing a cost function $J$, whose gradient $\nabla_{\mathbf{x}_{0}} J$ is supplied by the adjoint model. The quality of the analysis therefore rests on two factors, namely the fidelity of this gradient and the extent to which the minimization is carried out. We first examine a single assimilation window to test whether the AD gradient provides reliable information for correcting the initial state. Tracking the 25 accepted limited-memory Broyden--Fletcher--Goldfarb--Shanno (L-BFGS) iterates of Cycle~1 in physical state space shows that the reduction of the scalar cost translates into coherent convergence toward the reference truth (Fig.~\ref{fig:lbfgs-trajectory}). For 250-hPa wind speed, 850-hPa temperature, mean sea-level pressure (MSLP) and total column water vapour (TCWV), both the global centred RMSE and the global mean bias contract systematically from the perturbed background toward zero (Fig.~\ref{fig:lbfgs-trajectory}a,d,g,j), lowering the window-end global RMSE from $5.97$ to $4.10\;\text{m}\,\text{s}^{-1}$, $1.69$ to $1.04\;\text{K}$, $4.00$ to $1.71\;\text{hPa}$ and $5.37$ to $3.17\;\text{kg}\,\text{m}^{-2}$, respectively. The same behaviour is evident at the synoptic scale. In four illustrative regions highlighted on the final-iterate maps (Fig.~\ref{fig:lbfgs-trajectory}b,e,h,k), the AD gradients steer both bulk amplitudes and synoptic structure tightly onto the reference truth (Fig.~\ref{fig:lbfgs-trajectory}c,f,i,l): they weaken an overly strong North Atlantic jet and shift its axis equatorward, cool a warm 850-hPa anomaly while relaxing its excessive thermal gradient over the Tasman Sea, fill an over-deepened South Indian Ocean low by raising its minimum MSLP and reducing its cyclone depth, and restore column moisture while smoothing its overly steep horizontal gradient over eastern China.

\begin{figure}[!htbp]
\centering
\includegraphics[width=\linewidth,height=\textheight,keepaspectratio]{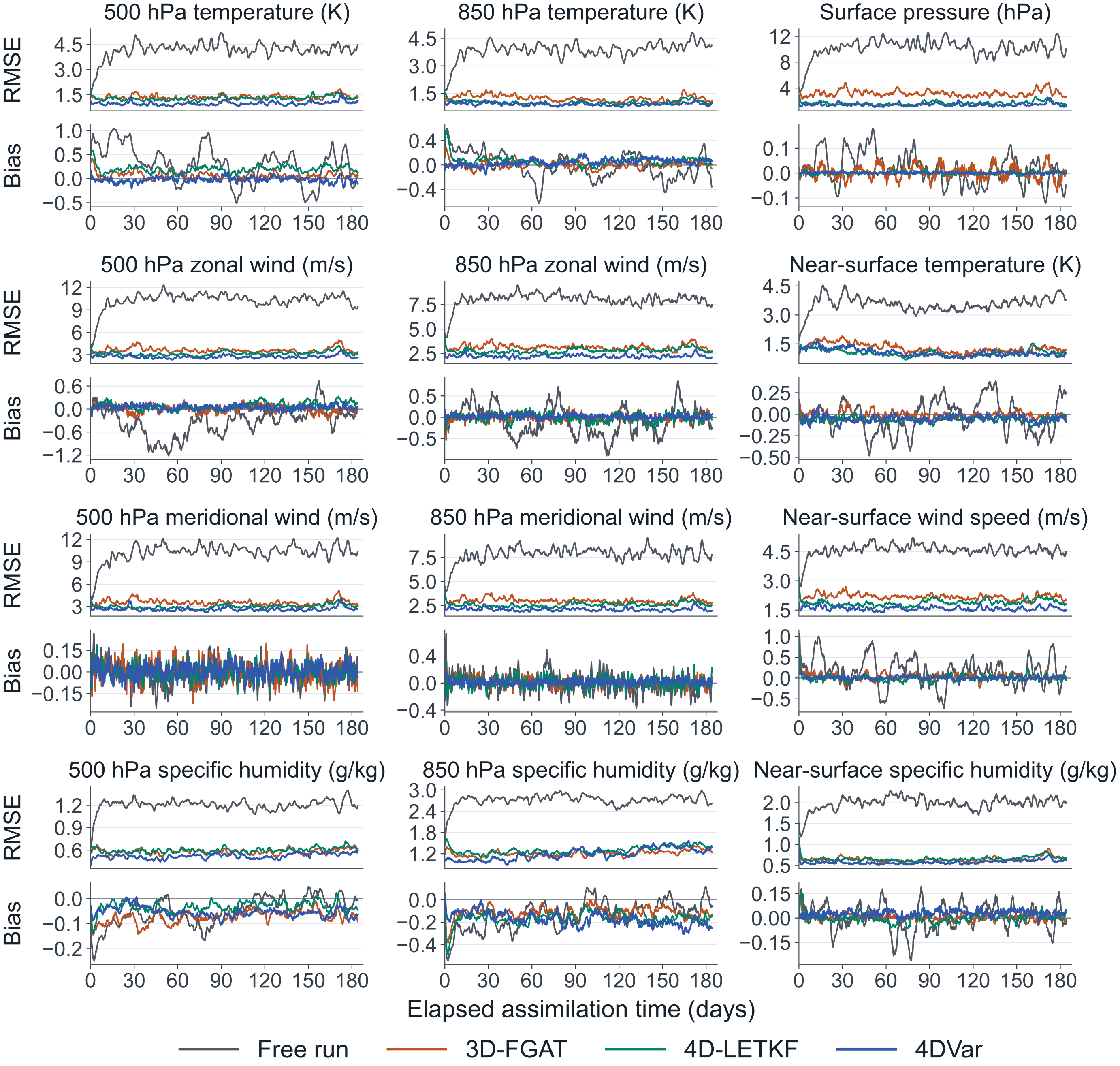}
\caption{\textbf{Assimilation errors across the whole cycling experiment.}
Area-weighted root-mean-square error (RMSE) and signed bias relative to the reference truth are shown across the 736 six-hour assimilation windows (184~days) for the free run, 3D-FGAT, 4D-LETKF and 4D-Var at 500 and 850~hPa and for surface and near-surface atmospheric fields (surface pressure, and lowest-model-level temperature, wind speed and specific humidity).
Pressure-level scores use the above-ground grid cells common to all methods.
Additional upper-tropospheric, column-integrated and non-atmospheric (ocean, sea-ice and land) variables are shown in Supplementary Fig.~\ref{si:fig:window-end-si}.
Animated GIFs of the individual variables are available at \url{https://drive.google.com/file/d/1giipRnFX9V28Nrfx4A2IaWmzMT-yCVvE/view?usp=sharing}.}
\label{fig:window-end}
\end{figure}

We next evaluated whether this behaviour persists under continuous cycling, running the stabilized AD-driven 4D-Var system (PlaSTiC 4D-Var) over six months (184~days, 736 six-hour windows; see Methods~\ref{sec:osse-design}) alongside a free run, 3D-FGAT and 4D-LETKF. 
PlaSTiC 4D-Var achieved a strict cost decrease in every window and the lowest pooled window-end error for every core atmospheric variable (Fig.~\ref{fig:window-end}). The free run drifted to pooled window-end errors of 3.773~K in temperature, $15.265\;\text{m}\,\text{s}^{-1}$ in vector wind, $1.525\;\text{g}\,\text{kg}^{-1}$ in specific humidity and 10.277~hPa in surface pressure, whereas 4D-Var constrained them to 0.947~K, $3.770\;\text{m}\,\text{s}^{-1}$, $0.675\;\text{g}\,\text{kg}^{-1}$ and 1.437~hPa (reductions of 74.9\%, 75.3\%, 55.7\% and 86.0\%). Relative to 3D-FGAT, 4D-Var lowered RMSE by 27.9\% in temperature, 26.8\% in wind, 2.9\% in specific humidity and 55.1\% in surface pressure, and was better in all 736 windows for temperature, wind and surface pressure and in 501/736 windows for specific humidity. Relative to 4D-LETKF, the reductions were 15.2\% in temperature (lower in 723/736 windows), 13.9\% in wind (715/736), 9.1\% in specific humidity (671/736) and 14.0\% in surface pressure (631/736). Across 500-hPa, 850-hPa and near-surface fields, 4D-Var maintained stable, near-zero biases in temperature, wind and surface pressure throughout the integration without long-term drift (Fig.~\ref{fig:window-end}), and comparable skill was sustained for other fields (Supplementary Fig.~\ref{si:fig:window-end-si}). 
However, for the non-atmospheric components (Supplementary Fig.~\ref{si:fig:window-end-si}), all three systems reduced drift relative to the free run, with 4D-Var matching or slightly outperforming both baselines for top-layer soil temperature, land skin temperature and sea-ice thickness, and ranking between them for sea-ice concentration.
For sea surface temperature (SST), 4D-Var reduced the pooled error by 36.6\% relative to the free run. Its SST error remained higher than in two alternatives, and a modest cold bias persisted.
We suppose that the adjoint propagates sensitivities from the atmospheric observation cost $J_o^{\mathrm{atm}}$ to the initial SST through air--sea fluxes.
The resulting cross-component gradient, $\partial J_o^{\mathrm{atm}}/\partial \mathrm{SST}_0$, may favour cooling increments that partly compensate for the imposed perturbations to tropospheric heating (See Methods~\ref{sec:structured-model-error}).
Reduced evaporation over cooler waters may in turn contribute to the modest dry bias in 850-hPa specific humidity later in the experiment (Fig.~\ref{fig:window-end}).

Finally, all experiments truncated the optimization at 25 iterations to limit computational cost, so we tested how much this truncation leaves unrealized. We extended the optimization to line-search termination in three representative windows: cold-start spin-up (Day~1, Cycle~1), explosive cyclogenesis (Day~15, Cycle~60) and mature cycling (Day~28, Cycle~111) (Supplementary Fig.~\ref{si:fig:convergence}). In all three regimes, $J$ continued to decrease smoothly as the observation term $J_o$ approached the unit-observation-noise floor (0.5), while the background penalty $J_b$ grew gradually to regularize the control increment (Supplementary Fig.~\ref{si:fig:convergence}a--c). In Cycle~1, $J$ fell from 4.271 to 0.764 at iteration~25 and to 0.725 at termination (62 accepted steps); in Cycle~60, from 0.686 to 0.560 and 0.550 (60 steps); and in Cycle~111, from 0.654 to 0.551 and 0.543 (54 steps). The 25-iteration budget thus captured 98.9\%, 93.2\% and 93.3\% of the total achievable cost reduction, indicating that the reported skill is a conservative estimate that further iterations would continue to improve.

\subsection{Analysis error tracks observing-network density}

A fundamental diagnostic of a sound data assimilation system is that analysis error mirrors the observing network, remaining tightly constrained near observations and growing systematically with distance into data-sparse regions.
Global maps of column-averaged temperature RMSE confirm this behaviour in PlaSTiC 4D-Var (Supplementary Fig.~\ref{si:fig:distance}a--c).
Errors are smallest over densely instrumented continents and buoy-sampled mid-latitude basins (pooled land RMSE of 0.700~K versus 1.052~K in 4D-LETKF and 1.137~K in 3D-FGAT) and largest across data-void oceans, peaking over the Southern Ocean storm tracks where sparse observations coincide with rapid baroclinic growth.
Across the global oceans, 4D-Var still achieves the lowest pooled error in temperature (1.030~K versus 1.142~K in 4D-LETKF and 1.379~K in 3D-FGAT) as well as in wind, specific humidity and surface pressure. Stratifying column temperature RMSE by distance to the nearest assimilated site makes this error--distance scaling explicit (Supplementary Fig.~\ref{si:fig:distance}d).
The same distance stratification is applied to horizontal wind speed, surface pressure and 500-hPa geopotential height also (Supplementary Figs.~\ref{si:fig:distance-wind}--\ref{si:fig:distance-z500}).

\subsection{Spatiotemporal reconstruction of high-impact weather systems}

\begin{figure}[!htbp]
\centering
\includegraphics[width=\linewidth,height=\textheight,keepaspectratio]{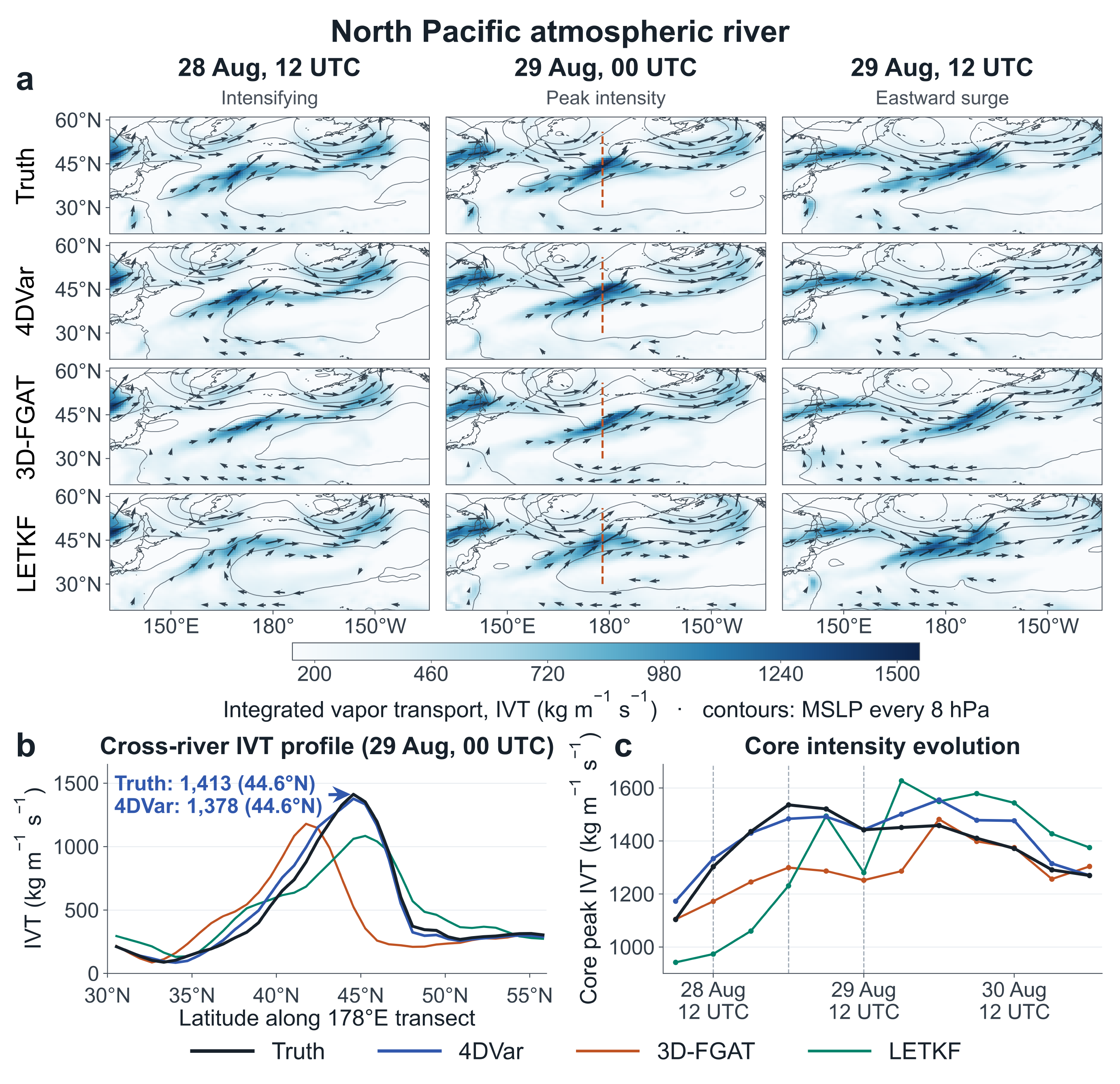}
\caption{\textbf{Reconstruction of a North Pacific atmospheric river.}
\textbf{a}, Integrated vapour transport (IVT, shading), mean sea-level pressure (MSLP, contours every 8~hPa) and low-level ($\sigma \approx 0.85$) winds (arrows) across intensifying, peak-intensity and eastward-surge stages for reference truth, 4D-Var, 3D-FGAT and 4D-LETKF. Dashed lines mark $178^{\circ}\,\text{E}$, the centre of the longitude band used in \textbf{b}.
\textbf{b}, Cross-river IVT profiles at 00~UTC on 29~August. For each experiment and at each model latitude within $30^{\circ}\text{--}56^{\circ}\,\text{N}$, the profile gives the arithmetic mean of IVT across the six grid longitudes within $176^{\circ}\text{--}180^{\circ}\,\text{E}$.
\textbf{c}, Peak IVT sampled every 6~h from 06~UTC on 28~August to 00~UTC on 31~August. At the first time, the reference core is the grid point with the highest IVT in the reference truth within $36^{\circ}\text{--}46^{\circ}\,\text{N}$ and $158^{\circ}\text{--}172^{\circ}\,\text{E}$. At subsequent times, the search for the reference maximum extends $5^{\circ}$ south, $6^{\circ}$ north, $4^{\circ}$ west and $11^{\circ}$ east of the previous reference core. Each curve gives its experiment's maximum grid-point IVT in a common box centred on the current reference core ($\pm6^{\circ}$ in latitude and $\pm8^{\circ}$ in longitude).}
\label{fig:atmospheric-river}
\end{figure}

To test whether bulk error reductions translate into faithful reconstruction of the spatiotemporal evolution of high-impact weather systems, we examined an intense simulated North Pacific atmospheric river\cite{ralph2018} (Fig.~\ref{fig:atmospheric-river}).
Across its intensifying, peak-intensity and eastward-surge stages, PlaSTiC 4D-Var accurately reproduced the narrow filamentary corridor of integrated vapour transport (IVT)\cite{zhu1998} and the flanking extratropical cyclone pressure gradient (Fig.~\ref{fig:atmospheric-river}a).
Along the $178^{\circ}\,\text{E}$ meridional transect at peak intensity (Fig.~\ref{fig:atmospheric-river}b), 4D-Var matched the reference core latitude ($44.6^{\circ}\,\text{N}$) exactly and recovered peak IVT within 2.5\% ($1{,}378$ versus $1{,}413\;\text{kg\,m}^{-1}\,\text{s}^{-1}$ in reference truth), whereas 3D-FGAT displaced the moisture corridor several degrees equatorward with reduced amplitude and 4D-LETKF captured the core latitude reasonably well but substantially damped peak transport.
Tracking core peak IVT across the 66-h life cycle (Fig.~\ref{fig:atmospheric-river}c) confirmed that 4D-Var followed the full intensification, peak and decay trajectory closely, while 3D-FGAT persistently underestimated core intensity and 4D-LETKF lagged during growth before overshooting after peak intensity.
Consistent improvements were achieved across four additional high-impact weather regimes---Southern Indian Ocean explosive cyclogenesis, Tasman Sea Rossby wave breaking and dipole blocking, a Western North Pacific typhoon and North China--Bohai frontal heavy rainfall (Supplementary Figs.~\ref{si:fig:case-cyclone}--\ref{si:fig:case-heavy-rain}).

\subsection{Single-observation experiments confirm physical consistency}

\begin{figure}[!htbp]
\centering
\includegraphics[width=\linewidth,height=\textheight,keepaspectratio]{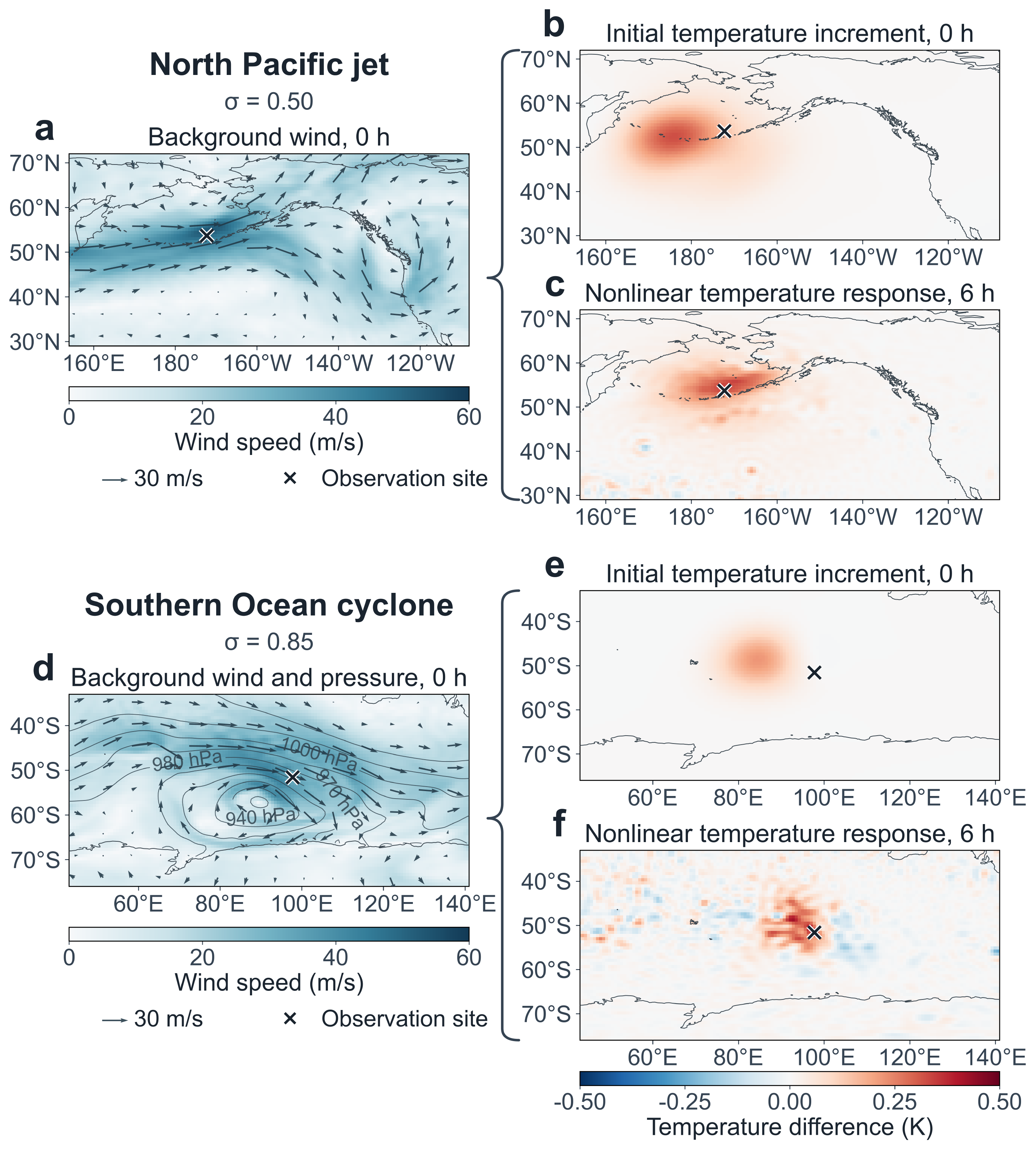}
\caption{\textbf{Window-end observation information is propagated upstream into flow-dependent initial increments.}
Separate single-observation experiments for a North Pacific jet (\textbf{a}--\textbf{c}) and a Southern Ocean cyclone (\textbf{d}--\textbf{f}) assimilate a temperature observation 1~K warmer than the background at the end of a 6-h window (crosses).
Panels show the background wind at 0~h (with mean sea-level pressure contours in \textbf{d}; \textbf{a},\textbf{d}), the diagnosed initial-state temperature increment at 0~h (\textbf{b},\textbf{e}) and the resulting 6-h nonlinear temperature difference between forecasts initialized with and without that increment (\textbf{c},\textbf{f}).}
\label{fig:single-observation}
\end{figure}

Single-observation sensitivity experiments provide a direct diagnostic of physical consistency in 4D-Var, testing whether the adjoint propagates observation information backward along the evolving dynamics rather than generating static or unphysical increments\cite{thepaut1996}.
We performed single-observation tests in two contrasting synoptic regimes---a fast mid-tropospheric North Pacific jet (Fig.~\ref{fig:single-observation}a--c) and a deep Southern Ocean extratropical cyclone (Fig.~\ref{fig:single-observation}d--f)---assimilating a single temperature observation 1~K warmer than the background at the end of a 6-h window.
Rather than placing an isotropic static correction at the observation site, reverse-mode differentiation projected the optimal initial temperature increment upstream along the prevailing background flow at 0~h: westward along the zonal jet core in the North Pacific (Fig.~\ref{fig:single-observation}b) and west-northwestward along the cyclonic inflow on the equatorward flank of the Southern Ocean low (Fig.~\ref{fig:single-observation}e).
Both increments were dynamically coherent and confined to the relevant upstream source region, contrasting sharply with the noisy, overly localized adjoint sensitivities reported for machine-learning weather models\cite{tian2026}.
Forward integration of the full nonlinear model confirmed that these upstream increments advected and deformed cleanly onto the observation site by +6~h (Fig.~\ref{fig:single-observation}c,f), verifying that the stabilized automatically differentiated adjoint captures physically consistent, flow-dependent dynamics across the assimilation window.

\subsection{Medium-range forecast skill from assimilated analyses}

\begin{figure}[!htbp]
\centering
\includegraphics[width=0.8\linewidth,height=\textheight,keepaspectratio]{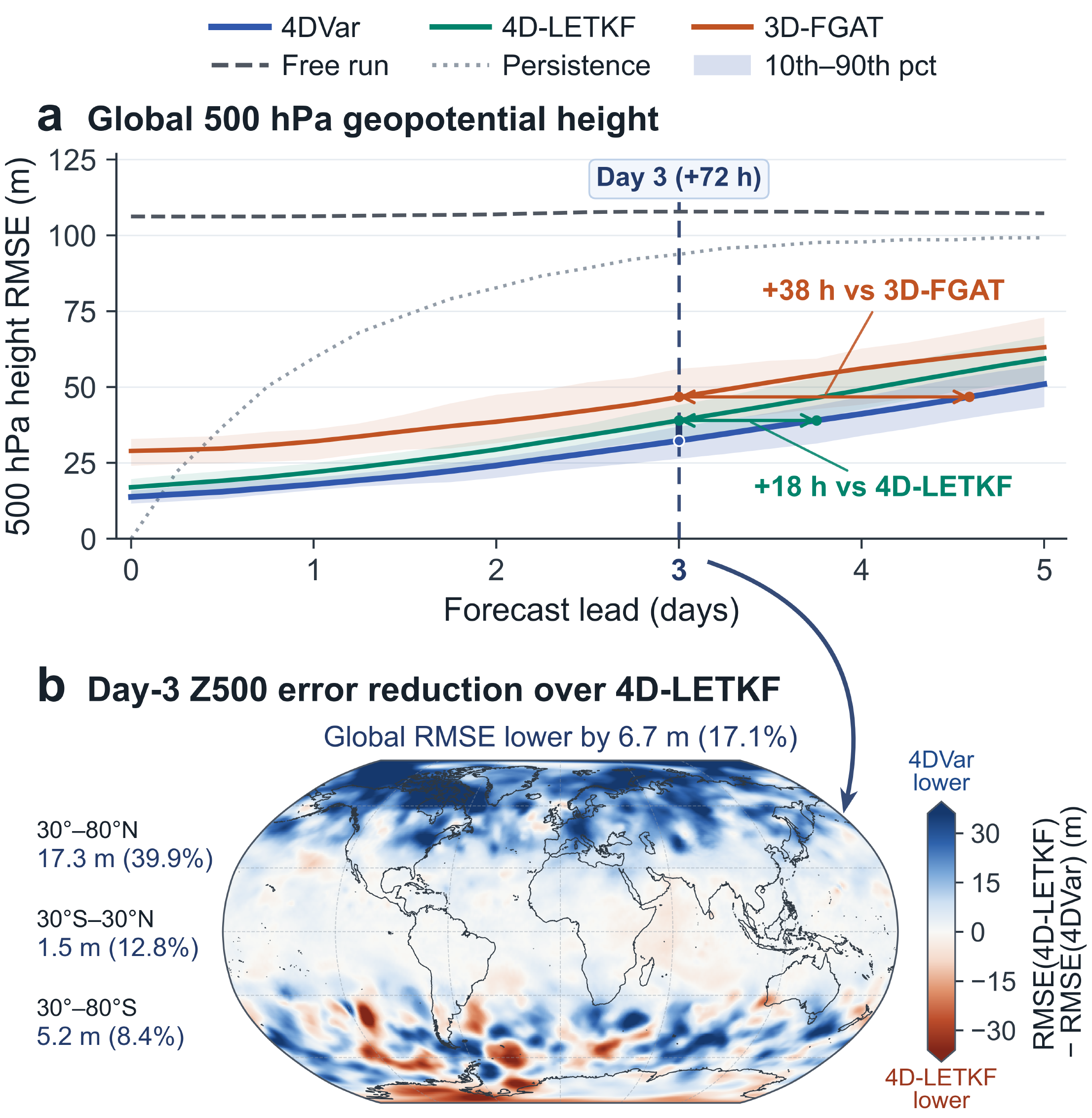}
\caption{\textbf{Medium-range forecast skill initialized from assimilated analyses.}
\textbf{a}, Global 500-hPa geopotential height ($Z_{500}$) RMSE for T170/L37 forecasts over 0--5~days.
Lines show pooled RMSE and shading spans the 10th--90th percentiles across 20 origins for the three assimilation methods.
Arrows mark the lead-time gains for 4D-Var at the Day-3 (+72~h) error levels of 4D-LETKF (+18~h) and 3D-FGAT (+38~h).
\textbf{b}, Day-3 map of grid-point pooled RMSE differences.
Blue indicates lower 4D-Var error, and the global pooled RMSE was 6.7~m (17.1\%) lower; left-hand annotations report the corresponding band-pooled reductions for $30^{\circ}\text{--}80^{\circ}\,\text{N}$, $30^{\circ}\,\text{S}\text{--}30^{\circ}\,\text{N}$ and $30^{\circ}\text{--}80^{\circ}\,\text{S}$.}
\label{fig:forecast-skill}
\end{figure}

A decisive test of analysis quality is whether initial-state gains translate into sustained forecast skill once assimilation stops.
We initialized 5-day (0--120~h) T170/L37 forecasts from 20 matched 00~UTC window-end states across all four experiments, integrating under the same imperfect model with structured heating error and verifying every 6~h against the reference truth (Fig.~\ref{fig:forecast-skill}).
In global 500-hPa geopotential height ($Z_{500}$), PlaSTiC 4D-Var maintained the lowest pooled RMSE at every lead through Day~5 (Fig.~\ref{fig:forecast-skill}a).
Starting from an initial RMSE of 13.8~m---compared with 17.0~m for 4D-LETKF, 28.9~m for 3D-FGAT and 106.2~m for the free run---4D-Var held Day-3 error to 32.3~m, 17.1\% below 4D-LETKF (39.0~m) and 30.9\% below 3D-FGAT (46.8~m).
Equivalently, 4D-Var did not reach the 72-h error levels of 4D-LETKF and 3D-FGAT until 90.1~h and 110.2~h, extending forecast skill by 18.1~h and 38.2~h, respectively.
Consistent lead-time gains carried over to other variables (Supplementary Figs.~\ref{si:fig:forecast-t850}--\ref{si:fig:forecast-mslp}).

At Day~3, 4D-Var outperformed 4D-LETKF across 77.7\% of the globe and in all three latitude bands, though the margin varied markedly by region (Fig.~\ref{fig:forecast-skill}b).
Pooled $Z_{500}$ RMSE fell by 17.3~m (39.9\%) in the Northern Hemisphere extratropics ($30^{\circ}\text{--}80^{\circ}\,\text{N}$), compared with 1.5~m (12.8\%) in the tropics ($30^{\circ}\,\text{S}\text{--}30^{\circ}\,\text{N}$) and 5.2~m (8.4\%) in the Southern Hemisphere extratropics ($30^{\circ}\text{--}80^{\circ}\,\text{S}$), where localized patches favoured 4D-LETKF.
This geographic contrast arises from the interplay of observing-network density, regional dynamics and assimilation formulation.
Across the densely instrumented Northern Hemisphere extratropics---home to most land stations and radiosondes---4D-Var yields tighter, dynamically balanced analyses without the sampling error inherent to a 16-member localized ensemble.
In the tropics, weak Coriolis forcing suppresses climatological $Z_{500}$ gradients and variance (Day-3 free-run RMSE of 28.8~m versus 135.8~m in the northern extratropics), capping absolute gains.
In the Southern Hemisphere extratropics, sparse in situ observations over the Southern Ocean coincide with vigorous baroclinic error growth; far from observing sites, analysis errors from the two systems converge (Supplementary Fig.~\ref{si:fig:distance}d), narrowing the band-averaged margin and leaving patchy regional differences.
The same broad regional pattern held across other additional verification fields (Supplementary Figs.~\ref{si:fig:forecast-t850}--\ref{si:fig:forecast-mslp}).

\section{Discussion}

For decades, progress in variational assimilation has been paced by the labour of deriving and maintaining separate tangent-linear and adjoint models whenever forecast physics evolve\cite{mahfouf2000,zou2001}.
Our cycling experiments with PlaSTiC show that reverse-mode automatic differentiation removes this dual-codebase constraint at global weather-prediction level, while revealing that the decisive challenge is no longer differentiating the forward code, but taming gradient instabilities inside stiff subgrid parametrizations.
Because the governing equations remain explicit, unstable derivative pathways can be diagnosed analytically and regularized selectively without perturbing the nonlinear trajectory.
Unlike data-driven and hybrid neural weather models, whose automatically differentiated adjoints suffer from overly localized sensitivities and vertical noise\cite{tian2026}, explicit differentiable physics delivers flow-dependent dynamical consistency.

The coupled cycling results also clarify what is needed to bridge this prototype to operational prediction and reanalysis.
Coupling PlaSTiC's adjoint to a modest ensemble in a hybrid ensemble--variational (Hybrid~4D-Var) system\cite{lorenc2015} would supply flow-dependent, cross-domain background covariances across the atmosphere, ocean, sea ice and land\cite{penny2017}.
Advancing from conventional in situ observations and a strong-constraint, intermediate-complexity model to real-world assimilation will likewise require differentiable radiative-transfer operators for satellite radiances\cite{saunders2018}, weak-constraint model-error control\cite{tremolet2006}, richer cloud microphysics and a dynamic ocean.
With these capabilities in place, the next step is to move beyond synthetic OSSEs and deploy PlaSTiC 4D-Var for real historical reanalysis production.
Assimilating real observational records will directly test how an automatically differentiated adjoint performs along Earth's historical atmospheric trajectory, where structural model biases, complex measurement errors and evolving observing networks cannot be idealized away.

In the end, when the equations that advance the atmosphere also supply their own adjoint, forecasting the future and reconstructing the past cease to be separate endeavours, becoming two directions of the same physical law.

\section{Methods}

\subsection{4D-Var and the adjoint problem}

4D-Var estimates the optimal initial state $\mathbf{x}_0$ of a forecast trajectory over an assimilation window $[t_0, t_K]$ by balancing prior background information against asynchronous observations distributed across the window\cite{ledimet1986,talagrand1987,courtier1994}.
Let $\mathbf{x}_b$ denote the background state at $t_0$ with background-error covariance $\mathbf{B}$, and let $\mathbf{x}_k = \mathcal{M}_k(\mathbf{x}_{k-1})$ denote the discrete nonlinear forecast model advancing the state, with composite propagator $\mathbf{x}_k = \mathcal{M}_{0\to k}(\mathbf{x}_0) = (\mathcal{M}_k \circ \cdots \circ \mathcal{M}_1)(\mathbf{x}_0)$.
Given observations $\mathbf{y}_k$ with error covariance $\mathbf{R}_k$ and observation operator $\mathcal{H}_k$ at measurement times $k \in \mathcal{O}$, 4D-Var minimizes the scalar cost function
\begin{equation}
  J(\mathbf{x}_0)
  = \frac{1}{2}(\mathbf{x}_0 - \mathbf{x}_b)^\top \mathbf{B}^{-1}(\mathbf{x}_0 - \mathbf{x}_b)
    + \frac{1}{2}\sum_{k \in \mathcal{O}}
      \left[\mathcal{H}_k(\mathbf{x}_k) - \mathbf{y}_k\right]^\top
      \mathbf{R}_k^{-1}
      \left[\mathcal{H}_k(\mathbf{x}_k) - \mathbf{y}_k\right].
  \label{eq:4dvar-cost-general}
\end{equation}
Because perturbations to $\mathbf{x}_0$ evolve through the nonlinear dynamics before being compared with observations at $t_k$, 4D-Var implicitly propagates background-error covariances with the ambient flow and projects asynchronous, indirect measurements onto a dynamically consistent initial state.
Differentiating Eq.~\eqref{eq:4dvar-cost-general} by the chain rule gives
\begin{equation}
  \nabla_{\mathbf{x}_0} J
  = \mathbf{B}^{-1}(\mathbf{x}_0 - \mathbf{x}_b)
    + \sum_{k \in \mathcal{O}}
      \mathbf{M}_{0\to k}^\top \mathbf{H}_k^\top \mathbf{R}_k^{-1}
      \left[\mathcal{H}_k(\mathbf{x}_k) - \mathbf{y}_k\right],
  \label{eq:4dvar-grad-general}
\end{equation}
where $\mathbf{H}_k = \partial \mathcal{H}_k / \partial \mathbf{x}_k$ is the linearized observation operator and $\mathbf{M}_{0\to k} = \partial \mathbf{x}_k / \partial \mathbf{x}_0 = \mathbf{M}_k \mathbf{M}_{k-1} \cdots \mathbf{M}_1$ is the tangent-linear model formed by the product of step-wise Jacobians $\mathbf{M}_j = \partial \mathcal{M}_j / \partial \mathbf{x}_{j-1}$ evaluated along the nonlinear trajectory.
The classical variational solution exploits the transpose structure $\mathbf{M}_{0\to k}^\top = \mathbf{M}_1^\top \cdots \mathbf{M}_{k-1}^\top \mathbf{M}_k^\top$ by introducing adjoint variables $\boldsymbol{\lambda}_k = \partial J_o / \partial \mathbf{x}_k$ (where $J_o$ is the observation term) that satisfy the backward recursion from $k = K$ down to $0$:
\begin{equation}
  \boldsymbol{\lambda}_{k-1} = \mathbf{M}_k^\top \boldsymbol{\lambda}_k + \mathbf{g}_{o,k-1},
  \qquad
  \boldsymbol{\lambda}_K = \mathbf{g}_{o,K},
  \label{eq:adjoint-recursion}
\end{equation}
where $\mathbf{g}_{o,k} = \mathbf{H}_k^\top \mathbf{R}_k^{-1}[\mathcal{H}_k(\mathbf{x}_k) - \mathbf{y}_k]$ for $k \in \mathcal{O}$ and $\mathbf{g}_{o,k} = \mathbf{0}$ otherwise.
Upon reaching $k = 0$, the complete gradient is recovered as $\nabla_{\mathbf{x}_0} J = \mathbf{B}^{-1}(\mathbf{x}_0 - \mathbf{x}_b) + \boldsymbol{\lambda}_0$.
Traditionally, however, implementing the operator $\mathbf{M}_k^\top$ has required manually deriving, hand-coding, validating and maintaining separate tangent-linear and adjoint models\cite{rabier2000,mahfouf2000,zou2001}.

\subsection{Automatic differentiation}

Reverse-mode automatic differentiation (AD) eliminates the need for a separately coded adjoint model whenever the forward GCM and observation operator are implemented within a differentiable programming framework\cite{baydin2018,gelbrecht2023,shen2023}.
Consider a differentiable GCM in which each forward time step $\mathbf{x}_k = \mathcal{M}_k(\mathbf{x}_{k-1})$ is expressed as a finite composition of elementary differentiable tensor operations (for example, spectral transforms),
\begin{equation}
  \mathcal{M}_k = f_{m_k} \circ \cdots \circ f_2 \circ f_1,
  \qquad
  \mathbf{u}_0 = \mathbf{x}_{k-1},\quad
  \mathbf{u}_i = f_i(\mathbf{u}_{i-1}),\quad
  \mathbf{u}_{m_k} = \mathbf{x}_k,
\end{equation}
each possessing a known local Jacobian $\mathbf{J}_i = \partial f_i / \partial \mathbf{u}_{i-1}$ evaluated at the forward intermediate state $\mathbf{u}_{i-1}$.
Because the 4D-Var objective $J(\mathbf{x}_0)$ maps a high-dimensional initial state $\mathbb{R}^n$ to a single scalar $\mathbb{R}$, reverse-mode AD propagates scalar sensitivities backward through the computational graph using vector--Jacobian products (VJPs) without ever materializing full Jacobian matrices.
Starting from an incoming adjoint vector $\bar{\mathbf{u}}_{m_k} = \boldsymbol{\lambda}_k$ at the end of step $k$, each elementary operation applies its local transpose rule
$
  \bar{\mathbf{u}}_{i-1} = \mathbf{J}_i^\top \bar{\mathbf{u}}_i (i = m_k, \dots, 1),
$
accumulating contributions whenever an intermediate variable feeds multiple downstream operations.
Chaining these primitive VJPs in reverse order across step $k$ evaluates the discrete adjoint,
\begin{equation}
  \bar{\mathbf{u}}_0
  = \mathbf{J}_1^\top \mathbf{J}_2^\top \cdots \mathbf{J}_{m_k}^\top \boldsymbol{\lambda}_k
  = \left(\frac{\partial \mathcal{M}_k}{\partial \mathbf{x}_{k-1}}\right)^{\!\top} \boldsymbol{\lambda}_k
  = \mathbf{M}_k^\top \boldsymbol{\lambda}_k.
\end{equation}
Iterating this reverse pass from $k = K$ down to $0$ while adding observation sensitivities $\mathbf{g}_{o,k}$ at measurement times executes Eq.~\eqref{eq:adjoint-recursion} automatically, yielding $\nabla_{\mathbf{x}_0} J$.
Because the adjoint is synthesized directly from the executed forward program, any upgrade to the dynamics or physical parametrizations automatically inherits an exact discrete adjoint from a single codebase.

\subsection{PlaSTiC: a differentiable GCM}

PlaSTiC realizes this paradigm as a natively differentiable, physics-based GCM implemented in PyTorch\cite{paszke2019,fraedrich2005,lunkeit2011}.
Within each time step, both forward state tensors and reverse-mode gradient tensors traverse six explicit differentiable modules in sequence (Fig.~\ref{fig:workflow}).
Implementation details are summarized in Supplementary Methods, Section~\ref{si:sec:plastic-overview}, where Supplementary Table~\ref{si:tab:plastic-schemes} lists the dynamical core, physical parametrization schemes and coupled components used in PlaSTiC; complete mathematical specifications are documented in the online tutorial (\url{https://sunmoumou1.github.io/PlaSiC/tutorial/}).
To verify the physical realism, multi-century cold-start spin-up and $\mathrm{CO_2}$-forced historical climate simulations at T21/L10 resolution are presented in Supplementary Section~\ref{si:sec:t21-historical}, and ten-day free forecasts initialized directly from ERA5 reanalysis at the formal T170/L37 resolution are evaluated in Supplementary Section~\ref{si:sec:t170-era5-forecast}.

\subsection{Gradient stabilization}
\label{two_tricks}
Unregularized differentiation through stiff boundary-layer and convective parametrizations amplifies gradients across a 6-h window and stalls optimization.
We stabilize the backward sweep with two targeted equation-level regularizations that leave the nonlinear forward trajectory strictly unchanged (full derivations are provided in Supplementary Methods, Sections~\ref{si:sec:vdiff-stab} and~\ref{si:sec:kuo-stab}).

\paragraph{Frozen vertical-diffusion exchange coefficients}
Implicit vertical diffusion exchanges momentum, heat and moisture between neighbouring sigma layers through a column tridiagonal solve $\mathbf{L}_X \mathbf{X}^+ = \mathbf{D}_\sigma \mathbf{X}^-$, where $\mathbf{X}^-$ and $\mathbf{X}^+$ are the pre- and post-diffusion profiles, $\mathbf{D}_\sigma = \operatorname{diag}(\Delta\sigma_k)$, and the tridiagonal operator $\mathbf{L}_X$ is assembled from dimensionless exchange coefficients.
These coefficients scale physical diffusivities $K_x = l_x^2 S f_x(\mathrm{Ri}_g)$ ($x \in \{m, h\}$) given by the Blackadar mixing length\cite{blackadar1962} $l_x$, vertical wind shear $S$ and Louis stability functions\cite{louis1979} $f_x$ of the gradient Richardson number $\mathrm{Ri}_g$.
Differentiating the implicit solve yields two contributions:
\begin{equation}
  \mathrm{d}\mathbf{X}^+
  = \underbrace{\mathbf{L}_X^{-1}\mathbf{D}_\sigma\,\mathrm{d}\mathbf{X}^-}_{\text{input-profile transport}}
    - \underbrace{\mathbf{L}_X^{-1}(\mathrm{d}\mathbf{L}_X)\mathbf{X}^+}_{\text{exchange-coefficient variation}}.
  \label{eq:vdiff-diff-main}
\end{equation}
Near neutral stratification, steep derivatives of $f_x(\mathrm{Ri}_g)$ with respect to temperature, humidity and wind shear make $\mathrm{d}\mathbf{L}_X$ highly sensitive to small state perturbations, causing exaggerated gradient-norm amplification over a 6-h window.
During each replayed backward step, PlaSTiC sets $\mathrm{d}\mathbf{L}_X = \mathbf{0}$ so that adjoint sensitivities propagate cleanly as $\bar{\mathbf{X}}^- = \mathbf{D}_\sigma \mathbf{L}_X^{-\top}\bar{\mathbf{X}}^+$.
Every forward evaluation still recomputes state-dependent exchange coefficients online at every step.

\paragraph{Bounded Kuo convective-closure derivative}
In the modified Kuo deep-convection scheme\cite{kuo1974,anthes1977}, the available latent energy per unit area is
$E_I = \frac{\tau p_s L_v}{g} \max\!\left(0, \sum_{l \in \mathcal{S}} A_{q,l}\,\Delta\sigma_l\right),$
where $\mathcal{S}$ spans the layers from cloud top to the parcel lifting level, $\tau = 2\Delta t$ is the leapfrog physics interval, and $L_v$ is the latent heat of vaporization.
The moisture supply $A_{q,l}$ combines advective and pre-convective physical moisture tendencies, including surface evaporation.
The fraction $\beta$ of the supplied moisture moistens the environment ($\mathcal{E}_q = \beta E_I$), and condensation of the remainder supplies convective heating ($\mathcal{E}_T = (1 - \beta) E_I$).
Over the active cloud layers $\mathcal{C}$, the lifted-parcel temperature excess and environmental saturation deficit determine the column capacities $E_T$ and $E_q$ as
\begin{equation}
  \begin{aligned}
    \Delta T_l &= (T_{\mathrm{cl}})_l - (T_e)_l,
    & E_T &= \frac{p_s}{g}\sum_{l \in \mathcal{C}} c_{p,l}\,\Delta T_l\,\Delta\sigma_l, \\
    \Delta q_l &= \max\!\left[q_s\!\left((T_e)_l, p_l\right) - (q_e)_l,\, 0\right],
    & E_q &= \frac{p_s}{g}\sum_{l \in \mathcal{C}} L_v\,\Delta q_l\,\Delta\sigma_l.
  \end{aligned}
\end{equation}
Here $\mathrm{cl}$ and $e$ denote the lifted parcel and environment, and $q_s$ is saturation specific humidity.

For $X \in \{T,q\}$ with $E_X > 0$, the convective increment is $\Delta X_l^{\mathrm{cl}} = a_X\Delta X_l = w_{X,l}\mathcal{E}_X$, where $a_X = \mathcal{E}_X/E_X$ and $w_{X,l} = \Delta X_l/E_X$.
Differentiating gives
\begin{equation}
  \mathrm{d}\!\left(\Delta X_l^{\mathrm{cl}}\right)
  = \underbrace{w_{X,l}\,\mathrm{d}\mathcal{E}_X}_{\text{allocated-energy change}}
    + \underbrace{a_X\!\left(\mathrm{d}\Delta X_l - w_{X,l}\,\mathrm{d}E_X\right)}_{\text{normalized-profile change}}.
  \label{eq:kuo-diff-main}
\end{equation}
If the parcel is only slightly warmer than its environment, $E_T$ can be small and $a_T$ large.
With the parcel temperature, $\mathcal{E}_T$ and $E_T$ held fixed, $\mathrm{d}\Delta T_l = -\mathrm{d}(T_e)_l$, so the convective increment contributes $-a_T\,\mathrm{d}(T_e)_l$.
The net temperature perturbation after convection is therefore
$\mathrm{d}\!\left[(T_e)_l + \Delta T_l^{\mathrm{cl}}\right] = (1 - a_T)\,\mathrm{d}(T_e)_l.$
The perturbation reverses sign for $a_T > 1$ and grows in magnitude for $a_T > 2$, allowing oscillatory gradient growth across time steps.
During automatic differentiation, we replace $a_X$ with $\widehat{a}_X = \min(a_X, 1)$.
This bounds the local temperature multiplier $1 - \widehat{a}_T$ to $[0,1]$ and preserves sensitivity to moisture supply and $\beta$ through the allocated-energy term.

In PyTorch, we implement this derivative with a straight-through surrogate given by
\[
  \begin{aligned}
    \ell_{X,l}
    &= \operatorname{stopgrad}(w_{X,l})\,\mathcal{E}_X
      + \operatorname{stopgrad}(\widehat{a}_X)\!
        \left[\Delta X_l - \operatorname{stopgrad}(w_{X,l})\,E_X\right], \\
    \Delta X_l^{\mathrm{cl},\,\mathrm{AD}}
    &= \operatorname{stopgrad}\!\left(\Delta X_l^{\mathrm{cl}}\right)
      + \left[\ell_{X,l} - \operatorname{stopgrad}(\ell_{X,l})\right].
  \end{aligned}
\]
The $\operatorname{stopgrad}$ operator passes its input value with zero derivative.
The bracketed correction vanishes in the forward pass and supplies the bounded derivative during backpropagation.

\subsection{Experiments design and configuration}
\label{sec:osse-design}

\paragraph{Model resolution, cycling window}
In the formal assimilation configuration, PlaSTiC runs at triangular spectral truncation T170 ($256\times 512$ Gaussian grid, 37 sigma vertical levels) with a 240-s time step, giving 90 coupled steps per 6-h assimilation window.
The OSSE experiment\cite{hoffman2016} spans six months (184~days, 736 six-hour assimilation windows).
The reference truth is generated by an unperturbed PlaSTiC integration (without the synthetic model-error forcing introduced below).
All four experiments---free run, 3D-FGAT, 4D-LETKF and 4D-Var---start from the identical perturbed initial state $\mathbf{x}_b^{(0)} = \mathbf{x}_{\mathrm{truth}}^{(0)} + 1.6\,\mathbf{B}^{1/2}\boldsymbol{\xi}$ (fixed random seed) and share an identical model error forcing added at every 240-s step.

\paragraph{Structured model error}
\label{sec:structured-model-error}
The structured model error is generated on hourly anchor points in spectral space as a stationary first-order autoregressive process with decorrelation time $\tau = 12\;\text{h}$ ($\rho = \mathrm{e}^{-1/12}$) and linearly interpolated to each 240-s step.
Its horizontal power spectrum retains total wavenumbers $n \in [3, 12]$ with a Gaussian envelope centred at $n_0 = 7.0$ and width $2.5$.
Vertically, its amplitude follows the smooth tropospheric profile $p(\sigma) \propto \sin^2\!\bigl[\pi(\sigma - 0.20)/(0.95 - 0.20)\bigr]$ for $\sigma \in (0.20, 0.95)$ and zero outside---peaking in the mid-troposphere ($\sigma = 0.575$) while vanishing in the upper stratosphere and near the surface---normalized so that the global area- and $\Delta\sigma$-weighted expected root-mean-square heating rate equals $1.0\;\text{K}\,\text{day}^{-1}$ at anchor times.

\paragraph{Observing network and observation operator}
Synthetic observations are sampled from the reference truth at +2, +4 and +6~h within every 6-h window at real-world station locations from four networks deduplicated within a 1-km great-circle radius: WMO OSCAR Global Basic Observing Network (GBON) land surface stations (8,481 sites), Data Buoy Cooperation Panel (DBCP) ocean buoys (879 surface-meteorology sites, of which 832 ice-free open-ocean sites within $|\phi| \le 66^{\circ}$ also report SST), active NOAA Integrated Global Radiosonde Archive (IGRA) stations\cite{durre2018} (807 sites) and near-real-time International Soil Moisture Network (ISMN) soil-temperature sites\cite{dorigo2021} (871 sites; Supplementary Fig.~\ref{si:fig:observation-network}).
Exactly 10\% of sites in each network are randomly withheld strictly for independent verification.
Surface stations (land and buoys) observe lowest-model-level temperature, zonal wind, meridional wind, specific humidity and surface pressure with independent Gaussian error standard deviations of 0.9~K, $1.7\;\text{m}\,\text{s}^{-1}$, $1.7\;\text{m}\,\text{s}^{-1}$, $0.9\;\text{g}\,\text{kg}^{-1}$ and 100~Pa, respectively.
Radiosondes (full network at 00/12~UTC and a random 60\% subset at 06/18~UTC) report on 14 standard pressure levels (30, 50, 70, 100, 150, 200, 250, 300, 400, 500, 600, 700, 850 and 925~hPa) for temperature ($\sigma_o = 0.8\;\text{K}$) and horizontal wind components ($\sigma_o = 1.5\;\text{m}\,\text{s}^{-1}$), and on the eight tropospheric levels from 250 to 925~hPa for specific humidity (pressure-dependent $\sigma_o$ ranging from $0.05\;\text{g}\,\text{kg}^{-1}$ at 250~hPa to $0.70\;\text{g}\,\text{kg}^{-1}$ at 925~hPa).
Ocean buoys observe SST every 2~h ($\sigma_o = 0.3\;\text{K}$).
Because near-real-time ISMN soil-temperature reports update daily, the 871 ISMN sites are randomly partitioned into 12 equal-sized groups, each assigned to one of the 12 daily 2-h sampling times, so that each station observes top-layer (0--0.4~m) soil temperature once per day ($\sigma_o = 1.0\;\text{K}$).
The differentiable observation operator $\mathcal{H}$ applies bilinear horizontal interpolation from the $256\times 512$ Gaussian grid and log-pressure vertical interpolation for radiosonde profiles.

\paragraph{Control-variable transform and prior covariance}
Both variational schemes precondition optimization with a whitened control vector $\mathbf{z}$ mapped linearly to T85 physical increments via $\mathbf{x}_0(\mathbf{z}) = \mathbf{x}_b + \beta\mathbf{B}^{1/2}\mathbf{z}$\cite{bannister2008}, adding the identical spectral atmospheric increment to both leapfrog time levels to prevent exciting the computational mode.
To construct $\mathbf{B}^{1/2}$ without forming dense high-dimensional matrices, the static prior covariance is structured across four dimensions (full mathematical formulation in Supplementary Methods, Section~\ref{si:sec:bg-cov}).

\paragraph{4D-Var optimization}
In each 6-h window containing $N$ assimilated observations across $t \in \{2, 4, 6\}\;\text{h}$, 4D-Var minimizes the observation-normalized cost function
\begin{equation}
  J(\mathbf{z}) = \frac{1}{2N}\left[
    \sum_{t \in \{2,4,6\}\,\mathrm{h}}
    \left\| \mathbf{R}_t^{-1/2}\!\left[
      \mathcal{H}_t\!\left(\mathcal{M}_{0\to t}(\mathbf{x}_0(\mathbf{z}))\right) - \mathbf{y}_t
    \right] \right\|_2^2
    + \|\mathbf{z}\|_2^2
  \right] \equiv J_o(\mathbf{z}) + J_b(\mathbf{z}),
\end{equation}
where $\mathbf{R}_t = \operatorname{diag}(\boldsymbol{\sigma}_{o,t}^2)$ and $\beta = 0.5$ scales the prior background amplitude to match the steady-state 6-h forecast error ($\beta = 1.0$ for 3D-FGAT).
Each window is minimized from $\mathbf{z} = \mathbf{0}$ using limited-memory Broyden--Fletcher--Goldfarb--Shanno (L-BFGS) optimization\cite{liu1989} with Armijo backtracking line search on the full nonlinear cost $J(\mathbf{z})$.
Curvature pairs $(\mathbf{s}, \mathbf{y}) = (\Delta\mathbf{z}, \Delta\mathbf{g})$ (with $\mathbf{g} = \nabla_{\mathbf{z}} J$) are retained when $\mathbf{s}^\top \mathbf{y} > 10^{-12}$, with an adaptive initial inverse-Hessian scale initialized at 900.0.
Along the descent direction $\mathbf{d}$ ($\mathbf{g}^\top \mathbf{d} < 0$), line search starts from $\alpha = \min(1,\, 120.0 / \|\mathbf{d}\|_2)$ and accepts $\mathbf{z} + \alpha\mathbf{d}$ when
\begin{equation}
  J(\mathbf{z} + \alpha\mathbf{d}) < J(\mathbf{z}) + c_1 \alpha\,\mathbf{g}^\top\mathbf{d},
  \qquad c_1 = 10^{-4}.
\end{equation}
Failed or nonfinite trials shrink $\alpha$ via quadratic interpolation clamped to $[0.15\alpha, 0.5\alpha]$ for up to five trials per iteration.
Cycling 4D-Var runs a fixed budget of 25 L-BFGS iterations per window.
Tangent-linear and adjoint operator verification and full-archive GPU runtime and memory benchmarks are documented in Supplementary Information (Sections~\ref{si:sec:tlm-adjoint} and~\ref{si:sec:runtime-memory}).

\subsection{Baseline methods}

We implemented two established assimilation methods sharing the identical T170/L37 model, initial background perturbation, structured model error and observing network.
Full mathematical formulations and configuration details for 3D-FGAT\cite{fisher2001,lawless2010} and 4D-LETKF\cite{hunt2007} are provided in Supplementary Information (Section~\ref{si:sec:baseline-methods}).

\subsection{Verification metrics}
All verification scores compare analyses against the reference truth at identical valid times (using the ensemble mean for 4D-LETKF).
Global and regional atmospheric root-mean-square error (RMSE) and signed bias are weighted by Gaussian-grid cell area and layer thickness $\Delta\sigma$, pooled via root-mean-square across all window ends; 250-, 500- and 850-hPa diagnostics are interpolated in $\ln p$ over above-ground grid cells common to all runs.
Independent withheld-observation misfit pools squared normalized innovations $[(\mathcal{H}_j(\mathbf{x}) - y_j)/\sigma_{o,j}]^2$ across all withheld scalars.

\paragraph{Definitions of synoptic diagnostics}
Jet-axis latitude is computed by locating the meridional maximum of 250-hPa wind speed at each supported longitude in the North Atlantic box, refining each interior peak via three-point quadratic interpolation across its adjacent Gaussian latitudes, and averaging across longitudes.
Thermal gradient is the area-weighted regional mean of the horizontal gradient magnitude $|\nabla_h T_{850}| = [(\partial_\lambda T_{850} / (R_E\cos\phi))^2 + (\partial_\phi T_{850} / R_E)^2]^{1/2}$ ($R_E = 6{,}371\;\text{km}$); the eastern China TCWV gradient (in $\text{g}\,\text{m}^{-2}\,\text{km}^{-1}$) is computed identically from TCWV.
Cyclone depth is defined as $p_{\mathrm{env}} - p_{\min}$, where $p_{\min}$ is the minimum MSLP among supported cells in the South Indian Ocean box and $p_{\mathrm{env}}$ is the area-weighted mean MSLP over supported cells in a $600\text{--}1{,}000\;\text{km}$ great-circle annulus around the cyclone core centroid; this centroid is the area- and pressure-deficit-weighted mean position (with circular longitude) of regional cells satisfying $\mathrm{MSLP} \le p_{\min} + 5\;\text{hPa}$, weighted by $(p_{\min} + 5\;\text{hPa} - \mathrm{MSLP})$.
For the North Pacific atmospheric river case study (Fig.~\ref{fig:atmospheric-river}), column-integrated vapour transport (IVT) is computed over the 37 sigma layers as
\begin{equation}
  \mathrm{IVT}
  = \frac{p_s}{g}\left|\int_0^1 q\,\mathbf{v}\,\mathrm{d}\sigma\right|
  = \frac{p_s}{g}\sqrt{
      \left(\sum_{k=1}^{37} q_k u_k \Delta\sigma_k\right)^{\!2}
      + \left(\sum_{k=1}^{37} q_k v_k \Delta\sigma_k\right)^{\!2}
    },
\end{equation}
Mean sea-level pressure (MSLP) is reduced hydrostatically from surface pressure using surface orography geopotential $\Phi_s = g z_s$ and a standard lapse-rate-adjusted effective temperature $T_{\mathrm{eff}} = T_{37} + \frac{1}{2}\Gamma z_s$ ($\Gamma = 6.5\;\text{K}\,\text{km}^{-1}$) as $\mathrm{MSLP} = p_s \exp[\Phi_s / (R_d T_{\mathrm{eff}})]$.
Low-level wind vectors are plotted from the model level nearest $\sigma = 0.85$ where $\mathrm{IVT} \ge 350\;\text{kg\,m}^{-1}\,\text{s}^{-1}$.

\paragraph{Single-observation sensitivity experiments}
To isolate how AD adjoint propagates localized observational information backward through the synoptic flow (Fig.~\ref{fig:single-observation}), consider assimilating a single scalar observation $y$ at the end of a 6-h window ($t = 6\;\text{h}$) with background innovation $d = y - \mathcal{H}(\mathcal{M}_{0\to 6\mathrm{h}}(\mathbf{x}_b))$ and error standard deviation $\sigma_o$.
Linearizing the forecast and observation operator about the background trajectory in control space defines the sensitivity vector
\begin{equation}
  \mathbf{h}_z
  = \left.\nabla_{\mathbf{z}} \mathcal{H}\!\left(\mathcal{M}_{0\to 6\mathrm{h}}(\mathbf{x}_b + \beta\mathbf{B}^{1/2}\mathbf{z})\right)\right|_{\mathbf{z}=\mathbf{0}}
  = \beta\mathbf{B}^{1/2\top}\mathbf{M}_{0\to 6\mathrm{h}}^\top \mathbf{H}^\top,
\end{equation}
which is computed directly in a single reverse-mode AD sweep.
Minimizing the resulting quadratic linearized 4D-Var objective $J_{\mathrm{lin}}(\mathbf{z}) = \frac{1}{2}\sigma_o^{-2}(\mathbf{h}_z^\top\mathbf{z} - d)^2 + \frac{1}{2}\|\mathbf{z}\|_2^2$ gives the exact closed-form initial increment
\begin{equation}
  \begin{aligned}
    \mathbf{z}^* &= \frac{d}{\sigma_o^2 + \|\mathbf{h}_z\|_2^2}\,\mathbf{h}_z, \\
    \delta\mathbf{x}_0
    &= \beta\mathbf{B}^{1/2}\mathbf{z}^*
     = \frac{d}{\sigma_o^2 + \mathbf{H}\mathbf{M}_{0\to 6\mathrm{h}}\widetilde{\mathbf{B}}\mathbf{M}_{0\to 6\mathrm{h}}^\top\mathbf{H}^\top}\,
       \widetilde{\mathbf{B}}\mathbf{M}_{0\to 6\mathrm{h}}^\top\mathbf{H}^\top,
  \end{aligned}
\end{equation}
where $\widetilde{\mathbf{B}} = \beta^2\mathbf{B}$.
Here $\mathbf{M}_{0\to 6\mathrm{h}}^\top\mathbf{H}^\top$ projects the terminal observation sensitivity upstream along the evolving 6-h flow, and $\widetilde{\mathbf{B}}$ shapes it into a spatially smooth initial increment at 0~h.
Integrating the full nonlinear coupled model forward for 6~h from both $\mathbf{x}_b + \delta\mathbf{x}_0$ and $\mathbf{x}_b$ then diagnoses the nonlinear response $\mathcal{M}_{0\to 6\mathrm{h}}(\mathbf{x}_b + \delta\mathbf{x}_0) - \mathcal{M}_{0\to 6\mathrm{h}}(\mathbf{x}_b)$ at +6~h.

\section*{Data availability}

Real-world observing-network station locations were obtained from publicly accessible archives: the WMO OSCAR/Surface catalogue (\url{https://oscar.wmo.int/surface/}) for Global Basic Observing Network (GBON) land stations and Data Buoy Cooperation Panel (DBCP) ocean buoys, the NOAA Integrated Global Radiosonde Archive (IGRA) station list (\url{https://www.ncei.noaa.gov/pub/data/igra/igra2-station-list.txt}) and the International Soil Moisture Network (ISMN; \url{https://ismn.earth}). ERA5 reanalysis data were obtained from the Copernicus Climate Change Service (C3S) Climate Data Store (\url{https://cds.climate.copernicus.eu}) and WeatherBench~2 (\url{https://weatherbench2.readthedocs.io/}), and Western North Pacific tropical-cyclone best-track data from the Japan Meteorological Agency RSMC Tokyo archive (\url{https://www.jma.go.jp/jma/jma-eng/jma-center/rsmc-hp-pub-eg/besttrack.html}).

\section*{Code availability}

The source code for PlaSiC is available at \url{https://github.com/sunmoumou1/PlaSiC}.
The PlaSTiC source code and the scripts used to run the assimilation experiments and generate the figures will be made publicly available upon publication.

\section*{Acknowledgements}

This work was supported by the National Natural Science Foundation of China (U2542216). 

\section*{Author contributions}

S.S. conceived the idea of using a differentiable general circulation model to replace hand-coded adjoint models for 4D-Var data assimilation, developed PlaSTiC, designed and performed the assimilation and diagnostic experiments, generated the figures and wrote the manuscript.
H.G. provided expert judgement on the feasibility of the approach during the early stages of the work.
H.G., W.D. and Y.L. contributed to the interpretation of the results and reviewed the manuscript.
Y.L. acquired funding and supervised the project.

\section*{Competing interests}

The authors declare no competing interests.

\bibliography{main}

\supplementarycontents*
\clearpage
\setcounter{figure}{0}
\renewcommand{\figurename}{Supplementary Fig.}
\renewcommand{\theHfigure}{si.\arabic{figure}}
\setcounter{table}{0}
\renewcommand{\tablename}{Supplementary Table}
\renewcommand{\theHtable}{si.\arabic{table}}

\section{Supplementary information}

\subsection{PlaSTiC model architecture and PyTorch implementation}
\label{si:sec:plastic-overview}
\begin{figure}[!htbp]
\centering
\includegraphics[width=\linewidth,height=\textheight,keepaspectratio]{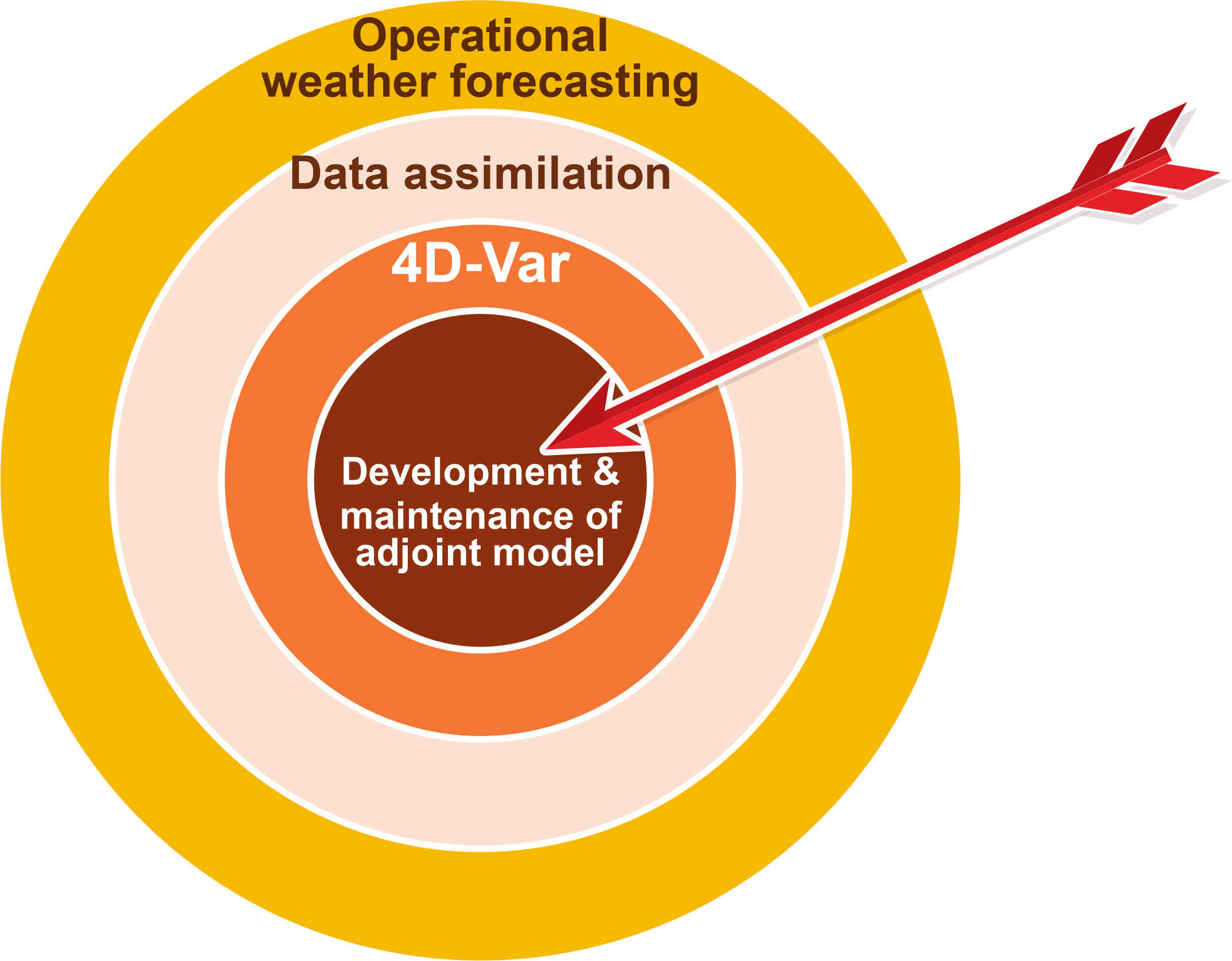}
\caption{\textbf{Conceptual framing of the adjoint-model bottleneck in operational 4D-Var.}
Nested hierarchy illustrating how operational numerical weather prediction relies on data assimilation and four-dimensional variational assimilation (4D-Var), whose central engineering bottleneck is the development and maintenance of a separate hand-coded adjoint model.
This work addresses that bottleneck directly by generating the discrete adjoint via reverse-mode automatic differentiation of a single differentiable GCM codebase (PlaSTiC).}
\label{si:fig:adjoint-target}
\end{figure}

\begin{figure}[!htbp]
\centering
\includegraphics[width=\linewidth,height=\textheight,keepaspectratio]{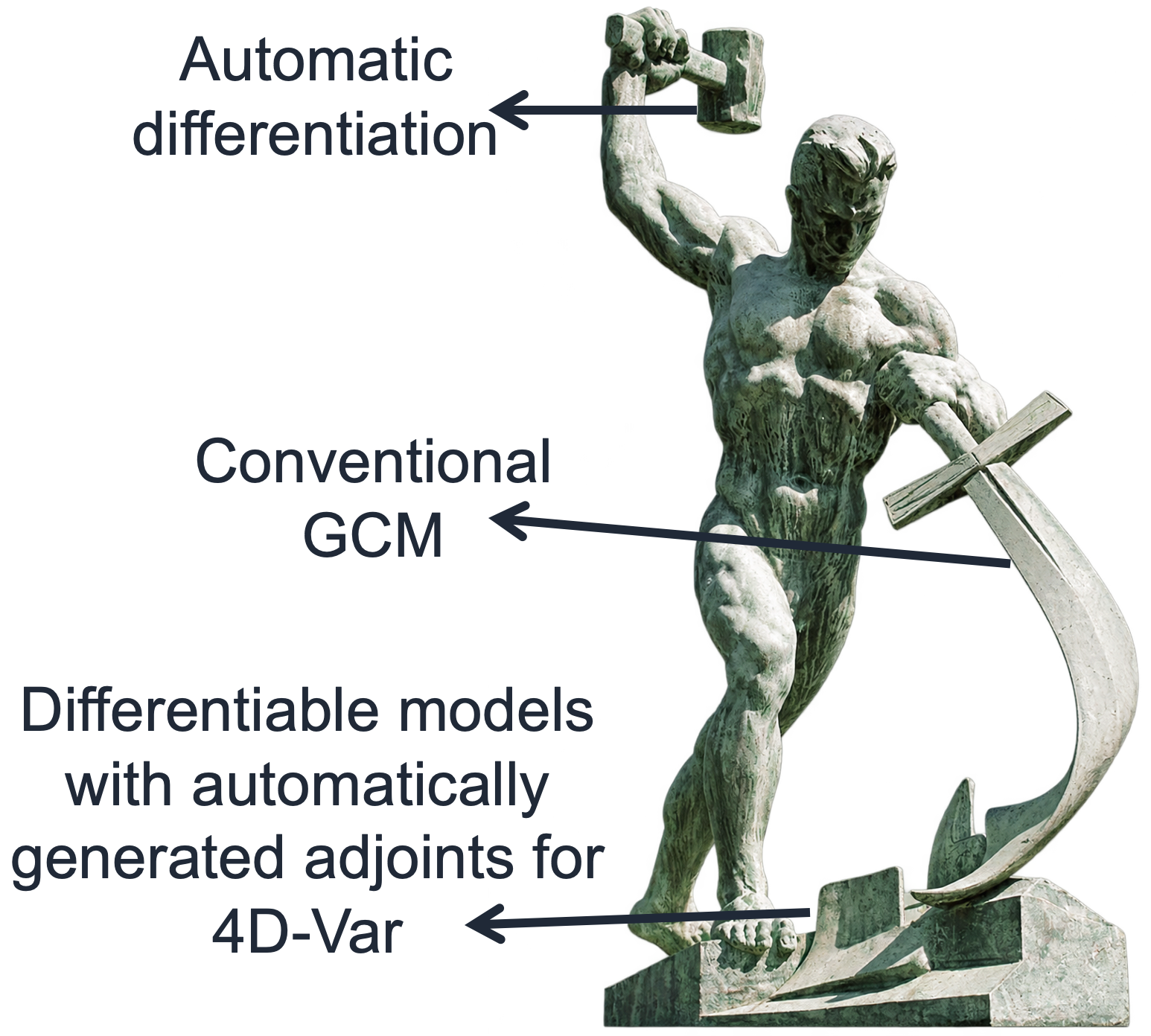}
\caption{\textbf{From conventional GCMs to automatic adjoints through differentiable modelling.}
In this visual metaphor, automatic differentiation (hammer) reshapes a conventional general circulation model (sword) into a differentiable model with automatically generated adjoints for 4D-Var data assimilation (ploughshare), eliminating the need to hand-code and maintain a separate adjoint codebase.
Adapted from ``Soviet statue at United Nations.jpg'' by Magnolia677 (2014), Wikimedia Commons, licensed under CC~BY~4.0 (\url{https://creativecommons.org/licenses/by/4.0/}); background removed and conceptual annotations added.}
\label{si:fig:swords-into-plough}
\end{figure}

PlaSTiC is a PyTorch\cite{paszke2019} re-implementation of PlaSiC, a C implementation of the Planet Simulator (PlaSim)\cite{fraedrich2005,lunkeit2011}.
Accordingly, PlaSTiC retains essentially the same underlying mathematical and physical principles as PlaSim and PlaSiC across its spectral atmospheric dynamical core, atmospheric physical parametrizations and coupled ocean, sea-ice and land-surface modules.
The key distinction lies in the software implementation: whereas PlaSiC is written in C, PlaSTiC is built natively in PyTorch.
This redesign provides two decisive capabilities for data assimilation and forecasting: first, it enables straightforward GPU acceleration of forward model integrations; second, and more importantly, it exposes native reverse-mode automatic differentiation so that the forward model directly serves as its own exact discrete adjoint without hand-coding or maintaining a separate adjoint codebase, thereby addressing the adjoint-model bottleneck in operational 4D-Var (Supplementary Fig.~\ref{si:fig:adjoint-target}) and conceptually reforging a conventional GCM into a differentiable model with automatically generated adjoints (Supplementary Fig.~\ref{si:fig:swords-into-plough}).

Within each coupled time step, PlaSTiC executes its dynamical core, atmospheric physical parametrizations and surface components in the sequential call order illustrated in Supplementary Fig.~\ref{si:fig:plastic-call-order}.
Following the spectral dynamical core, several modules are invoked in sequence: (1)~moisture fixer, (2)~surface fluxes, (3)~vertical diffusion in the planetary boundary layer (PBL), (4)~shortwave and longwave radiation, (5)~moist processes---comprising cumulus convection, shallow-convection diffusion, dry convective adjustment, large-scale condensation, precipitation fallout and diagnostic clouds---and, partitioned according to the land--sea mask, (6)~land surface and (7)~sea ice and slab ocean.
During the step, same-step surface-flux, radiative and precipitation forcings are passed immediately to the surface components, while updated surface boundary states and diagnostic cloud properties feed back to surface fluxes and radiation on the following step; the accumulated atmospheric tendencies (\texttt{dtdt}, \texttt{dqdt}, \texttt{dudt} and \texttt{dvdt}) are returned directly to the spectral integration.
Supplementary Table~\ref{si:tab:plastic-schemes} lists the schemes and their sources. The PlaSiC tutorial describes the underlying C model (\url{https://sunmoumou1.github.io/PlaSiC/tutorial/}).

\begin{table}[!htbp]
\caption{\textbf{Dynamical core, atmospheric parametrizations and coupled surface components of PlaSTiC.}}
\label{si:tab:plastic-schemes}
\small
\renewcommand{\arraystretch}{1.1}
\begin{tabularx}{\linewidth}{@{}>{\raggedright\arraybackslash}p{0.21\linewidth}
  >{\raggedright\arraybackslash}X >{\raggedright\arraybackslash}p{0.26\linewidth}@{}}
\toprule
\textbf{Component} & \textbf{Scheme} & \textbf{Source} \\
\midrule
Dynamical core &
  Hydrostatic spectral primitive equations on terrain-following $\sigma$ levels with semi-implicit leapfrog integration &
  Hoskins and Simmons\cite{hoskins1975}\newline Phillips\cite{phillips1957} ($\sigma$ coordinate) \\
& Robert--Asselin time filter &
  Robert\cite{robert1966} and Asselin\cite{asselin1972} \\
& Implicit scale-selective horizontal spectral diffusion &
  Laursen and Eliasen\cite{laursen1989} \\
\midrule
Moisture fixer &
  Removal of negative humidity by column, latitude-circle and global redistribution &
   \\
Surface fluxes &
  Bulk aerodynamic fluxes with free-convection enhancement of heat exchange over water &
  Louis\cite{louis1979} (bulk exchange)\newline Miller et al.\cite{miller1992} (free convection) \\
Vertical turbulent diffusion &
  Implicit $K$-closure with Richardson-number stability functions and a Blackadar mixing length &
  Louis\cite{louis1979} (stability)\newline Blackadar\cite{blackadar1962} (mixing length) \\
Shortwave radiation &
  Two-band adding with Lacis--Hansen gas absorption and Stephens-type cloud optics &
  Gas absorption\cite{lacishansen1974}\newline Cloud optics\cite{stephens1978,stephens1984} \\
Longwave radiation &
  Broadband emissivity scheme with empirical clear-sky transmissivities &
  Sasamori\cite{sasamori1968} (clear-sky gaseous absorption fits) \\
Deep convection &
  Modified Kuo scheme with a moisture-convergence closure &
  Kuo\cite{kuo1974} \\
Shallow convection &
  Enhanced vertical diffusion of heat and moisture in shallow cumulus layers &
  Tiedtke\cite{tiedtke1984} \\
Dry convective adjustment &
  Mixing of dry-unstable layers to neutral stratification &
  Manabe and Strickler\cite{manabestrickler1964} (adjustment principle) \\
Large-scale condensation &
  Grid-scale saturation adjustment with latent heating &
  Emanuel\cite{emanuel1994} (thermodynamics) \\
Diagnostic clouds &
  Cloud fraction from convective rain and relative humidity, with liquid water from column water vapour &
  Slingo and Slingo\cite{slingoslingo1991} (cover)\newline Kiehl et al.\cite{kiehl1996} (liquid water) \\
\midrule
Land surface &
  Force--restore-type surface heat balance with implicit five-layer soil diffusion and prognostic snow &
  Bhumralkar\cite{bhumralkar1975} (heat storage) \\
& Manabe-type soil-water bucket &
  Manabe\cite{manabe1969} \\
Slab ocean &
  50-m mixed-layer heat balance with prognostic sea-surface temperature &
   \\
Sea ice &
  Zero-layer thermodynamics with surface heat storage, prognostic ice thickness and snow &
  Semtner\cite{semtner1976} (zero-layer theory)\newline PlaSim reference manual\cite{lunkeit2011} \\
\bottomrule
\end{tabularx}
\end{table}

\begin{figure}[!htbp]
\centering
\includegraphics[width=\linewidth,height=\textheight,keepaspectratio]{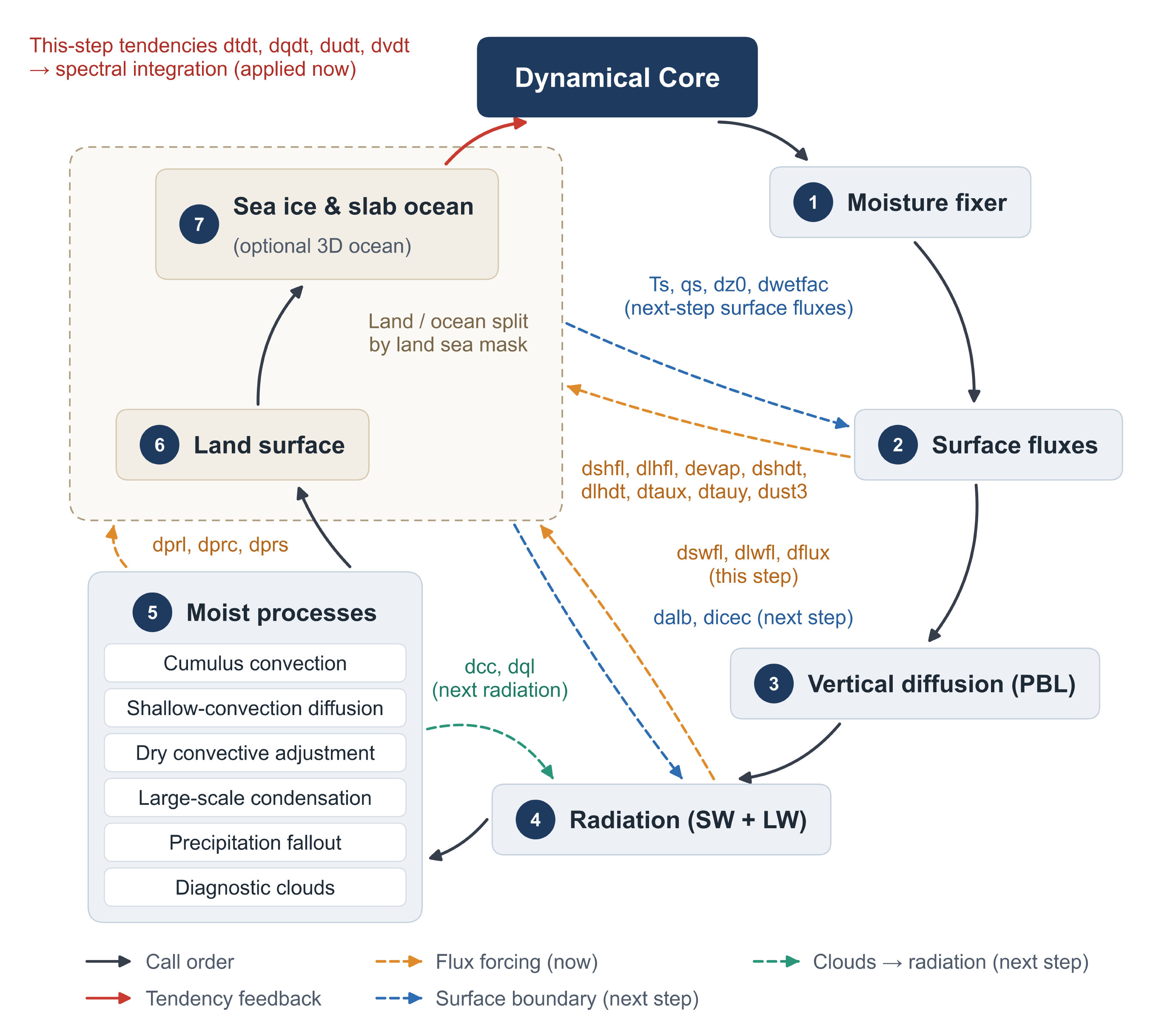}
\caption{\textbf{Module call order and inter-module variable exchange in PlaSTiC.}
Black solid arrows trace the sequential execution order within each coupled time step from the spectral dynamical core through (1)~moisture fixer, (2)~surface fluxes, (3)~vertical diffusion (PBL), (4)~shortwave and longwave radiation, (5)~moist processes (cumulus convection, shallow-convection diffusion, dry convective adjustment, large-scale condensation, precipitation fallout and diagnostic clouds), (6)~land surface and (7)~sea ice and slab ocean, where the surface components are partitioned by the land--sea mask.}
\label{si:fig:plastic-call-order}
\end{figure}

\clearpage
\subsection{Frozen vertical-diffusion exchange coefficients}
\label{si:sec:vdiff-stab}
This section details the mathematical and physical formulation of vertical turbulent diffusion in PlaSTiC, analyses why exact differentiation through state-dependent exchange coefficients amplifies adjoint gradients across multi-step assimilation windows, and establishes the contractive stability of the frozen-coefficient regularization summarized in Methods, Section~\ref{two_tricks}.

\paragraph{Continuous formulation and interior boundary conditions}
Vertical turbulent diffusion parametrizes subgrid vertical mixing of horizontal momentum $(u, v)$, specific humidity $q$ and temperature $T$ via a first-order $K$-closure\cite{louis1979}.
In height coordinates $z$, the prognostic tendencies are written as
\begin{equation}
  \frac{\partial u}{\partial t}
  = \frac{1}{\rho}\frac{\partial}{\partial z}\!\left(\rho K_m \frac{\partial u}{\partial z}\right),
  \qquad
  \frac{\partial v}{\partial t}
  = \frac{1}{\rho}\frac{\partial}{\partial z}\!\left(\rho K_m \frac{\partial v}{\partial z}\right),
  \qquad
  \frac{\partial q}{\partial t}
  = \frac{1}{\rho}\frac{\partial}{\partial z}\!\left(\rho K_h \frac{\partial q}{\partial z}\right),
  \label{eq:si-vdiff-cont-uvq}
\end{equation}
and, because adiabatic vertical displacement conserves potential temperature $\theta = T\sigma^{-\kappa}$,
\begin{equation}
  \frac{\partial T}{\partial t}
  = \frac{1}{\rho}\frac{\partial}{\partial z}\!\left(\rho K_h \sigma^\kappa \frac{\partial\theta}{\partial z}\right),
  \qquad
  \theta = T\sigma^{-\kappa}.
  \label{eq:si-vdiff-cont-T}
\end{equation}
Here $\rho$ is air density, $R_d$ is the dry-air gas constant, $c_{pd}$ is the specific heat of dry air at constant pressure, and $K_m$ and $K_h$ (in $\text{m}^2\,\text{s}^{-1}$) are the physical eddy diffusivities for momentum and for heat and moisture, respectively.

Model full levels are indexed from the model top downward as $k = 0, 1, \dots, L$ ($L = 36$ at T170/L37), separated by $L$ interior half-level interfaces $k + 1/2$ ($k = 0, \dots, L - 1$), with the model-top and surface boundaries denoted by $-1/2$ and $L + 1/2$.
Vertical diffusion governs only exchanges across interior interfaces between adjacent atmospheric layers, imposing zero turbulent flux at both boundaries:
\begin{equation}
  \mathcal{F}_{-1/2}^{(X)} = \mathcal{F}_{L+1/2}^{(X)} = 0,
  \qquad X \in \{u, v, q, T\}.
  \label{eq:si-vdiff-bc}
\end{equation}
Surface momentum stress, sensible heat and moisture exchange between the underlying surface and the lowest layer $k = L$ are evaluated beforehand by the surface-flux module (Supplementary Fig.~\ref{si:fig:plastic-call-order}) and folded into the pre-diffusion profile $\mathbf{X}^-$.
Consequently, vertical diffusion by itself strictly redistributes momentum and scalars within each atmospheric column without net column-integrated sources or sinks.

\paragraph{Gradient Richardson number in height and \texorpdfstring{$\sigma$}{sigma} coordinates}
The strength of turbulent mixing at each interior interface is controlled by the gradient Richardson number, which measures the competition between buoyant stratification and vertical wind shear:
\begin{equation}
  \mathrm{Ri}_g
  = \frac{g}{\theta}\,
    \frac{\partial\theta_v / \partial z}{\left|\partial\mathbf{V}/\partial z\right|^2},
  \qquad
  \theta_v = T\!\left[1 + \left(\frac{R_v}{R_d} - 1\right)q\right]\sigma^{-\kappa},
  \label{eq:si-vdiff-rig-z}
\end{equation}
where $g$ is gravitational acceleration, $\mathbf{V} = (u, v)$ is the horizontal wind vector, $R_v$ is the water-vapour gas constant and $\theta_v$ is virtual potential temperature.
Physically, $\mathrm{Ri}_g < 0$ indicates unstable stratification in which buoyancy actively generates turbulence, $\mathrm{Ri}_g \approx 0$ corresponds to nearly neutral shear-driven mixing, and $\mathrm{Ri}_g > 0$ denotes stable stratification in which buoyant restoring forces suppress turbulence as $\mathrm{Ri}_g$ grows.

To express $\mathrm{Ri}_g$ on PlaSTiC's $\sigma$ levels, hydrostatic balance $\partial p / \partial z = -\rho g$ and the ideal-gas law $\rho = \sigma p_s / (R_d T)$ give the coordinate metric
\begin{equation}
  \frac{\partial\sigma}{\partial z} = -C_\sigma,
  \qquad
  C_\sigma \equiv \frac{g\sigma}{R_d T} > 0,
  \qquad
  \frac{\partial}{\partial z} = -C_\sigma\frac{\partial}{\partial\sigma}.
  \label{eq:si-vdiff-metric}
\end{equation}
Applying the chain rule $\partial_z \theta_v = -C_\sigma \partial_\sigma \theta_v$ and $|\partial_z \mathbf{V}|^2 = C_\sigma^2 |\partial_\sigma \mathbf{V}|^2$ in Eq.~\eqref{eq:si-vdiff-rig-z}, cancelling one factor of $C_\sigma$ and using $T/\theta = \sigma^\kappa$ yields
\begin{equation}
  \mathrm{Ri}_g
  = -\frac{R_d\sigma^\kappa}{\sigma}\,
     \frac{\partial_\sigma \theta_v}{\left|\partial_\sigma\mathbf{V}\right|^2}.
  \label{eq:si-vdiff-rig-sigma}
\end{equation}
Discretizing onto interface $k + 1/2$ with layer-centre separation $\delta\sigma_{k+1/2} \equiv \sigma_{k+1} - \sigma_k > 0$ reverses the sign of the numerator because $\sigma$ increases downward with $k$: $-\partial_\sigma\theta_v|_{k+1/2} \approx (\theta_{v,k} - \theta_{v,k+1}) / \delta\sigma_{k+1/2}$.
In PlaSTiC (following PlaSiC), the shear magnitude is approximated from layer wind speeds $U_k = |\mathbf{V}_k| = \sqrt{u_k^2 + v_k^2}$ with a positive floor $U_{\min} = 1\;\text{m}\,\text{s}^{-1}$ to prevent division by zero when adjacent layers share the same speed:
\begin{equation}
\begin{aligned}
  \mathrm{Ri}_{k+1/2}
  &= \frac{R_d \sigma_{k+1/2}^\kappa}{\sigma_{k+1/2}}\,
     \frac{(\theta_{v,k} - \theta_{v,k+1}) / \delta\sigma_{k+1/2}}
          {\bigl[\max\!\left(U_{\min},\, |U_{k+1} - U_k|\right) / \delta\sigma_{k+1/2}\bigr]^2} \\[4pt]
  &= \frac{R_d \sigma_{k+1/2}^{\kappa - 1}\,\delta\sigma_{k+1/2}\,(\theta_{v,k} - \theta_{v,k+1})}
          {\bigl[\max\!\left(U_{\min},\, |U_{k+1} - U_k|\right)\bigr]^2}.
\end{aligned}
  \label{eq:si-vdiff-ri-disc}
\end{equation}

\paragraph{Blackadar mixing length and Louis stability functions}
The physical eddy diffusivities combine a mixing length $l_x$, the vertical wind shear $S = |\partial\mathbf{V}/\partial z|$ and a dimensionless stability function $f_x(\mathrm{Ri}_g)$:
\begin{equation}
  K_x = l_x^2 S f_x(\mathrm{Ri}_g),
  \qquad x \in \{m, h\}.
  \label{eq:si-vdiff-K}
\end{equation}
The eddy length scale follows Blackadar's harmonic interpolation between surface-limited and free-tropospheric asymptotic scales\cite{blackadar1962},
\begin{equation}
  \frac{1}{l_x} = \frac{1}{\kappa_{\mathrm{vK}} z} + \frac{1}{\lambda_x}
  \quad\Longleftrightarrow\quad
  l_x = \frac{\lambda_x \kappa_{\mathrm{vK}} z}{\lambda_x + \kappa_{\mathrm{vK}} z},
  \qquad x \in \{m, h\},
  \label{eq:si-vdiff-blackadar}
\end{equation}
where $\kappa_{\mathrm{vK}} = 0.4$ is the von K\'arm\'an constant (distinct from $\kappa = R_d / c_{pd}$), $\lambda_m = 160\;\text{m}$ and $\lambda_h = \lambda_m\sqrt{3d/2}$ ($\approx 438\;\text{m}$ for $d = 5$).
Thus $l_x \approx \kappa_{\mathrm{vK}} z$ close to the surface ($z \ll \lambda_x / \kappa_{\mathrm{vK}}$) and saturates at $l_x \to \lambda_x$ aloft ($z \gg \lambda_x / \kappa_{\mathrm{vK}}$).
On the fixed $\sigma$ grid, interface heights $z_{k+1/2} = -(R_d T_{\mathrm{ref}}/g)\ln\sigma_{k+1/2}$ and level separations $\Delta z_{k+1/2} = (R_d T_{\mathrm{ref}}/g)\ln(\sigma_{k+1}/\sigma_k)$ are precomputed from an isothermal reference atmosphere with $T_{\mathrm{ref}} = 250\;\text{K}$, so $l_{m,k+1/2}$ and $l_{h,k+1/2}$ depend only on the vertical coordinate.

The stability functions adopt the Louis formulation with default parameters $b = c = d = 5$\cite{louis1979}.
For unstable stratification ($\mathrm{Ri}_g \le 0$), define the geometric factor
\begin{equation}
  G(l, z, \Delta z)
  = \frac{l^2}{(\Delta z)^{3/2} z^{1/2}}
    \left[\left(\frac{z + \Delta z}{z}\right)^{1/3} - 1\right]^{3/2}
  \label{eq:si-vdiff-G}
\end{equation}
and denominators $D_x = 1 + 3bc\sqrt{-\mathrm{Ri}_g}\,G(l_x, z, \Delta z)$ ($x \in \{m, h\}$); then
\begin{equation}
  f_h(\mathrm{Ri}_g) = 1 - \frac{3b\,\mathrm{Ri}_g}{D_h},
  \qquad
  f_m(\mathrm{Ri}_g) = 1 - \frac{2b\,\mathrm{Ri}_g}{D_m}
  \qquad (\mathrm{Ri}_g \le 0),
  \label{eq:si-vdiff-f-unstable}
\end{equation}
both exceeding unity when $\mathrm{Ri}_g < 0$.
For stable stratification ($\mathrm{Ri}_g > 0$), setting $s = \sqrt{1 + d\,\mathrm{Ri}_g}$ gives
\begin{equation}
  f_h(\mathrm{Ri}_g) = \frac{1}{1 + 3b\,\mathrm{Ri}_g\,s},
  \qquad
  f_m(\mathrm{Ri}_g) = \frac{1}{1 + 2b\,\mathrm{Ri}_g / s}
  \qquad (\mathrm{Ri}_g > 0),
  \label{eq:si-vdiff-f-stable}
\end{equation}
both decaying monotonically towards zero as $\mathrm{Ri}_g$ increases, with scalar mixing suppressed more strongly than momentum mixing.
At neutral stratification ($\mathrm{Ri}_g = 0$), the two branches match continuously in both value and first derivative:
\begin{equation}
  f_h(0) = f_m(0) = 1,
  \qquad
  f_h'(0^\pm) = -3b = -15,
  \qquad
  f_m'(0^\pm) = -2b = -10.
  \label{eq:si-vdiff-f-neutral}
\end{equation}

\paragraph{Coordinate transformation and implicit tridiagonal discretization}
Converting the height-coordinate diffusion operator to discrete $\sigma$-level equations distinguishes three related quantities: the physical diffusivity $K_x$ ($\text{m}^2\,\text{s}^{-1}$), the $\sigma$-coordinate diffusivity $B_x$ ($\text{s}^{-1}$) and the dimensionless interface coupling coefficient $A^{(x)}$ ($1$).
Substituting Eq.~\eqref{eq:si-vdiff-metric} into Eq.~\eqref{eq:si-vdiff-cont-uvq} for $X \in \{u, v, q\}$ gives
\begin{equation}
  \frac{\partial X}{\partial t}
  = \frac{C_\sigma}{\rho}\frac{\partial}{\partial\sigma}\!\left(\rho K_x C_\sigma \frac{\partial X}{\partial\sigma}\right).
\end{equation}
Because $C_\sigma / \rho = g / p_s$ is independent of $\sigma$ within a column and $\rho C_\sigma = g p_s \sigma^2 / (R_d^2 T^2)$, the surface pressure cancels and the diffusion equation reduces to
\begin{equation}
  \frac{\partial X}{\partial t}
  = \frac{\partial}{\partial\sigma}\!\left(B_x \frac{\partial X}{\partial\sigma}\right),
  \qquad
  B_{x,k+1/2} = \left(\frac{g\sigma_{k+1/2}}{R_d T_{k+1/2}}\right)^2 K_{x,k+1/2},
  \label{eq:si-vdiff-B}
\end{equation}
where $T_{k+1/2}$ is the thickness-weighted interface temperature
\begin{equation}
  T_{k+1/2}
  = \frac{T_k \Delta\sigma_{k+1} + T_{k+1}\Delta\sigma_k}{\Delta\sigma_k + \Delta\sigma_{k+1}},
  \label{eq:si-vdiff-Thalf}
\end{equation}
and $\Delta\sigma_k$ denotes the thickness of layer $k$ between its upper and lower interfaces (distinct from the centre-to-centre spacing $\delta\sigma_{k+1/2}$).

Approximating the interface flux as $\mathcal{F}_{k+1/2}^{(X)} = B_{x,k+1/2}(X_{k+1} - X_k) / \delta\sigma_{k+1/2}$ and integrating $\partial_t X = \partial_\sigma \mathcal{F}^{(X)}$ across layer $k$ with backward Euler over the leapfrog physics step $\Delta t_* = 2\Delta t$ yields
\begin{equation}
  \Delta\sigma_k\,\frac{X_k^+ - X_k^-}{\Delta t_*}
  = \mathcal{F}_{k+1/2}^{(X),+} - \mathcal{F}_{k-1/2}^{(X),+},
  \label{eq:si-vdiff-budget}
\end{equation}
where superscripts $-$ and $+$ denote the pre- and post-diffusion column profiles.
Absorbing $\Delta t_* / \delta\sigma_{k+1/2}$ into $B_{x,k+1/2}$ defines the dimensionless interface coupling coefficient
\begin{equation}
  A_{k+1/2}^{(x)}
  = \frac{\Delta t_*}{\delta\sigma_{k+1/2}} B_{x,k+1/2}
  = \frac{\Delta t_*}{\delta\sigma_{k+1/2}}
    \left(\frac{g\sigma_{k+1/2}}{R_d T_{k+1/2}}\right)^2 K_{x,k+1/2},
  \qquad x \in \{m, h\}.
  \label{eq:si-vdiff-A-def}
\end{equation}
Inserting Eq.~\eqref{eq:si-vdiff-K} together with the discretized height-coordinate shear $S_{k+1/2} = \frac{g\sigma_{k+1/2}}{R_d T_{k+1/2}}\frac{\max(U_{\min},\,|U_{k+1} - U_k|)}{\delta\sigma_{k+1/2}}$ yields the closed-form exchange coefficient evaluated in PlaSTiC:
\begin{equation}
  A_{k+1/2}^{(x)}
  = \frac{g^3 \Delta t_*\,\sigma_{k+1/2}^3}{R_d^3 T_{k+1/2}^3\,\delta\sigma_{k+1/2}}\,
    l_{x,k+1/2}^2\,f_x(\mathrm{Ri}_{k+1/2})\,
    \frac{\max\!\left(U_{\min},\, |U_{k+1} - U_k|\right)}{\delta\sigma_{k+1/2}},
  \label{eq:si-vdiff-A-full}
\end{equation}
for $x \in \{m, h\}$, which satisfies $A_{k+1/2}^{(x)} \ge 0$ everywhere.
Substituting $\Delta t_*\,\mathcal{F}_{k+1/2}^{(X),+} = A_{k+1/2}^{(x)}(X_{k+1}^+ - X_k^+)$ into Eq.~\eqref{eq:si-vdiff-budget} produces the tridiagonal system for momentum ($X \in \{u, v\}$, $x = m$) and specific humidity ($X = q$, $x = h$):
\begin{equation}
  -A_{k-1/2}^{(x)} X_{k-1}^+
  + \bigl(\Delta\sigma_k + A_{k-1/2}^{(x)} + A_{k+1/2}^{(x)}\bigr) X_k^+
  - A_{k+1/2}^{(x)} X_{k+1}^+
  = \Delta\sigma_k X_k^-,
  \label{eq:si-vdiff-row-uvq}
\end{equation}
for $k = 0, \dots, L$, with $A_{-1/2}^{(x)} = A_{L+1/2}^{(x)} = 0$ enforcing the zero-flux boundaries in Eq.~\eqref{eq:si-vdiff-bc} at the top ($k = 0$) and bottom ($k = L$) layers.

For temperature ($X = T$), transforming Eq.~\eqref{eq:si-vdiff-cont-T} into $\sigma$ coordinates gives $\partial_t T = \partial_\sigma(B_h \sigma^\kappa \partial_\sigma \theta)$.
Defining the Exner factors $\Pi_k = \sigma_k^\kappa$ on full levels and $\Pi_{k+1/2} = \sigma_{k+1/2}^\kappa$ on half-level interfaces, the heat coupling coefficient and interface exchange over one step are
\begin{equation}
\begin{aligned}
  H_{k+1/2} &= A_{k+1/2}^{(h)} \Pi_{k+1/2}, \\[3pt]
  \Delta t_*\,\mathcal{F}_{k+1/2}^{(T),+}
  &= H_{k+1/2}\bigl(\theta_{k+1}^+ - \theta_k^+\bigr)
   = H_{k+1/2}\!\left(\frac{T_{k+1}^+}{\Pi_{k+1}} - \frac{T_k^+}{\Pi_k}\right).
\end{aligned}
  \label{eq:si-vdiff-heat-flux}
\end{equation}
Because $\Pi_{k+1/2}$ sits at the interface whereas $\Pi_k$ sits at the full level, the two factors do not cancel.
Keeping the prognostic variable $T_k$ on the left-hand side of the layer budget $\Delta\sigma_k(T_k^+ - T_k^-) = \Delta t_*(\mathcal{F}_{k+1/2}^{(T),+} - \mathcal{F}_{k-1/2}^{(T),+})$ yields
\begin{equation}
  -\frac{H_{k-1/2}}{\Pi_{k-1}} T_{k-1}^+
  + \left(\Delta\sigma_k + \frac{H_{k-1/2} + H_{k+1/2}}{\Pi_k}\right) T_k^+
  - \frac{H_{k+1/2}}{\Pi_{k+1}} T_{k+1}^+
  = \Delta\sigma_k T_k^-,
  \label{eq:si-vdiff-row-T}
\end{equation}
for $k = 0, \dots, L$, with $H_{-1/2} = H_{L+1/2} = 0$.

Collecting all $L + 1$ layers writes every vertical-diffusion solve in the compact tridiagonal matrix form introduced in Methods:
\begin{equation}
  \mathbf{L}_X \mathbf{X}^+ = \mathbf{D}_\sigma \mathbf{X}^-,
  \qquad
  \mathbf{D}_\sigma = \operatorname{diag}(\Delta\sigma_0, \dots, \Delta\sigma_L),
  \label{eq:si-vdiff-matrix}
\end{equation}
where each row takes the standard tridiagonal form $-a_k X_{k-1}^+ + b_k X_k^+ - c_k X_{k+1}^+ = r_k$ with $r_k = \Delta\sigma_k X_k^-$,
\begin{equation}
  \mathbf{L}_X
  = \begin{bmatrix}
      b_0 & -c_0 & 0 & \cdots & 0 \\
      -a_1 & b_1 & -c_1 & \ddots & \vdots \\
      0 & -a_2 & b_2 & \ddots & 0 \\
      \vdots & \ddots & \ddots & \ddots & -c_{L-1} \\
      0 & \cdots & 0 & -a_L & b_L
    \end{bmatrix},
  \label{eq:si-vdiff-tridiag}
\end{equation}
and $(a_k, b_k, c_k)$ read directly from Eq.~\eqref{eq:si-vdiff-row-uvq} for $X \in \{u, v, q\}$ or from Eq.~\eqref{eq:si-vdiff-row-T} for $X = T$.

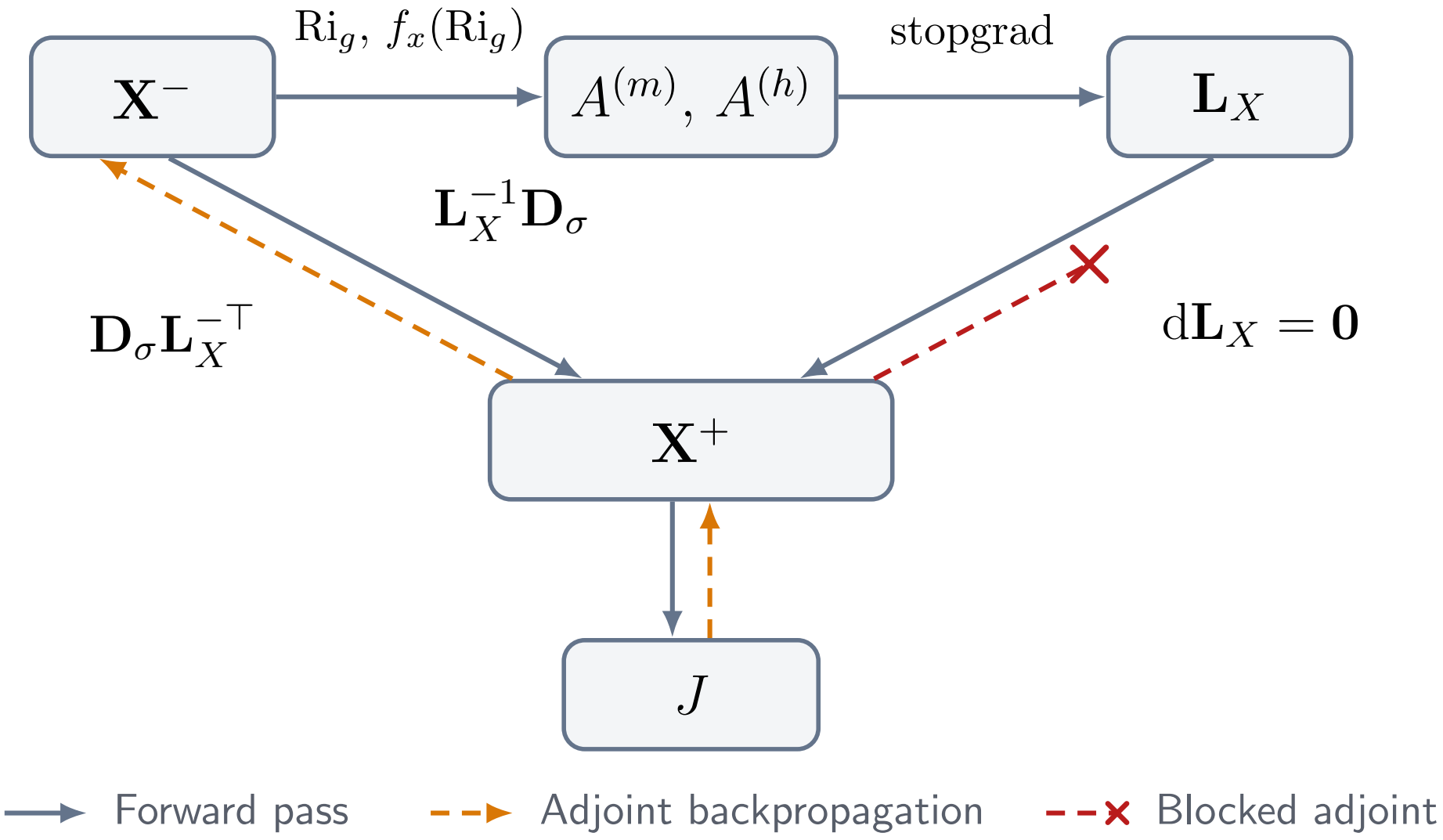
\begin{figure}[!htbp]
\centering
\begin{tikzpicture}[
  >=Latex,
  cgNode/.style={
    rectangle,
    rounded corners=5pt,
    draw=cgFwd,
    fill=cgFill,
    line width=1.05pt,
    align=center,
    font=\large,
    inner sep=4pt
  },
  cgFwdArrow/.style={
    ->,
    draw=cgFwd,
    line width=1.15pt,
    >={Latex[length=6.5pt,width=5pt]}
  },
  cgAdjArrow/.style={
    ->,
    draw=cgAdj,
    dashed,
    dash pattern=on 4.5pt off 3pt,
    line width=1.15pt,
    >={Latex[length=6.5pt,width=5pt]}
  },
  cgBlockArrow/.style={
    draw=cgBlock,
    dashed,
    dash pattern=on 4.5pt off 3pt,
    line width=1.15pt
  },
  cgEdgeLabel/.style={
    font=\normalsize,
    text=black
  },
  cgSmallLabel/.style={
    font=\small,
    text=black
  }
]
  \definecolor{cgFill}{RGB}{243,245,247}
  \definecolor{cgFwd}{RGB}{100,116,139}
  \definecolor{cgAdj}{RGB}{217,119,6}
  \definecolor{cgBlock}{RGB}{185,28,28}
  \definecolor{cgMuted}{RGB}{88,94,106}

  \node[cgNode, minimum width=2.05cm, minimum height=1.0cm] (Xminus) at (-4.55, 3.70) {$\mathbf{X}^-$};
  \node[cgNode, minimum width=2.45cm, minimum height=1.0cm] (Acoef)  at (0,     3.70) {$A^{(m)},\, A^{(h)}$};
  \node[cgNode, minimum width=2.05cm, minimum height=1.0cm] (Lx)     at (4.55,  3.70) {$\mathbf{L}_X$};

  \node[cgNode, minimum width=3.40cm, minimum height=1.0cm] (Xplus)  at (0,     0.80) {$\mathbf{X}^+$};
  \node[cgNode, minimum width=2.15cm, minimum height=0.92cm] (J)     at (0,    -1.35) {$J$};

  \draw[cgFwdArrow] (Xminus.east) -- (Acoef.west)
    node[cgSmallLabel, midway, above=6pt] {$\mathrm{Ri}_g,\, f_x(\mathrm{Ri}_g)$};

  \draw[cgFwdArrow] (Acoef.east) -- (Lx.west)
    node[cgSmallLabel, midway, above=6pt] {$\operatorname{stopgrad}$};

  \draw[cgFwdArrow] ([xshift=4pt]Xminus.south) -- ([xshift=-26pt]Xplus.north)
    node[cgEdgeLabel, midway, above right=2pt and 5pt] {$\mathbf{L}_X^{-1}\mathbf{D}_\sigma$};
  \draw[cgAdjArrow] ([xshift=-43pt]Xplus.north) -- ([xshift=-13pt]Xminus.south)
    node[cgEdgeLabel, midway, below left=4pt and 7pt] {$\mathbf{D}_\sigma\mathbf{L}_X^{-\top}$};

  \draw[cgFwdArrow] ([xshift=-4pt]Lx.south) -- ([xshift=26pt]Xplus.north);
  \coordinate (blkStart) at ([xshift=44pt]Xplus.north);
  \coordinate (blkTarget) at ([xshift=14pt]Lx.south);
  \path (blkStart) -- (blkTarget) coordinate[pos=0.52] (blkStop);
  \draw[cgBlockArrow] (blkStart) -- (blkStop);
  \draw[cgBlock, line width=1.4pt, line cap=round]
    ([xshift=-4.0pt,yshift=-4.0pt]blkStop) -- ([xshift=4.0pt,yshift=4.0pt]blkStop)
    ([xshift=-4.0pt,yshift=4.0pt]blkStop) -- ([xshift=4.0pt,yshift=-4.0pt]blkStop);
  \node[cgEdgeLabel, below right=5pt and 9pt] at (blkStop) {$\mathrm{d}\mathbf{L}_X = \mathbf{0}$};

  \draw[cgFwdArrow] ([xshift=-4.5pt]Xplus.south) -- ([xshift=-4.5pt]J.north);
  \draw[cgAdjArrow] ([xshift=4.5pt]J.north) -- ([xshift=4.5pt]Xplus.south);

  \begin{scope}[shift={(-0.25,-2.35)}]
    \draw[cgFwdArrow] (-5.55,0) -- (-4.85,0);
    \node[anchor=west, font=\small\sffamily, text=cgMuted] at (-4.78,0) {Forward pass};
    \draw[cgAdjArrow] (-1.95,0) -- (-1.25,0);
    \node[anchor=west, font=\small\sffamily, text=cgMuted] at (-1.18,0) {Adjoint backpropagation};
    \draw[cgBlockArrow] (3.25,0) -- (3.85,0);
    \draw[cgBlock, line width=1.25pt, line cap=round]
      (3.77,-0.08) -- (3.93,0.08)
      (3.77,0.08) -- (3.93,-0.08);
    \node[anchor=west, font=\small\sffamily, text=cgMuted] at (4.02,0) {Blocked adjoint};
  \end{scope}
\end{tikzpicture}
\caption{\textbf{Local computational graph of the regularized vertical-diffusion solver.}
Solid slate arrows trace the forward pass from the pre-diffusion column profiles $\mathbf{X}^-$ ($X \in \{u, v, q, T\}$) along two pathways into the implicit tridiagonal solve $\mathbf{L}_X\mathbf{X}^+ = \mathbf{D}_\sigma\mathbf{X}^-$ (Eq.~\eqref{eq:si-vdiff-matrix}) and onward to the scalar assimilation cost $J$: directly via the input-profile right-hand side, and indirectly through online evaluation of the gradient Richardson number $\mathrm{Ri}_g$, Louis stability functions $f_x(\mathrm{Ri}_g)$ and dimensionless exchange coefficients $(A^{(m)}, A^{(h)})$ (Eqs.~\eqref{eq:si-vdiff-ri-disc}--\eqref{eq:si-vdiff-A-full}) that assemble $\mathbf{L}_X$.
During backward replay, the checkpointed coefficients $(A^{(m)}, A^{(h)})$ are supplied as detached constants ($\operatorname{stopgrad}$), setting $\mathrm{d}\mathbf{L}_X = \mathbf{0}$ and blocking adjoint propagation along the exchange-coefficient pathway (dashed crimson line with cross).
Dashed orange arrows trace reverse-mode adjoint backpropagation from $J$ through the incoming cotangent $\bar{\mathbf{X}}^+$ exclusively along the active input-profile transport branch, where forward tangent-linear propagation applies $\mathbf{L}_X^{-1}\mathbf{D}_\sigma$ (Eq.~\eqref{eq:si-vdiff-tlm}) and reverse-mode differentiation through the Thomas algorithm automatically applies its exact transpose $\mathbf{D}_\sigma\mathbf{L}_X^{-\top}$ (Eq.~\eqref{eq:si-vdiff-adj}).}
\label{si:fig:vdiff-comp-graph}
\end{figure}

\paragraph{Regularization of the vertical-diffusion exchange coefficients}
Differentiating the implicit column system~\eqref{eq:si-vdiff-matrix} by the product rule yields $(\mathrm{d}\mathbf{L}_X)\mathbf{X}^+ + \mathbf{L}_X\,\mathrm{d}\mathbf{X}^+ = \mathbf{D}_\sigma\,\mathrm{d}\mathbf{X}^-$, and thus Methods Eq.~\eqref{eq:vdiff-diff-main}:
\begin{equation}
  \mathrm{d}\mathbf{X}^+
  = \underbrace{\mathbf{L}_X^{-1}\mathbf{D}_\sigma\,\mathrm{d}\mathbf{X}^-}_{\text{input-profile transport}}
    - \underbrace{\mathbf{L}_X^{-1}(\mathrm{d}\mathbf{L}_X)\mathbf{X}^+}_{\text{exchange-coefficient variation}}.
  \label{eq:si-vdiff-tlm}
\end{equation}
The two contributions have fundamentally different stability properties.
Whereas the first term $\mathbf{L}_X^{-1}\mathbf{D}_\sigma\,\mathrm{d}\mathbf{X}^-$ acts as a stable linear vertical-mixing operator, the second term $-\mathbf{L}_X^{-1}(\mathrm{d}\mathbf{L}_X)\mathbf{X}^+$ acts as a state-dependent forcing driven by perturbations in the turbulent mixing coefficients themselves; near neutral stratification, steep derivatives of the Louis stability functions $f_x(\mathrm{Ri}_g)$ (Eq.~\eqref{eq:si-vdiff-f-neutral}) amplify small perturbations in temperature, humidity and wind shear through $\mathrm{Ri}_{k+1/2}$ (Eq.~\eqref{eq:si-vdiff-ri-disc}) into large variations $\mathrm{d}\mathbf{L}_X$.
To eliminate this unstable derivative pathway without altering the nonlinear forecast, PlaSTiC freezes the exchange coefficients along each forward trajectory during reverse-mode differentiation.
Specifically, during every forward integration under \texttt{torch.no\_grad()} (including every L-BFGS line-search evaluation), PlaSTiC computes $A^{(m)}$ and $A^{(h)}$ online from the evolving atmospheric state at every time step via Eqs.~\eqref{eq:si-vdiff-ri-disc}--\eqref{eq:si-vdiff-A-full} and stores them alongside the step-input checkpoints.
During each replayed step of the backward pass, the saved tensors $(A^{(m)}, A^{(h)})$ are supplied to the vertical-diffusion solver as detached constants---equivalently inserting a $\operatorname{stopgrad}$ (\texttt{.detach()}) barrier before assembling $\mathbf{L}_X$ in the local computational graph (Supplementary Fig.~\ref{si:fig:vdiff-comp-graph}).
This leaves the forward tridiagonal solve $\mathbf{L}_X \mathbf{X}^+ = \mathbf{D}_\sigma \mathbf{X}^-$ strictly unchanged while setting $\mathrm{d}\mathbf{L}_X = \mathbf{0}$ identically in Eq.~\eqref{eq:si-vdiff-tlm}, blocking backpropagation along the exchange-coefficient pathway and reducing the tangent-linear map to $\mathrm{d}\mathbf{X}^+ = \mathbf{L}_X^{-1}\mathbf{D}_\sigma\,\mathrm{d}\mathbf{X}^-$.
During reverse-mode backpropagation from the scalar objective $J$, any incoming cotangent vector $\bar{\mathbf{X}}^+ = \partial J / \partial \mathbf{X}^+$ therefore propagates exclusively along the active input-profile transport branch as
\begin{equation}
  \bar{\mathbf{X}}^- = \mathbf{D}_\sigma \mathbf{L}_X^{-\top}\bar{\mathbf{X}}^+.
  \label{eq:si-vdiff-adj}
\end{equation}

In practice, PyTorch computes Eq.~\eqref{eq:si-vdiff-adj} automatically by applying reverse-mode AD directly through the Thomas-algorithm elimination and back-substitution with the frozen coefficients, preserving the exact transpose structure (including the asymmetric Exner weighting in $\mathbf{L}_T^{-\top}$).
Under this regularization, (i) sensitivities to momentum, humidity and heat continue to mix vertically with flow-dependent strengths recorded along the full nonlinear trajectory, (ii) all derivative pathways through frictional dissipative heating with respect to $(u^-, v^-, q^-)$ remain active, (iii) the nonlinear forward model and cost function $J(\mathbf{x}_0)$ are completely unchanged, and (iv) the regularized tangent-linear operator $\widetilde{\mathbf{M}}$ and its reverse-mode adjoint $\widetilde{\mathbf{M}}^*$ remain exact transposes to FP32 machine precision (Supplementary Section~\ref{si:sec:tlm-adjoint}).

\clearpage
\subsection{Bounded Kuo convective-closure derivative}
\label{si:sec:kuo-stab}
This section details the mathematical and physical formulation of the modified Kuo deep-convection scheme in PlaSTiC, explains why unregularized differentiation blows up in weakly buoyant or nearly saturated columns, and derives the bounded straight-through derivative surrogate summarized in Methods, Section~\ref{two_tricks}.

\paragraph{Basics}
Deep convection acts over the leapfrog physics interval $\tau = 2\Delta t$ (identical to $\Delta t_*$ in Section~\ref{si:sec:vdiff-stab}).
Before entering the moist-physics package (Supplementary Fig.~\ref{si:fig:plastic-call-order}), PlaSTiC forms the pre-convection environmental state by advancing $(T, q)$ with the tendencies already accumulated by surface fluxes, vertical diffusion and radiation:
\begin{equation}
  (T_e)_l = T_l + \tau \dot{T}_{\mathrm{pre},l},
  \qquad
  (q_e)_l = q_l + \tau \dot{q}_{\mathrm{pre},l},
  \label{eq:si-kuo-env}
\end{equation}
with model layers $l$ indexed from the model top downward and full-level pressure $p_l = p_s \sigma_l$.
Saturation vapour pressure uses the Tetens formula,
\begin{equation}
  e_s(T) = a_1 \exp\!\left(a_2\,\frac{T - T_m}{T - a_3}\right),
  \label{eq:si-kuo-tetens}
\end{equation}
with $a_1 = 610.78\;\text{Pa}$, $a_2 = 17.2693882$, $a_3 = 35.86\;\text{K}$ and $T_m = 273.16\;\text{K}$.
With gas-constant ratio $\epsilon = R_d / R_v$, auxiliary mixing-ratio scale $\eta_s = \epsilon e_s / p$ and correction factor $C_q = p / [p - (1 - \epsilon)e_s] = [1 - (1/\epsilon - 1)\eta_s]^{-1}$, the saturation specific humidity and its isobaric temperature derivative are
\begin{equation}
  q_s(T, p) = \frac{\epsilon e_s(T)}{p - (1 - \epsilon)e_s(T)} = \eta_s C_q,
  \qquad
  \frac{\mathrm{d}q_s}{\mathrm{d}T}
  = q_s C_q\,\frac{a_2(T_m - a_3)}{(T - a_3)^2}.
  \label{eq:si-kuo-qs}
\end{equation}

Whenever a trial parcel state $(T^{\mathrm{Ad}}, q^{\mathrm{Ad}})$ becomes supersaturated ($q^{\mathrm{Ad}} > q_s(T^{\mathrm{Ad}}, p)$), condensation reduces $q^{\mathrm{Ad}}$ by $\delta q > 0$ and releases latent heat $L\,\delta q / c_p$, raising $q_s$ and creating a negative thermodynamic feedback.
Linearizing $q^* = q^{\mathrm{Ad}} - \delta q = q_s(T^{\mathrm{Ad}} + (L/c_p)\delta q,\, p)$ to first order gives the standard saturation adjustment,
\begin{equation}
  \delta q
  = \frac{q^{\mathrm{Ad}} - q_s(T^{\mathrm{Ad}}, p)}
         {1 + \dfrac{L}{c_p}\dfrac{\mathrm{d}q_s}{\mathrm{d}T}},
  \qquad
  q^* = q^{\mathrm{Ad}} - \delta q,
  \qquad
  T^* = T^{\mathrm{Ad}} + \frac{L}{c_p}\delta q,
  \label{eq:si-kuo-satadj}
\end{equation}
which PlaSTiC iterates twice to remove residual supersaturation, using the latent heat of vaporization $L = L_v$ for $T \ge T_m$, the latent heat of sublimation $L = L_s$ for $T < T_m$ and the moist specific heat $c_p(q) = c_{pd}[1 + (c_{pv}/c_{pd} - 1)q]$.

To locate a candidate cumulus cloud, the scheme searches upward from low levels for the lowest source layer receiving a positive large-scale moisture supply rate $A_q > 0$ (including surface initiation when the lowest layer has $A_q > 0$ and dry-adiabatically lifted surface air is buoyant relative to that layer).
From this lifting level $\sigma_{\mathrm{Lift}}$, the parcel ascends layer by layer from level $l + 1$ to level $l$ via a dry-adiabatic lift,
\begin{equation}
  \bigl(T_{\mathrm{cl}}^{\mathrm{Ad}}\bigr)_l
  = (T_{\mathrm{cl}})_{l+1}\!\left(\frac{\sigma_l}{\sigma_{l+1}}\right)^\kappa,
  \qquad
  \bigl(q_{\mathrm{cl}}^{\mathrm{Ad}}\bigr)_l = (q_{\mathrm{cl}})_{l+1},
  \label{eq:si-kuo-lift}
\end{equation}
followed by the two-step saturation adjustment~\eqref{eq:si-kuo-satadj} whenever $(q_{\mathrm{cl}}^{\mathrm{Ad}})_l > q_s((T_{\mathrm{cl}}^{\mathrm{Ad}})_l, p_l)$ to obtain the moist-adiabatic parcel state $((T_{\mathrm{cl}})_l, (q_{\mathrm{cl}})_l)$.
The first saturated, positively buoyant level ($(T_{\mathrm{cl}})_l > (T_e)_l$) marks cloud base $\sigma_{\mathrm{Base}}$, and the parcel continues ascending until either condensation ceases or positive buoyancy is lost, defining cloud top $\sigma_{\mathrm{Top}}$.
Let $\mathcal{C}$ denote the resulting set of active cloud layers between $\sigma_{\mathrm{Top}}$ and $\sigma_{\mathrm{Base}}$.

\paragraph{Moisture-convergence closure and \texorpdfstring{$\beta$}{beta} partitioning}
Unlike CAPE-relaxation or mass-flux closures, the Kuo scheme uses the column-integrated moisture supply feeding the candidate cloud between $\sigma_{\mathrm{Top}}$ and $\sigma_{\mathrm{Lift}}$ over one step $\tau$ to set the total magnitude of convective adjustment\cite{kuo1974,anthes1977}:
\begin{equation}
  I = \frac{\tau p_s}{g}\int_{\sigma_{\mathrm{Top}}}^{\sigma_{\mathrm{Lift}}} A_q\,\mathrm{d}\sigma,
  \qquad
  E_I = L_v I,
  \label{eq:si-kuo-supply}
\end{equation}
where $A_q$ combines large-scale advective moisture convergence and pre-accumulated physical moisture tendencies (including surface evaporation in the lowest layer), and $E_I$ is the corresponding latent-heat scale.
Deep convection activates only when $I > 0$; columns with non-positive moisture supply or cloud tops below the deep-convection pressure threshold instead enter the shallow-convection diffusion branch.

Within each cloud layer $l \in \mathcal{C}$, the vertical structure of convective heating and moistening is shaped by the lifted-parcel temperature excess and the environmental saturation deficit:
\begin{equation}
  \Delta T_l = (T_{\mathrm{cl}})_l - (T_e)_l,
  \qquad
  \Delta q_l = \max\!\left[q_s\!\left((T_e)_l, p_l\right) - (q_e)_l,\, 0\right].
  \label{eq:si-kuo-profiles}
\end{equation}
Integrating these profiles across the cloud depth defines the column heating and moistening adjustment capacities,
\begin{equation}
\begin{aligned}
  E_T
  &= \frac{p_s}{g}\int_{\sigma_{\mathrm{Top}}}^{\sigma_{\mathrm{Base}}} c_p \Delta T\,\mathrm{d}\sigma
   = \sum_{l \in \mathcal{C}} \mu_{T,l}\,\Delta T_l, \\[4pt]
  E_q
  &= \frac{p_s}{g}\int_{\sigma_{\mathrm{Top}}}^{\sigma_{\mathrm{Base}}} L_v \Delta q\,\mathrm{d}\sigma
   = \sum_{l \in \mathcal{C}} \mu_{q,l}\,\Delta q_l,
\end{aligned}
  \label{eq:si-kuo-capacities}
\end{equation}
with positive discrete layer energy weights $\mu_{T,l} = (p_s/g)\,c_{p,l}\Delta\sigma_l$ and $\mu_{q,l} = (p_s/g)\,L_v\Delta\sigma_l$.
(In code, the common column factor $p_s / g$ cancels identically between $E_I$ and $E_X$.)

In the modified Kuo closure\cite{kuo1974,anthes1977}, the supplied latent energy $E_I$ is partitioned into a fraction $\beta$ that moistens the environment ($\mathcal{E}_q = \beta E_I$) and a fraction $1 - \beta$ that condenses to warm the column and generate precipitation ($\mathcal{E}_T = (1 - \beta)E_I$).
From the mass-weighted cloud-layer mean environmental relative humidity,
\begin{equation}
  \overline{\mathrm{RH}}
  = \frac{\int_{\sigma_{\mathrm{Top}}}^{\sigma_{\mathrm{Base}}}
          \min\!\left[1,\, q_e/q_s(T_e, p)\right]\mathrm{d}\sigma}
         {\int_{\sigma_{\mathrm{Top}}}^{\sigma_{\mathrm{Base}}}\mathrm{d}\sigma},
  \qquad
  \beta = \left(1 - \overline{\mathrm{RH}}\right)^3,
  \label{eq:si-kuo-beta}
\end{equation}
which is the standard $\mathrm{RH}_c = 0$, $n = 3$ form of $\beta = [(1 - \overline{\mathrm{RH}})/(1 - \mathrm{RH}_c)]^n$: drier columns allocate more moisture to pre-moistening the environment ($\beta$ large), whereas nearly saturated columns convert most of $E_I$ into condensation and latent heating ($\beta$ small).

Scaling each profile by the ratio of allocated energy to column capacity defines the dimensionless closure multipliers $a_T$ and $a_q$,
\begin{equation}
  a_T = \frac{\mathcal{E}_T}{E_T} = \frac{(1 - \beta)E_I}{E_T},
  \qquad
  a_q = \frac{\mathcal{E}_q}{E_q} = \frac{\beta E_I}{E_q},
  \label{eq:si-kuo-factors}
\end{equation}
and yields the cloud-layer convective increments for $X \in \{T, q\}$,
\begin{equation}
  \Delta X_l^{\mathrm{cl}}
  = a_X \Delta X_l
  = w_{X,l}\,\mathcal{E}_X,
  \qquad
  w_{X,l} \equiv \frac{\Delta X_l}{E_X},
  \label{eq:si-kuo-increments}
\end{equation}
where $w_{X,l}$ is the normalized vertical shape per unit energy satisfying $\sum_{l \in \mathcal{C}} \mu_{X,l} w_{X,l} = 1$ and hence exact column energy closure $\sum_{l \in \mathcal{C}} \mu_{X,l}\Delta X_l^{\mathrm{cl}} = \mathcal{E}_X$.
The resulting convective tendencies and $\sigma$-normalized layer convective condensation mass flux $\Pi_{c,l}$ are
\begin{equation}
  \left(\frac{\partial T}{\partial t}\right)_{\mathrm{cl},l}
  = \frac{\Delta T_l^{\mathrm{cl}}}{\tau},
  \qquad
  \left(\frac{\partial q}{\partial t}\right)_{\mathrm{cl},l}
  = \frac{\Delta q_l^{\mathrm{cl}}}{\tau} - A_{q,l},
  \qquad
  \Pi_{c,l}
  = \frac{\Delta T_l^{\mathrm{cl}}\,c_{p,l}\,\Delta\sigma_l}{L_v\,\tau}.
  \label{eq:si-kuo-tendencies}
\end{equation}
Subtracting $A_{q,l}$ in the moisture tendency removes the large-scale moisture supply consumed in forming the cloud, while deriving $\Pi_{c,l}$ directly from $\Delta T_l^{\mathrm{cl}}$ enforces mutual consistency between convective latent heating and rainfall before precipitation fallout.

\paragraph{Regularization of the convection scheme}
For either $X \in \{T, q\}$ with positive capacity $E_X > 0$, differentiating $\Delta X_l^{\mathrm{cl}} = (\Delta X_l / E_X)\,\mathcal{E}_X$ by the product and quotient rules yields Methods Eq.~\eqref{eq:kuo-diff-main}:
\begin{equation}
  \mathrm{d}\!\left(\Delta X_l^{\mathrm{cl}}\right)
  = \underbrace{w_{X,l}\,\mathrm{d}\mathcal{E}_X}_{\text{allocated-energy change}}
    + \underbrace{a_X\!\left(\mathrm{d}\Delta X_l - w_{X,l}\,\mathrm{d}E_X\right)}_{\text{normalized-profile change}}.
  \label{eq:si-kuo-closure-differential}
\end{equation}
The two terms play sharply distinct physical roles.
Holding the layer weights $\mu_{X,l}$ fixed (exact for moisture since $L_v$ is constant, and exact for fixed-$c_p$ perturbations in temperature), $\mathrm{d}E_X = \sum_{m \in \mathcal{C}} \mu_{X,m}\,\mathrm{d}\Delta X_m$.
Multiplying Eq.~\eqref{eq:si-kuo-closure-differential} by $\mu_{X,l}$ and summing over $l \in \mathcal{C}$ shows that the first term carries the entire column-integrated energy perturbation ($\sum_{l \in \mathcal{C}} \mu_{X,l} w_{X,l}\,\mathrm{d}\mathcal{E}_X = \mathrm{d}\mathcal{E}_X$), whereas the second term sums identically to zero:
\begin{equation}
  \sum_{l \in \mathcal{C}} \mu_{X,l}\bigl(\mathrm{d}\Delta X_l - w_{X,l}\,\mathrm{d}E_X\bigr)
  = \mathrm{d}E_X - \left(\sum_{l \in \mathcal{C}} \mu_{X,l} w_{X,l}\right)\mathrm{d}E_X
  = 0.
  \label{eq:si-kuo-zerosum}
\end{equation}

Physically, whenever a convecting parcel is only weakly warmer than its environment ($\Delta T_l \ll 1\;\text{K}$, making $E_T$ very small) yet low-level moisture convergence supplies appreciable latent heat $(1 - \beta)E_I$, the ratio $a_T = (1 - \beta)E_I / E_T$ can reach tens or hundreds; analogously, in nearly saturated cloud columns with $E_q \ll \beta E_I$, $a_q$ becomes arbitrarily large.

To eliminate oscillatory amplification without altering the nonlinear forward forecast or distorting sensitivities to moisture convergence and $\beta$, PlaSTiC replaces $a_X$ in the second term of Eq.~\eqref{eq:si-kuo-closure-differential} with the bounded multiplier $\widehat{a}_X = \min(a_X, 1)$ during automatic differentiation:
\begin{equation}
  \mathrm{d}\!\left(\Delta X_l^{\mathrm{cl}}\right)_{\mathrm{reg}}
  = w_{X,l}\,\mathrm{d}\mathcal{E}_X
    + \widehat{a}_X\!\left(\mathrm{d}\Delta X_l - w_{X,l}\,\mathrm{d}E_X\right),
  \qquad
  \widehat{a}_X = \min(a_X, 1).
  \label{eq:si-kuo-reg-diff}
\end{equation}

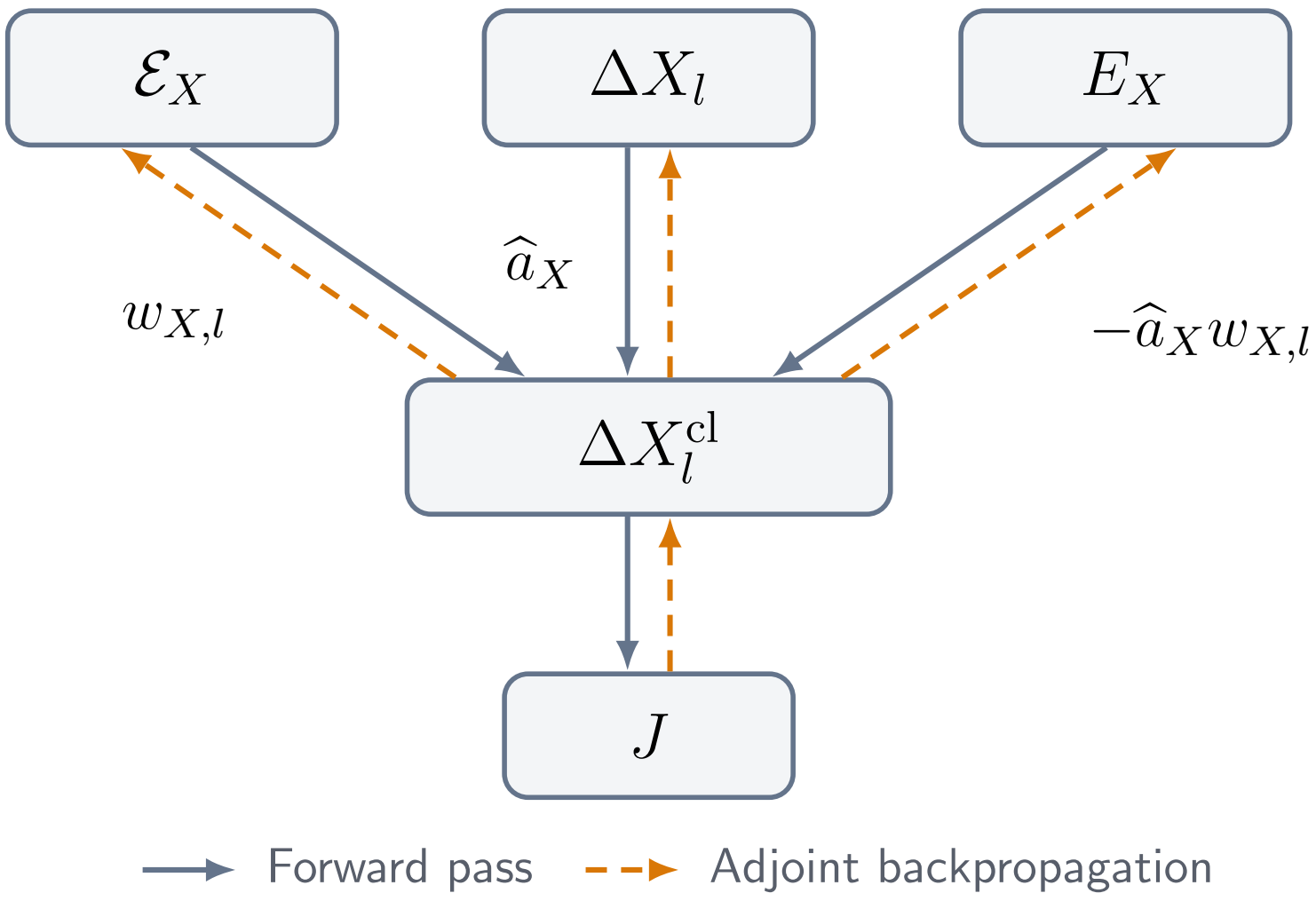
\begin{figure}[!htbp]
\centering
\begin{tikzpicture}[
  >=Latex,
  cgNode/.style={
    rectangle,
    rounded corners=5pt,
    draw=cgFwd,
    fill=cgFill,
    line width=1.05pt,
    align=center,
    font=\large,
    inner sep=4pt
  },
  cgFwdArrow/.style={
    ->,
    draw=cgFwd,
    line width=1.15pt,
    >={Latex[length=6.5pt,width=5pt]}
  },
  cgAdjArrow/.style={
    ->,
    draw=cgAdj,
    dashed,
    dash pattern=on 4.5pt off 3pt,
    line width=1.15pt,
    >={Latex[length=6.5pt,width=5pt]}
  },
  cgEdgeLabel/.style={
    font=\normalsize,
    text=black
  }
]
  \definecolor{cgFill}{RGB}{243,245,247}
  \definecolor{cgFwd}{RGB}{100,116,139}
  \definecolor{cgAdj}{RGB}{217,119,6}
  \definecolor{cgMuted}{RGB}{88,94,106}

  \node[cgNode, minimum width=2.45cm, minimum height=1.0cm] (Ex)   at (-3.55, 3.55) {$\mathcal{E}_X$};
  \node[cgNode, minimum width=2.45cm, minimum height=1.0cm] (dXl)  at (0,     3.55) {$\Delta X_l$};
  \node[cgNode, minimum width=2.45cm, minimum height=1.0cm] (capE) at (3.55,  3.55) {$E_X$};

  \node[cgNode, minimum width=3.6cm,  minimum height=1.0cm] (dXcl) at (0,     0.80) {$\Delta X_l^{\mathrm{cl}}$};
  \node[cgNode, minimum width=2.15cm, minimum height=0.92cm] (J)   at (0,    -1.35) {$J$};

  \draw[cgFwdArrow] ([xshift=4pt]Ex.south) -- ([xshift=-26pt]dXcl.north);
  \draw[cgAdjArrow] ([xshift=-41pt]dXcl.north) -- ([xshift=-11pt]Ex.south)
    node[cgEdgeLabel, midway, below left=4pt and 8pt] {$w_{X,l}$};

  \draw[cgFwdArrow] ([xshift=-4.5pt]dXl.south) -- ([xshift=-4.5pt]dXcl.north)
    node[cgEdgeLabel, midway, left=6pt] {$\widehat{a}_X$};
  \draw[cgAdjArrow] ([xshift=4.5pt]dXcl.north) -- ([xshift=4.5pt]dXl.south);

  \draw[cgFwdArrow] ([xshift=-4pt]capE.south) -- ([xshift=26pt]dXcl.north);
  \draw[cgAdjArrow] ([xshift=41pt]dXcl.north) -- ([xshift=11pt]capE.south)
    node[cgEdgeLabel, midway, below right=4pt and 8pt] {$-\widehat{a}_X w_{X,l}$};

  \draw[cgFwdArrow] ([xshift=-4.5pt]dXcl.south) -- ([xshift=-4.5pt]J.north);
  \draw[cgAdjArrow] ([xshift=4.5pt]J.north) -- ([xshift=4.5pt]dXcl.south);

  \begin{scope}[shift={(-0.62,-2.35)}]
    \draw[cgFwdArrow] (-3.15,0) -- (-2.45,0);
    \node[anchor=west, font=\small\sffamily, text=cgMuted] at (-2.38,0) {Forward pass};
    \draw[cgAdjArrow] (0.15,0) -- (0.85,0);
    \node[anchor=west, font=\small\sffamily, text=cgMuted] at (0.92,0) {Adjoint backpropagation};
  \end{scope}
\end{tikzpicture}
\caption{\textbf{Local computational graph of the regularized Kuo convective closure.}
Solid slate arrows trace the forward pass from the allocated column energy $\mathcal{E}_X$, the layer profile $\Delta X_l$ and the column capacity $E_X$ into the straight-through convective increment $\Delta X_l^{\mathrm{cl},\,\mathrm{AD}}$ (shown as $\Delta X_l^{\mathrm{cl}}$) and onward to the scalar assimilation cost $J$.
Dashed orange arrows trace reverse-mode adjoint backpropagation from $J$ through the incoming layer cotangent $\overline{\Delta X}_l^{\mathrm{cl}}$ to the three upstream nodes.
Edge labels denote the local partial derivatives of Eq.~\eqref{eq:si-kuo-ste} ($w_{X,l}$, $\widehat{a}_X$ and $-\widehat{a}_X w_{X,l}$); summing over all active cloud layers $l \in \mathcal{C}$ for the column-shared scalars $\mathcal{E}_X$ and $E_X$ yields Eq.~\eqref{eq:si-kuo-adj}.}
\label{si:fig:kuo-comp-graph}
\end{figure}

In PyTorch, Eq.~\eqref{eq:si-kuo-reg-diff} is injected cleanly via a straight-through linear surrogate.
Construct
\begin{equation}
  \ell_{X,l}
  = \operatorname{stopgrad}(w_{X,l})\,\mathcal{E}_X
    + \operatorname{stopgrad}(\widehat{a}_X)\!\left[\Delta X_l - \operatorname{stopgrad}(w_{X,l})\,E_X\right],
  \label{eq:si-kuo-surrogate}
\end{equation}
where $\operatorname{stopgrad}$ (implemented by \texttt{.detach()}) passes its value unchanged in the forward pass with zero derivative in the backward pass, and return
\begin{equation}
  \Delta X_l^{\mathrm{cl},\,\mathrm{AD}}
  = \operatorname{stopgrad}\!\left(\Delta X_l^{\mathrm{cl}}\right)
    + \bigl[\ell_{X,l} - \operatorname{stopgrad}(\ell_{X,l})\bigr].
  \label{eq:si-kuo-ste}
\end{equation}
In every forward forecast (including L-BFGS line-search proposals), the bracketed term $\ell_{X,l} - \operatorname{stopgrad}(\ell_{X,l})$ vanishes bit-for-bit, leaving the nonlinear trajectory and assimilation cost function $J(\mathbf{x}_0)$ strictly unchanged.
Because every $\operatorname{stopgrad}(\cdot)$ argument has zero derivative, differentiating Eq.~\eqref{eq:si-kuo-ste} retains only the active linear dependence of $\ell_{X,l}$ on $(\mathcal{E}_X, \Delta X_l, E_X)$, giving the three local partial derivatives
\begin{equation}
  \frac{\partial \Delta X_l^{\mathrm{cl},\,\mathrm{AD}}}{\partial \mathcal{E}_X} = w_{X,l},
  \qquad
  \frac{\partial \Delta X_l^{\mathrm{cl},\,\mathrm{AD}}}{\partial (\Delta X_l)} = \widehat{a}_X,
  \qquad
  \frac{\partial \Delta X_l^{\mathrm{cl},\,\mathrm{AD}}}{\partial E_X} = -\widehat{a}_X w_{X,l}.
  \label{eq:si-kuo-local-jac}
\end{equation}
During reverse-mode backpropagation from the scalar objective $J$ (Supplementary Fig.~\ref{si:fig:kuo-comp-graph}), let $\overline{\Delta X}_l^{\mathrm{cl}} \equiv \partial J / \partial \Delta X_l^{\mathrm{cl},\,\mathrm{AD}}$ denote the incoming cotangent across active cloud layers $l \in \mathcal{C}$.
Applying the reverse-mode chain rule across the local computational graph---summing over all $l \in \mathcal{C}$ for the column-shared scalars $\mathcal{E}_X$ and $E_X$, while keeping the layer-wise path to $\Delta X_l$ diagonal---automatically produces the exact transpose of Eq.~\eqref{eq:si-kuo-reg-diff}:
\begin{equation}
  \begin{aligned}
    \bar{\mathcal{E}}_X
    &= \sum_{l \in \mathcal{C}}
       \frac{\partial \Delta X_l^{\mathrm{cl},\,\mathrm{AD}}}{\partial \mathcal{E}_X}\,
       \overline{\Delta X}_l^{\mathrm{cl}}
     = \sum_{l \in \mathcal{C}} w_{X,l}\,\overline{\Delta X}_l^{\mathrm{cl}}, \\[4pt]
    \overline{\Delta X}_l
    &= \frac{\partial \Delta X_l^{\mathrm{cl},\,\mathrm{AD}}}{\partial (\Delta X_l)}\,
       \overline{\Delta X}_l^{\mathrm{cl}}
     = \widehat{a}_X\,\overline{\Delta X}_l^{\mathrm{cl}}, \\[4pt]
    \bar{E}_X
    &= \sum_{l \in \mathcal{C}}
       \frac{\partial \Delta X_l^{\mathrm{cl},\,\mathrm{AD}}}{\partial E_X}\,
       \overline{\Delta X}_l^{\mathrm{cl}}
     = -\widehat{a}_X \sum_{l \in \mathcal{C}} w_{X,l}\,\overline{\Delta X}_l^{\mathrm{cl}}
     = -\widehat{a}_X\,\bar{\mathcal{E}}_X,
  \end{aligned}
  \label{eq:si-kuo-adj}
\end{equation}
where the column-uniform multiplier $\widehat{a}_X$ factors out of the sum for $\bar{E}_X$, and these local adjoint outputs are subsequently accumulated into their upstream dependencies by reverse-mode AD.

\clearpage
\subsection{Background-error covariance operator}
\label{si:sec:bg-cov}
The background-error covariance $\mathbf B$ specifies the prior amplitudes and spatial correlations of the increments in 4D-Var and 3D-FGAT.
Both schemes use a whitened control vector $\mathbf z\sim\mathcal N(\mathbf 0,\mathbf I_{N_z})$, where $N_z$ is the number of stored control entries and $\mathbf I_{N_z}$ is the $N_z\times N_z$ identity.
The linear transform proposes a state increment $\delta\mathbf x=\beta\mathbf U\mathbf z$ to add to the background.
The covariance factor $\mathbf U$, written as $\mathbf B^{1/2}$ in the main text, has one column per control entry and one row per increment coordinate.
The covariance and the effect of the overall amplitude factor $\beta$ follow directly from the unit covariance of $\mathbf z$,
\begin{equation*}
  \mathbf B = \operatorname{Cov}(\mathbf U\mathbf z) = \mathbf U\mathbf U^\top,
  \qquad \operatorname{Cov}(\delta\mathbf x)=\beta^2\mathbf B.
\end{equation*}
In the variational objective, the background penalty is $\tfrac12\|\mathbf z\|_2^2$ before normalization by the observation count.

\paragraph{Control-vector layout}
The atmosphere, sea surface temperature (SST) and soil temperature all use T85 spectral controls, retaining harmonic degrees $0\le n\le 85$.
For a real field, degree $n$ has $n+1$ stored modes with orders $0\le m\le n$, since the negative orders follow from conjugate symmetry.
There are $K=\sum_{n=0}^{85}(n+1)=3{,}741$ stored modes, ordered first by $m$ and then by $n$.
Each mode occupies adjacent real and imaginary slots, giving $M=2K=7{,}482$ entries per spectral layer.
The 86 imaginary slots at $m=0$ are retained in the control vector and weighted by zero, leaving $7{,}396$ active slots per layer before variable-specific constraints.

The atmospheric control has $L=37$ layers each for horizontal divergence $D$, relative vorticity $\zeta$, temperature $T$ and specific humidity $q$, and one layer for log surface pressure $\ln p_s$.
It therefore occupies $N_{\mathrm{atm}}=(4L+1)M=1{,}114{,}818$ entries.
SST and soil temperature each use one length-$M$ spectral control, giving $N_z=N_{\mathrm{atm}}+2M=1{,}129{,}782$.

\paragraph{Covariance of a three-dimensional atmospheric field}
For $X\in\{D,\zeta,T,q\}$, arrange the whitened control entries in a matrix $\mathbf Z_X\in\mathbb R^{L\times M}$, with one row per vertical level and one column per real or imaginary spectral slot.
The unscaled spectral increment is
\begin{equation*}
  \delta\widehat{\mathbf X}
  = \mathbf D_{l,X}\,\mathbf L_v\,\mathbf Z_X\,\mathbf D_{h,X}.
\end{equation*}
The lower-triangular Cholesky factor $\mathbf L_v$ introduces vertical error correlations by mixing the levels within each spectral slot.
Left multiplication by the diagonal matrix $\mathbf D_{l,X}$ scales the error amplitude at each vertical level, while right multiplication by the diagonal matrix $\mathbf D_{h,X}$ scales the error amplitude of each spectral slot.
Neither operation mixes different spectral slots.

To express this transformation in vector form, stack the rows of $\mathbf Z_X$ and $\delta\widehat{\mathbf X}$ into column vectors $\mathbf z_X$ and $\delta\widehat{\mathbf x}_X$ of length $LM$, with the spectral slot varying fastest.
Let $\mathbf z_j\in\mathbb R^M$ denote the control entries at input level $j$, and let $\delta\widehat{\mathbf x}_i\in\mathbb R^M$ denote the spectral increment at output level $i$.
The increment at level $i$ can then be written as
\begin{equation*}
  \delta\widehat{\mathbf x}_i
  =
  \sum_{j=1}^{L}
  \bigl(\mathbf D_{l,X}\mathbf L_v\bigr)_{ij}
  \mathbf D_{h,X}\mathbf z_j.
\end{equation*}
Thus, the linear transformation from the control entries at level $j$ to the spectral increment at level $i$ is an $M\times M$ block given by
$(\mathbf D_{l,X}\mathbf L_v)_{ij}\mathbf D_{h,X}$.
Collecting these blocks yields the full covariance factor
\begin{equation}
  \begin{aligned}
    \delta\widehat{\mathbf x}_X
    &= \mathbf U_X\mathbf z_X,\\
    \mathbf U_X
    &= (\mathbf D_{l,X}\mathbf L_v)\otimes\mathbf D_{h,X},
  \end{aligned}
\end{equation}
where $\otimes$ denotes the Kronecker product.

Since the whitened control vector has zero mean and unit covariance, the background error covariance of field $X$ in spectral space is
\begin{equation}
  \begin{aligned}
    \mathbf B_X
    &= \mathbb E\left[
      \delta\widehat{\mathbf x}_X
      \delta\widehat{\mathbf x}_X^\top
    \right]\\
    &= \mathbf U_X
      \mathbb E[\mathbf z_X\mathbf z_X^\top]
      \mathbf U_X^\top\\
    &= \mathbf U_X\mathbf U_X^\top\\
    &= \bigl(
      \mathbf D_{l,X}\widetilde{\mathbf C}_v\mathbf D_{l,X}
    \bigr)\otimes\mathbf D_{h,X}^2,
  \end{aligned}
\end{equation}
where $\widetilde{\mathbf C}_v=\mathbf L_v\mathbf L_v^\top$.

To make the structure of $\mathbf B_X$ explicit, define the vertical covariance matrix
\begin{equation*}
  \mathbf V_X
  = \mathbf D_{l,X}\widetilde{\mathbf C}_v\mathbf D_{l,X}
  \in\mathbb R^{L\times L},
\end{equation*}
and the horizontal spectral covariance matrix
\begin{equation*}
  \mathbf H_X
  = \mathbf D_{h,X}^2
  \in\mathbb R^{M\times M}.
\end{equation*}
The Kronecker product then gives
\begin{equation}
  \mathbf B_X
  =
  \mathbf V_X\otimes\mathbf H_X
  =
  \begin{pmatrix}
    V_{11}\mathbf H_X & V_{12}\mathbf H_X & \cdots & V_{1L}\mathbf H_X\\
    V_{21}\mathbf H_X & V_{22}\mathbf H_X & \cdots & V_{2L}\mathbf H_X\\
    \vdots & \vdots & \ddots & \vdots\\
    V_{L1}\mathbf H_X & V_{L2}\mathbf H_X & \cdots & V_{LL}\mathbf H_X
  \end{pmatrix},
\end{equation}
where $V_{ij}=(\mathbf V_X)_{ij}$.
Each $M\times M$ block corresponds to a pair of vertical levels $(i,j)$.
Although $\mathbf V_X$ is generally dense, each block of $\mathbf B_X$ remains diagonal because $\mathbf H_X$ is diagonal and $V_{ij}$ only scales its entries.

More explicitly, let $p$ and $q$ index two spectral slots, and let $h_p=(\mathbf D_{h,X})_{pp}$.
The covariance between spectral slot $p$ at level $i$ and spectral slot $q$ at level $j$ is
\begin{equation}
  \begin{aligned}
    \operatorname{Cov}\left(
      \delta\widehat X_{i,p},
      \delta\widehat X_{j,q}
    \right)
    &= V_{ij}(\mathbf H_X)_{pq}\\
    &= V_{ij}h_p^2\delta_{pq},
  \end{aligned}
\end{equation}
where $\delta_{pq}$ is the Kronecker delta.
Consequently, the diagonal entries of a diagonal block ($i=j$) represent the error variances of individual spectral slots, whereas the diagonal entries of an off-diagonal block ($i\ne j$) represent the error covariances of the same spectral slot at different vertical levels.
All off-diagonal entries within each block are zero, reflecting the assumption that errors in distinct spectral slots are uncorrelated.

The resulting covariance matrix is therefore a symmetric, sparse block matrix composed entirely of diagonal blocks in the sense that each individual block is diagonal, although the full matrix is not block-diagonal.
This structure reflects the separability of horizontal and vertical error covariances.
The diagonal covariance in spectral space nevertheless produces spatially correlated errors in grid-point space through the inverse spherical harmonic transform.

\begin{center}
\small
\begin{tabular}{@{}lll@{}}
\toprule
Symbol & Dimensions & Axes or role \\
\midrule
$\mathbf Z_X,\ \delta\widehat{\mathbf X}$
& $L\times M$ ($37\times7{,}482$)
& Level by spectral slot \\

$\widetilde{\mathbf C}_v,\ \mathbf L_v$
& $L\times L$ ($37\times37$)
& Vertical covariance and its Cholesky factor \\

$\mathbf D_{l,X}$
& $L\times L$ ($37\times37$)
& Diagonal level scaling \\

$\mathbf D_{h,X}$
& $M\times M$ ($7{,}482\times7{,}482$)
& Diagonal spectral scaling \\

$\mathbf V_X$
& $L\times L$ ($37\times37$)
& Vertical error covariance \\

$\mathbf H_X$
& $M\times M$ ($7{,}482\times7{,}482$)
& Horizontal spectral error covariance \\

$\mathbf U_X,\ \mathbf B_X$
& $LM\times LM$ ($276{,}834\times276{,}834$)
& Field covariance factor and covariance \\
\bottomrule
\end{tabular}
\end{center}

The PyTorch implementation exploits this separable structure without explicitly constructing either $\mathbf U_X$ or $\mathbf B_X$.
Instead, it stores the shared $37\times37$ Cholesky factor $\mathbf L_v$ and broadcasts $L$ level weights and $K\times2$ spectral weights per variable.
This avoids the prohibitive storage cost of a dense $\mathbf B_X$, which would require approximately $7.66\times10^{10}$ entries for a single three-dimensional atmospheric field.

For the single-level surface pressure field, no vertical covariance factor is required.
The covariance factor and covariance reduce to
\begin{equation*}
  \mathbf U_{\ln p_s}=\mathbf D_{h,\ln p_s},
  \qquad
  \mathbf B_{\ln p_s}=\mathbf D_{h,\ln p_s}^2,
\end{equation*}
both of dimension $M\times M$.

Finally, assuming zero cross-variable background error covariances, the five independent atmospheric controls yield a block-diagonal atmospheric covariance matrix
\begin{equation*}
  \mathbf B_{\mathrm{atm}}
  =
  \operatorname{diag}\bigl(
    \mathbf B_D,
    \mathbf B_\zeta,
    \mathbf B_T,
    \mathbf B_q,
    \mathbf B_{\ln p_s}
  \bigr),
\end{equation*}
with the corresponding covariance factor
\begin{equation*}
  \mathbf U_{\mathrm{atm}}
  =
  \operatorname{diag}\bigl(
    \mathbf U_D,
    \mathbf U_\zeta,
    \mathbf U_T,
    \mathbf U_q,
    \mathbf U_{\ln p_s}
  \bigr).
\end{equation*}
Both matrices have dimension $N_{\mathrm{atm}}\times N_{\mathrm{atm}}$ and satisfy
$\mathbf B_{\mathrm{atm}}=\mathbf U_{\mathrm{atm}}\mathbf U_{\mathrm{atm}}^\top$.

\paragraph{Atmospheric vertical factors}
At model level $i$, $\sigma_i=p_i/p_s$, where $p_i$ is the pressure at the level centre.
For approximately constant scale height, separation in $\ln\sigma$ is proportional to geometric height separation, which accounts for the increasing thickness of layers aloft.
Before amplitude scaling, the level mixing gives each spectral column a vertical covariance defined by a Gaussian kernel in this coordinate,
\begin{equation}
  (\widetilde{\mathbf C}_v)_{ij}
  = \exp\!\left[-\frac{(\ln\sigma_i-\ln\sigma_j)^2}{2s_v^2}\right]
    +\varepsilon\delta_{ij},
  \qquad \widetilde{\mathbf C}_v=\mathbf L_v\mathbf L_v^\top.
\end{equation}
The kernel falls to $\mathrm e^{-1/2}\simeq 0.61$ at a separation of $s_v=0.32$ in $\ln\sigma$.
The term $\varepsilon\delta_{ij}$, with $\varepsilon=10^{-5}$ and $\delta_{ij}$ the Kronecker delta, stabilizes the Cholesky factorization, which is computed in double precision.
The level scalings for $D$, $\zeta$ and $T$ are $L\times L$ identity matrices. For humidity, $(\mathbf D_{l,q})_{kk}=\sigma_k^3$ tapers the amplitude towards the model top.

\paragraph{Horizontal spectral factors and physical amplitudes}
The horizontal correlation kernel is derived from the diffusion operator $\exp(\nabla_{\mathrm{s}}^2/L_n^2)$, where $\nabla_{\mathrm{s}}^2$ is the Laplacian on the unit sphere and $L_n$ is a spectral scale\cite{weaver2001}.
Spherical harmonics satisfy $\nabla_{\mathrm{s}}^2 Y_n^m=-n(n+1)Y_n^m$, so the operator is diagonal in spectral space.
Its covariance eigenvalues are proportional to $\exp[-n(n+1)/L_n^2]$. The corresponding square-root weights are
\begin{equation}
  r_n=\exp\!\left[-\frac{n(n+1)}{2L_n^2}\right],
  \qquad
  \widehat r_n=\frac{r_n}{\sqrt{\sum_{j=0}^{85}(2j+1)r_j^2}}.
\end{equation}
The factor $2j+1$ counts all orders at degree $j$. A smaller $L_n$ suppresses high wavenumbers more strongly and produces smoother increments with longer horizontal correlations.

For slot $a$ of a mode with degree $n$ and order $m$, the actual spectral weight is
\begin{equation*}
  w_a(L_n)=
  \begin{cases}
    \sqrt{2}\,\widehat r_n & \text{for the real slot at }m=0,\\
    0 & \text{for the imaginary slot at }m=0,\\
    \widehat r_n & \text{for either slot at }m>0.
  \end{cases}
\end{equation*}
The factor $\sqrt{2}$ matches the expected squared magnitude of a mode with one real component to that of a mode with two.
Synthesis combines the same modes at different grid points, creating spatial correlations.
The harmonic normalization gives an isotropic field with unit area-mean variance before scaling or masking.

The atmospheric diagonals $\mathbf D_{h,X}$ multiply $w_a(18)$ by variable-specific factors.
The temperature factor is $1.6\,\mathrm K/c_t$, with $c_t$ the core's temperature scale. For humidity the surface-referenced amplitude is $1.6\,\mathrm g\,\mathrm{kg}^{-1}$.
In the core, the humidity and pressure spectra encode $q\,p_s/p_{\mathrm{ref}}$ and $\ln(p_s/p_{\mathrm{ref}})$, with $p_{\mathrm{ref}}$ the core's reference surface pressure.
The multiplier $220\,\mathrm{Pa}/p_{\mathrm{ref}}$ sets the nominal amplitude near $p_{\mathrm{ref}}$, where $\delta\ln p_s\simeq\delta p_s/p_{\mathrm{ref}}$.
The $n=0$ pressure weight is zero, fixing the spherical mean of the log surface pressure during the update.

For winds, the Helmholtz decomposition gives modal kinetic energies proportional to $|\widehat D_{n,m}|^2/[n(n+1)]$ and $|\widehat\zeta_{n,m}|^2/[n(n+1)]$ at $n>0$.
The divergence and vorticity weights thus include a factor $\sqrt{n(n+1)}/c_v$, where $c_v$ is the core's velocity scale. This factor vanishes at $n=0$.
The respective amplitudes set nominal global root-mean-square divergent and rotational wind errors of $0.9\,\mathrm{m}\,\mathrm{s}^{-1}$ and $2.5\,\mathrm{m}\,\mathrm{s}^{-1}$.

\paragraph{Sea surface and soil-temperature blocks}
Let $G=256\times512=131{,}072$ be the number of points on the native Gaussian grid.
Spherical-harmonic synthesis of a length-$M$ T85 spectrum on this grid is a linear map $\mathbf S$ of size $G\times M$.
For each surface block, the $M\times M$ diagonal matrix $\mathbf D_{h,X}$ uses $w_a(9)$, including $n=0$, scaled by $1.1\,\mathrm K$ for SST or $1.5\,\mathrm K$ for soil temperature.
The diagonal $G\times G$ mask $\mathbf P_{\mathrm{SST}}$ selects ice-free open ocean within $|\phi|\le66^\circ$, where $\phi$ is latitude. The mask $\mathbf P_{\mathrm{soil}}$ of the same size selects non-glacier land.
For soil temperature, the $5\times1$ vector $\mathbf a$ has entries $a_k=\exp[-z_k/(3.0\,\mathrm m)]$, with $z_k$ the bottom depth of layer $k$.
The unscaled surface factors are
\begin{equation*}
  \begin{aligned}
    \mathbf U_{\mathrm{SST}} &= \mathbf P_{\mathrm{SST}}\mathbf S\mathbf D_{h,\mathrm{SST}}
       && (G\times M),\\
    \mathbf U_{\mathrm{soil}} &= \mathbf a\otimes\bigl(\mathbf P_{\mathrm{soil}}\mathbf S\mathbf D_{h,\mathrm{soil}}\bigr)
       && (5G\times M).
  \end{aligned}
\end{equation*}
The five soil layers share one horizontal draw, so the covariance between layers $i$ and $j$ is the masked horizontal covariance scaled by $a_i a_j$.
The covariance blocks $\mathbf B_{\mathrm{SST}}=\mathbf U_{\mathrm{SST}}\mathbf U_{\mathrm{SST}}^\top$ and $\mathbf B_{\mathrm{soil}}=\mathbf U_{\mathrm{soil}}\mathbf U_{\mathrm{soil}}^\top$ are $G\times G$ and $5G\times5G$, respectively.

\paragraph{Coupled covariance and state update}
For a given background, the three components use independent control entries. Their factors and covariances are therefore block-diagonal,
\begin{equation*}
  \begin{aligned}
    \mathbf U &= \operatorname{diag}\bigl(\mathbf U_{\mathrm{atm}},\mathbf U_{\mathrm{SST}},\mathbf U_{\mathrm{soil}}\bigr),\\
    \mathbf B &= \operatorname{diag}\bigl(\mathbf B_{\mathrm{atm}},\mathbf B_{\mathrm{SST}},\mathbf B_{\mathrm{soil}}\bigr).
  \end{aligned}
\end{equation*}
One T85 atmospheric increment, one SST grid and five soil grids give $N_{\mathrm{inc}}=N_{\mathrm{atm}}+6G=1{,}901{,}250$ output entries, including zeros at masked grid points.
In these coordinates, $\mathbf U$ is $N_{\mathrm{inc}}\times N_z$ and $\mathbf B$ is $N_{\mathrm{inc}}\times N_{\mathrm{inc}}$.

The native update zero-pads the spectra to T170 and adds the same increment to both leapfrog time levels to avoid exciting the computational mode.
The SST increment is bounded below by $\min(0,T_f-T_b)$, with seawater freezing temperature $T_f$ and local background SST $T_b$.
The update also adjusts surface saturation specific humidity using the Tetens Clausius--Clapeyron relation.

\clearpage
\subsection{Tangent-linear and adjoint verification}
\label{si:sec:tlm-adjoint}

Two classical verification tests establish the correctness of the automatically differentiated model: (1) a finite-difference Taylor check verifying that the tangent-linear model (TLM) reproduces the first-order response of the full nonlinear forecast model for small perturbations, and (2) an adjoint inner-product (consistency) test verifying that the reverse-mode adjoint is the algebraic transpose of the linearized forward operator.
Both tests were conducted at the formal coupled T170/L37 resolution ($256\times 512$ Gaussian grid, 37 sigma levels, $\Delta t = 240\;\text{s}$, 90 steps per 6-h assimilation window) on an NVIDIA GeForce RTX 5090 GPU across two representative windows from the six-month formal cycling experiment: Cycle~1 (\texttt{C1}, cold-start spin-up at 2020-08-19 00:00~UTC) and Cycle~489 (\texttt{C489}, mature Northern Hemisphere winter cycling at 2020-12-19 00:00~UTC).

\subsubsection{Definitions and interpretation of verification statistics}
\label{si:sec:tlm-stats}

Let $\mathbf{x}_0$ denote the full coupled native state at the start of an assimilation window, comprising the spectral atmospheric prognostic fields at both leapfrog time levels together with the grid-point land-surface, slab-ocean and sea-ice prognostic fields.
For any two state-space vectors $\mathbf{u}$ and $\mathbf{v}$ represented as collections of real-valued tensors ($\mathcal{R}$) and complex-valued spectral tensors ($\mathcal{C}$), we define the real Euclidean inner product and corresponding Euclidean norm as
\begin{equation}
  \langle \mathbf{u}, \mathbf{v} \rangle
  = \sum_{j \in \mathcal{R}} \mathbf{u}_j^\top \mathbf{v}_j
    + \sum_{j \in \mathcal{C}} \operatorname{Re}\!\left(\mathbf{u}_j^{\mathrm{H}} \mathbf{v}_j\right),
  \qquad
  \|\mathbf{u}\|_2 = \sqrt{\langle \mathbf{u}, \mathbf{u} \rangle},
  \label{eq:si-state-inner}
\end{equation}
where $\mathbf{u}_j^{\mathrm{H}}$ is the conjugate transpose and all inner products are accumulated in double precision (FP64 / \texttt{complex128}) so that summation roundoff does not obscure operator discrepancies.
Initial perturbation vectors $\mathbf{p}$ are generated through the formal T85 background-error control-variable transform, $\mathbf{p} = \beta\mathbf{B}^{1/2}\boldsymbol{\xi}$ ($\beta = 0.5$) from reproducible standard-normal random control draws $\boldsymbol{\xi}$.

\paragraph{TLM magnitude ratio \texorpdfstring{$\Psi(\alpha)$}{Psi(alpha)}}
Let $\mathcal{M}$ denote the nonlinear coupled propagator over $K$ model steps ($K \in \{1, 30, 90\}$ corresponding to 4~min, 2~h and 6~h) and let $\mathbf{M}(\mathbf{x}_0) = \partial \mathcal{M}(\mathbf{x}_0) / \partial \mathbf{x}_0$ denote its exact forward-mode TLM evaluated via \texttt{torch.func.jvp}.
For a positive perturbation amplitude $\alpha > 0$, define the finite-difference nonlinear response $\Delta\mathcal{M}(\alpha) = \mathcal{M}(\mathbf{x}_0 + \alpha\mathbf{p}) - \mathcal{M}(\mathbf{x}_0)$ and the first-order TLM prediction $\alpha\,\mathbf{M}(\mathbf{x}_0)\mathbf{p}$.
The classical TLM verification ratio is
\begin{equation}
  \Psi(\alpha)
  = \frac{\|\Delta\mathcal{M}(\alpha)\|_2}{\|\alpha\,\mathbf{M}(\mathbf{x}_0)\mathbf{p}\|_2}
  = \frac{\|\mathcal{M}(\mathbf{x}_0 + \alpha\mathbf{p}) - \mathcal{M}(\mathbf{x}_0)\|_2}{\|\mathbf{M}(\mathbf{x}_0)\alpha\mathbf{p}\|_2}
  = 1 + O(\alpha).
  \label{eq:si-psi}
\end{equation}
Physically and numerically, $\Psi(\alpha)$ checks whether the \emph{amplitude} (Euclidean norm) of the nonlinear model response agrees with the linearized response.
For a valid TLM, $\Psi(\alpha)$ converges towards $1$ as $\alpha$ decreases into the linear regime.
At overly large $\alpha$, quadratic nonlinearities and discrete switches in physics cause $\Psi(\alpha)$ to depart from $1$; at ultra-small $\alpha$, catastrophic floating-point cancellation in subtracting $\mathcal{M}(\mathbf{x}_0)$ from $\mathcal{M}(\mathbf{x}_0 + \alpha\mathbf{p})$ causes roundoff noise to dominate, again pushing $\Psi(\alpha)$ away from $1$.

\paragraph{Unscaled and relative Taylor remainders \texorpdfstring{$R(\alpha)$ and $E(\alpha)$}{R(alpha) and E(alpha)}}
Because $\Psi(\alpha)$ compares only norms (two vectors of equal length pointing in different directions still yield $\Psi = 1$), we also compute the unscaled Taylor remainder $R(\alpha)$ and the relative Taylor remainder $E(\alpha)$:
\begin{equation}
  R(\alpha)
  = \bigl\|\Delta\mathcal{M}(\alpha) - \alpha\,\mathbf{M}(\mathbf{x}_0)\mathbf{p}\bigr\|_2
  = O(\alpha^2),
  \qquad
  E(\alpha)
  = \frac{R(\alpha)}{\|\alpha\,\mathbf{M}(\mathbf{x}_0)\mathbf{p}\|_2}
  = O(\alpha).
  \label{eq:si-taylor-rem}
\end{equation}
The metric $E(\alpha)$ is a strictly stronger vector-level check that verifies \emph{both magnitude and direction} of the tangent-linear perturbation.
In the smooth linear regime, $E(\alpha)$ decays linearly towards zero with $\alpha$ before rising as $O(\epsilon_{\mathrm{mach}} / \alpha)$ once finite-difference roundoff dominates.

\paragraph{Empirical convergence order \texorpdfstring{$q$}{q}}
Across two perturbation amplitudes $\alpha_1 > \alpha_2 > 0$ within the smooth linear regime, the empirical convergence order of the unscaled Taylor remainder is
\begin{equation}
  q = \frac{\ln\!\left[R(\alpha_1) / R(\alpha_2)\right]}{\ln(\alpha_1 / \alpha_2)}.
  \label{eq:si-taylor-order}
\end{equation}
If $R(\alpha) \propto \alpha^q$, Taylor's theorem dictates that an exact first-order derivative eliminates the $O(\alpha)$ term and leaves a quadratic $O(\alpha^2)$ remainder, yielding $q \approx 2$ (halving $\alpha$ reduces the remainder by roughly a factor of four).
Conversely, a derivative error in the TLM leaves an uncancelled $O(\alpha)$ residual and stalls $q$ near $1$.

\paragraph{Adjoint inner-product discrepancies \texorpdfstring{$\varepsilon_{\mathrm{rel}}$ and $\varepsilon_{\mathrm{norm}}$}{epsilon\_rel and epsilon\_norm}}
Let $\widetilde{\mathbf{M}}(\mathbf{x}_0)$ denote the operational 4D-Var linearization used during assimilation (frozen vertical-diffusion exchange coefficients along the recorded trajectory and Kuo convective-closure gradient limit set to $1$, executed in FP32), and let $\widetilde{\mathbf{M}}^*(\mathbf{x}_0)$ denote its reverse-mode adjoint.
For any initial perturbation $\mathbf{p}$ and any random terminal adjoint state $\boldsymbol{\lambda}$, adjoint consistency requires equality of the two scalar inner products
\begin{equation}
  L \equiv \bigl\langle \widetilde{\mathbf{M}}(\mathbf{x}_0)\mathbf{p},\, \boldsymbol{\lambda} \bigr\rangle
  = \bigl\langle \mathbf{p},\, \widetilde{\mathbf{M}}^*(\mathbf{x}_0)\boldsymbol{\lambda} \bigr\rangle
  \equiv R.
  \label{eq:si-adjoint-id}
\end{equation}
We quantify agreement between $L$ and $R$ using two complementary error metrics:
\begin{equation}
  \varepsilon_{\mathrm{rel}}
  = \frac{|L - R|}{\max(|L|,\, |R|)},
  \qquad
  \varepsilon_{\mathrm{norm}}
  = \frac{|L - R|}{\|\widetilde{\mathbf{M}}(\mathbf{x}_0)\mathbf{p}\|_2\,\|\boldsymbol{\lambda}\|_2}.
  \label{eq:si-adjoint-err}
\end{equation}
Here $\varepsilon_{\mathrm{rel}}$ measures the direct relative difference between the two scalar products.
Because $\widetilde{\mathbf{M}}(\mathbf{x}_0)\mathbf{p}$ and $\boldsymbol{\lambda}$ are nearly orthogonal random high-dimensional vectors (millions of components), strong cancellation between positive and negative terms makes $|L|$ and $|R|$ orders of magnitude smaller than $\|\widetilde{\mathbf{M}}(\mathbf{x}_0)\mathbf{p}\|_2\|\boldsymbol{\lambda}\|_2$, rendering $\varepsilon_{\mathrm{rel}}$ a stringent metric that amplifies FP32 rounding differences.
The norm-scaled error $\varepsilon_{\mathrm{norm}}$ instead normalizes $|L - R|$ by $\|\widetilde{\mathbf{M}}(\mathbf{x}_0)\mathbf{p}\|_2\|\boldsymbol{\lambda}\|_2$.
\paragraph{CUDA Graph capture fidelity \texorpdfstring{$\delta_{\mathrm{graph}}$}{delta\_graph}}
In operational 4D-Var, PlaSTiC fuses physics kernels with \texttt{torch.compile} and captures each time step's forward and VJP passes as CUDA Graphs.
To confirm that CUDA Graph capture preserves the exact reverse-mode adjoint, we compare the full 90-step production CUDA Graph backward sweep ($\widetilde{\mathbf{M}}^*_{\mathrm{graph}}$) against step-by-step uncaptured reverse-mode replay using the identical compiled physics modules ($\widetilde{\mathbf{M}}^*_{\mathrm{eager}}$) along the same recorded trajectory:
\begin{equation}
  \delta_{\mathrm{graph}}
  = \frac{\bigl\|\widetilde{\mathbf{M}}^*_{\mathrm{graph}}(\mathbf{x}_0)\boldsymbol{\lambda}
               - \widetilde{\mathbf{M}}^*_{\mathrm{eager}}(\mathbf{x}_0)\boldsymbol{\lambda}\bigr\|_2}
         {\bigl\|\widetilde{\mathbf{M}}^*_{\mathrm{eager}}(\mathbf{x}_0)\boldsymbol{\lambda}\bigr\|_2}.
  \label{eq:si-graph-fid}
\end{equation}
A value of $\delta_{\mathrm{graph}} = 0$ confirms that CUDA Graph acceleration introduces zero numerical discrepancy relative to uncaptured step-by-step backpropagation.

\subsubsection{Finite-difference TLM verification results}

To compare the TLM directly against the true nonlinear trajectory $\Delta\mathcal{M}(\alpha)$, the finite-difference sweep in Supplementary Table~\ref{si:tab:tlm-fd} is run in FP64 (\texttt{float64}/\texttt{complex128}) with vertical diffusion evaluated online and the Kuo gradient limiter disabled so that $\mathbf{M}(\mathbf{x}_0)$ equals the exact derivative of the online physics.
All online physical thresholds remain active.
Because some open-water grid cells in the archived background state sit right on the seawater freezing threshold where an infinitesimal SST perturbation switches the sea-ice formation branch, initial SST increments (together with their coupled surface-temperature and surface-humidity increments) are held fixed within $0.05\;\text{K}$ of the freezing point (18,560 grid cells in \texttt{C1} and 13,865 in \texttt{C489}) so that $\mathbf{x}_0 + \alpha\mathbf{p}$ remains on the local smooth branch at $t = 0$.

\begin{table}[!htbp]
\caption{\textbf{Finite-difference verification of the full online PlaSTiC tangent-linear model (FP64).}
Perturbation-amplitude sweep (\textbf{a}) and optimal-amplitude minima from refined local sweeps (\textbf{b}) for Cycle~1 (\texttt{C1}, 2020-08-19 00:00~UTC) and Cycle~489 (\texttt{C489}, 2020-12-19 00:00~UTC) at T170/L37 ($\Delta t = 240\;\text{s}$, 90 steps per 6-h window; control seed 137).
$\Psi(\alpha)$ and $E(\alpha)$ are defined in Eqs.~\eqref{eq:si-psi}--\eqref{eq:si-taylor-rem}.}
\label{si:tab:tlm-fd}
\footnotesize
\setlength{\tabcolsep}{3.5pt}
\begin{tabular*}{\textwidth}{@{\extracolsep{\fill}}lrrrrrrrr}
\toprule
\multicolumn{9}{l}{\textbf{a, Logarithmic perturbation-amplitude sweep across 4~min (1 step) and 6~h (90 steps)}} \\
\midrule
 & \multicolumn{2}{c}{\texttt{C1} $\cdot$ 4~min} & \multicolumn{2}{c}{\texttt{C1} $\cdot$ 6~h} & \multicolumn{2}{c}{\texttt{C489} $\cdot$ 4~min} & \multicolumn{2}{c}{\texttt{C489} $\cdot$ 6~h} \\
\cmidrule(lr){2-3}\cmidrule(lr){4-5}\cmidrule(lr){6-7}\cmidrule(lr){8-9}
$\alpha$ & $\Psi$ & $E$ & $\Psi$ & $E$ & $\Psi$ & $E$ & $\Psi$ & $E$ \\
\midrule
$10^{0}$   & 7,345.7   & 7,345.7             & 0.0054   & 1.0000              & 12,935.8  & 12,935.8            & 0.0013   & 1.0000 \\
$10^{-1}$  & 1.0619    & 0.3351              & 0.0069   & 1.0000              & 617.0     & 617.0               & 0.0026   & 1.0000 \\
$10^{-2}$  & 1.4583    & 1.0547              & 0.0288   & 1.0002              & 1.0684    & 0.7620              & 0.0046   & 1.0000 \\
$10^{-3}$  & 1.0454    & 0.3021              & 0.2539   & 1.0288              & 1.1505    & 0.7740              & 0.0304   & 1.0003 \\
$10^{-4}$  & 1.3561    & 0.9140              & 2.3482   & 2.5444              & 2.5430    & 2.3591              & 0.2939   & 1.0406 \\
$10^{-5}$  & 3.0275    & 2.8577              & 24.61    & 24.62               & 7.2307    & 7.1618              & 2.8318   & 3.0021 \\
$10^{-6}$  & 1.000000  & $7.13\times 10^{-6}$ & 200.9   & 200.9               & 22.45     & 22.42               & 26.43    & 26.44 \\
$10^{-7}$  & 1.000000  & $4.32\times 10^{-6}$ & 1,188.6 & 1,188.6             & 1.000020  & $1.23\times 10^{-4}$ & 201.9   & 201.9 \\
$10^{-8}$  & 1.000000  & $4.23\times 10^{-5}$ & 9,029.5 & 9,029.5             & 1.000002  & $2.38\times 10^{-5}$ & 1,466.7 & 1,466.7 \\
$10^{-10}$ & 1.000003  & $4.22\times 10^{-3}$ & 1.004302 & $4.77\times 10^{-3}$ & 1.000004 & $1.94\times 10^{-3}$ & 22,825.1 & 22,825.1 \\
$10^{-12}$ & 1.0670    & 0.3691              & 0.5196   & 1.2882              & 1.007480  & 0.1211              & 1.1748   & 0.2536 \\
\midrule
\multicolumn{9}{l}{\textbf{b, Minimum relative Taylor remainder $E$ across horizons from refined amplitude sweeps}} \\
\midrule
Window & \multicolumn{2}{l}{Horizon} & \multicolumn{2}{r}{Optimal $\alpha$} & \multicolumn{2}{r}{$\Psi(\alpha)$} & \multicolumn{2}{r}{Minimum $E(\alpha)$} \\
\midrule
\texttt{C1}   & \multicolumn{2}{l}{4~min (1 step)}   & \multicolumn{2}{r}{$3.0\times 10^{-7}$}  & \multicolumn{2}{r}{1.000000} & \multicolumn{2}{r}{$2.56\times 10^{-6}$} \\
\texttt{C1}   & \multicolumn{2}{l}{2~h (30 steps)}   & \multicolumn{2}{r}{$1.0\times 10^{-8}$}  & \multicolumn{2}{r}{1.000006} & \multicolumn{2}{r}{$1.37\times 10^{-4}$} \\
\texttt{C1}   & \multicolumn{2}{l}{6~h (90 steps)}   & \multicolumn{2}{r}{$3.0\times 10^{-10}$} & \multicolumn{2}{r}{1.000709} & \multicolumn{2}{r}{$1.52\times 10^{-3}$} \\
\texttt{C489} & \multicolumn{2}{l}{4~min (1 step)}   & \multicolumn{2}{r}{$1.5\times 10^{-8}$}  & \multicolumn{2}{r}{1.000003} & \multicolumn{2}{r}{$2.30\times 10^{-5}$} \\
\texttt{C489} & \multicolumn{2}{l}{2~h (30 steps)}   & \multicolumn{2}{r}{$1.0\times 10^{-8}$}  & \multicolumn{2}{r}{0.999996} & \multicolumn{2}{r}{$4.79\times 10^{-5}$} \\
\texttt{C489} & \multicolumn{2}{l}{6~h (90 steps)}   & \multicolumn{2}{r}{$3.0\times 10^{-11}$} & \multicolumn{2}{r}{0.998965} & \multicolumn{2}{r}{$4.04\times 10^{-3}$} \\
\bottomrule
\end{tabular*}
\footnotetext{Vertical diffusion is evaluated online and the Kuo gradient limiter is disabled so that $\mathbf{M}(\mathbf{x}_0)$ equals the exact derivative of the online model; initial SST increments are masked within $0.05\;\text{K}$ of the seawater freezing point. From dense single-step sweeps, the empirical convergence order of $R(\alpha)$ (Eq.~\eqref{eq:si-taylor-order}) is $q = 1.99$ in \texttt{C1} ($\alpha \in [7\times 10^{-7},\, 1.5\times 10^{-6}]$) and $q = 2.00$ in \texttt{C489} ($\alpha \in [5\times 10^{-8},\, 1\times 10^{-7}]$).}
\end{table}

Supplementary Table~\ref{si:tab:tlm-fd} confirms that PlaSTiC's forward-mode TLM passes the finite-difference Taylor test across both assimilation windows and all three horizons (4~min, 2~h and 6~h).
Over a single 4-min coupled step, dense local sweeps within the smooth regime yield empirical remainder convergence orders of $q = 1.99$ in \texttt{C1} ($\alpha \in [7\times 10^{-7},\, 1.5\times 10^{-6}]$) and $q = 2.00$ in \texttt{C489} ($\alpha \in [5\times 10^{-8},\, 1\times 10^{-7}]$), matching the theoretical second-order $O(\alpha^2)$ scaling of an exact first derivative and driving the relative remainder down to $E = 2.56\times 10^{-6}$ (\texttt{C1}) and $2.30\times 10^{-5}$ (\texttt{C489}) with $|\Psi - 1| \le 3\times 10^{-6}$.
Over 2~h (30 steps), $E$ reaches $1.37\times 10^{-4}$ (\texttt{C1}) and $4.79\times 10^{-5}$ (\texttt{C489}) at $\alpha = 10^{-8}$.
Over the full 6-h assimilation window (90 steps), the refined sweeps achieve $\Psi = 1.000709$ ($E = 0.152\%$) at $\alpha = 3\times 10^{-10}$ in \texttt{C1} and $\Psi = 0.998965$ ($E = 0.404\%$) at $\alpha = 3\times 10^{-11}$ in \texttt{C489}.

The sweep in Supplementary Table~\ref{si:tab:tlm-fd}a also illustrates two physical properties of physics-based GCM linearization.
First, at large and intermediate $\alpha$ (e.g.\ $\alpha \ge 10^{-5}$ at 4~min, or $\alpha \ge 10^{-9}$ at 6~h), perturbations cross discrete switches in the unregularized online parametrizations (convective triggering, condensation and boundary-layer stability regimes) while unregularized linear derivatives amplify steeply over 90 steps, causing $\Psi$ to deviate markedly from $1$ until $\alpha$ enters the narrow sub-threshold linear regime---a direct numerical illustration of why the equation-level gradient regularizations in Methods Section~\ref{two_tricks} are essential for practical 4D-Var optimization.
Second, once $\alpha$ drops to $10^{-12}$, finite-difference cancellation roundoff in FP64 begins to dominate and both $|\Psi - 1|$ and $E$ rise again, exactly as expected in floating-point arithmetic.

\subsubsection{Adjoint consistency and CUDA Graph replay verification results}

To verify adjoint consistency for the operational FP32 4D-Var linearization $\widetilde{\mathbf{M}}$ (frozen vertical-diffusion exchange coefficients and Kuo closure gradient limit of $1$) while isolating CUDA Graph execution, we performed a two-stage audit along the identical recorded production trajectory in \texttt{C1} and \texttt{C489}.
First, we paired independent eager forward-mode JVP ($\widetilde{\mathbf{M}}\mathbf{p}$) with eager reverse-mode VJP ($\widetilde{\mathbf{M}}^*\boldsymbol{\lambda}$) using identical unfused FP32 kernels (\texttt{fused\_longwave=False}) across 12 random vector pairs spanning both windows, two independent control seeds (137 and 269) and three horizons (4~min, 2~h and 6~h).
Second, we verified CUDA Graph capture fidelity (Eq.~\eqref{eq:si-graph-fid}) by comparing the full 90-step production CUDA Graph VJP against step-by-step uncaptured VJP replay with identical compiled physics.

\begin{table}[!htbp]
\caption{\textbf{Adjoint inner-product consistency test of the operational 4D-Var linearization (FP32).}
Paired eager forward-mode JVP ($L = \langle\,\widetilde{\mathbf{M}}\mathbf{p},\, \boldsymbol{\lambda}\,\rangle$) and reverse-mode VJP ($R = \langle\,\mathbf{p},\, \widetilde{\mathbf{M}}^*\boldsymbol{\lambda}\,\rangle$) along the identical recorded production trajectories for Cycle~1 (\texttt{C1}) and Cycle~489 (\texttt{C489}) across 1, 30 and 90 model steps (4~min, 2~h and 6~h).
$\varepsilon_{\mathrm{rel}}$ and $\varepsilon_{\mathrm{norm}}$ are defined in Eqs.~\eqref{eq:si-adjoint-id}--\eqref{eq:si-adjoint-err}.}
\label{si:tab:adjoint-dot}
\footnotesize
\setlength{\tabcolsep}{4pt}
\begin{tabular*}{\textwidth}{@{\extracolsep{\fill}}llrrrrrr}
\toprule
Cycle & Horizon (steps) & Seed ($\mathbf{p}$ / $\boldsymbol{\lambda}$) & $L = \langle\,\widetilde{\mathbf{M}}\mathbf{p},\, \boldsymbol{\lambda}\,\rangle$ & $R = \langle\,\mathbf{p},\, \widetilde{\mathbf{M}}^*\boldsymbol{\lambda}\,\rangle$ & $\varepsilon_{\mathrm{rel}}$ & $\varepsilon_{\mathrm{norm}}$ \\
\midrule
\texttt{C1}   & 4~min (1)   & 137 / 100138 & $-5336.273957$ & $-5336.272457$ & $2.81\times 10^{-7}$ & $4.12\times 10^{-11}$ \\
\texttt{C1}   & 2~h (30)    & 137 / 100167 & $-0.958100$    & $-0.958013$    & $9.10\times 10^{-5}$ & $4.26\times 10^{-8}$ \\
\texttt{C1}   & 6~h (90)    & 137 / 100227 & $+1.079541$    & $+1.079480$    & $5.71\times 10^{-5}$ & $2.71\times 10^{-8}$ \\
\texttt{C1}   & 4~min (1)   & 269 / 100270 & $+2779.691792$ & $+2779.690456$ & $4.81\times 10^{-7}$ & $3.46\times 10^{-11}$ \\
\texttt{C1}   & 2~h (30)    & 269 / 100299 & $-0.659642$    & $-0.659649$    & $1.01\times 10^{-5}$ & $2.98\times 10^{-9}$ \\
\texttt{C1}   & 6~h (90)    & 269 / 100359 & $-0.683943$    & $-0.683942$    & $1.23\times 10^{-6}$ & $3.46\times 10^{-10}$ \\
\midrule
\texttt{C489} & 4~min (1)   & 137 / 100138 & $-0.474698$    & $-0.474700$    & $3.89\times 10^{-6}$ & $1.15\times 10^{-9}$ \\
\texttt{C489} & 2~h (30)    & 137 / 100167 & $+0.414900$    & $+0.414902$    & $4.81\times 10^{-6}$ & $3.17\times 10^{-10}$ \\
\texttt{C489} & 6~h (90)    & 137 / 100227 & $+0.306844$    & $+0.306879$    & $1.17\times 10^{-4}$ & $3.54\times 10^{-9}$ \\
\texttt{C489} & 4~min (1)   & 269 / 100270 & $-0.424253$    & $-0.424248$    & $1.04\times 10^{-5}$ & $2.66\times 10^{-9}$ \\
\texttt{C489} & 2~h (30)    & 269 / 100299 & $-2.167374$    & $-2.167375$    & $1.95\times 10^{-7}$ & $6.06\times 10^{-11}$ \\
\texttt{C489} & 6~h (90)    & 269 / 100359 & $+0.916059$    & $+0.916011$    & $5.28\times 10^{-5}$ & $3.53\times 10^{-9}$ \\
\bottomrule
\end{tabular*}
\footnotetext{Both inner products use FP64 accumulation. Frozen vertical-diffusion exchange coefficients and a Kuo gradient limit of $1$ define $\widetilde{\mathbf{M}}$. Independent 90-step CUDA Graph capture checks (Eq.~\eqref{eq:si-graph-fid}) yielded $\delta_{\mathrm{graph}} = 0.00$ (bitwise identical to uncaptured compiled replay) in both \texttt{C1} and \texttt{C489}.}
\end{table}

Across all 12 matched-path pairs in Supplementary Table~\ref{si:tab:adjoint-dot}, the operational FP32 adjoint satisfies the inner-product identity with a maximum scalar relative discrepancy of $\varepsilon_{\mathrm{rel}} = 1.17\times 10^{-4}$ (0.0117\%, in \texttt{C489} at 6~h) and a maximum norm-scaled residual of $\varepsilon_{\mathrm{norm}} = 4.26\times 10^{-8}$ across all horizons ($2.71\times 10^{-8}$ at 6~h), well below FP32 machine epsilon ($\sim 1.19\times 10^{-7}$).
Moreover, the full 90-step production CUDA Graph VJP matched uncaptured step-by-step compiled replay bitwise across every coupled state tensor in both \texttt{C1} and \texttt{C489} ($\delta_{\mathrm{graph}} = 0.00$).

We also note a practical diagnostic detail regarding compiler fusion in FP32: directly pairing an uncompiled eager JVP with a \texttt{torch.compile}/CUDA-Graph VJP (mixing two distinct execution paths) alters FP32 kernel fusion and rounding order near piecewise-smooth physical thresholds, which inflated the scalar inner-product discrepancy to a maximum of $\varepsilon_{\mathrm{rel}} = 0.160$ ($\varepsilon_{\mathrm{norm}} = 3.67\times 10^{-6}$ at 6~h).
In formal 4D-Var cycling, however, both the forward trajectory and the backward adjoint execute on the identical compiled physics path, so cross-path kernel mismatch never occurs, and the bitwise CUDA Graph replay check confirms exact equivalence of the operational adjoint.

\clearpage
\subsection{Runtime and GPU memory}
\label{si:sec:runtime-memory}

All formal 4D-Var assimilation windows and the instrumented single-window replay were executed on a single NVIDIA GeForce RTX 5090 GPU (32~GiB VRAM) running CUDA~12.8 and PyTorch~2.11.0+cu128 in FP32 (\texttt{float32}) with \texttt{torch.compile}-fused physics modules and step-wise CUDA Graphs.
Each 6-h assimilation window integrates the coupled T170/L37 model ($256\times 512\times 37$, $\Delta t = 240\;\text{s}$) for 90 steps, optimizes a T85 control vector of 1,129,782 components across 25 L-BFGS iterations, and stores one state checkpoint per model step directly in GPU memory (\texttt{checkpoint\_stride = 1}, \texttt{offload\_checkpoints = false}).

Solver wall-clock times cover the initial background forward evaluation, all 25 L-BFGS iterations (each consisting of one 90-step adjoint sweep and an Armijo backtracking line search with one or more 90-step forward trial evaluations) and final analysis scoring; one-time compilation/graph capture, observation reading and archival I/O lie outside the per-window solver timer.
GPU memory is reported in gibibytes ($\text{GiB} = 2^{30}\;\text{bytes}$) using two PyTorch CUDA diagnostics: \emph{peak CUDA allocated memory} (maximum live tensor storage held on the GPU) and \emph{peak CUDA reserved memory} (maximum footprint claimed by the PyTorch CUDA caching allocator, including allocator cache blocks and CUDA Graph memory pools).

\subsubsection{Formal 736-window archive performance}

Across all 736 formal 6-h windows (184~days, 2020-08-19 to 2021-02-19~UTC), PlaSTiC 4D-Var completed 18,400 full-window adjoint sweeps and 18,802 line-search forward trials in a cumulative solver wall-clock time of 64.23~h, accepting all 25 L-BFGS iterations with strict cost decrease in every window and recording zero line-search stops or nonfinite proposals (Supplementary Table~\ref{si:tab:runtime-archive}).

\begin{table}[!htbp]
\caption{\textbf{Runtime and GPU memory statistics across the 736 formal 4D-Var assimilation windows.}
Measurements from cycles 0001--0736 on one NVIDIA GeForce RTX 5090 GPU (T170/L37, 90 steps per 6-h window, 25 accepted L-BFGS iterations per window, step-wise GPU checkpointing).
P05 and P95 denote empirical 5th and 95th percentiles.}
\label{si:tab:runtime-archive}
\footnotesize
\setlength{\tabcolsep}{3.5pt}
\begin{tabular*}{\textwidth}{@{\extracolsep{\fill}}llrrrrrr}
\toprule
Measurement & Unit & Samples & Mean & Median & P05 & P95 & Max \\
\midrule
Initial background forward evaluation & s / window     & 736    & 2.53   & 2.53   & 2.51   & 2.54   & 2.73 \\
One adjoint sweep (90-step VJP)       & s / call       & 18,400 & 9.88   & 9.88   & 9.83   & 9.92   & 9.96 \\
Line search with forward trials       & s / iter.      & 18,400 & 2.58   & 2.53   & 2.51   & 2.55   & 7.55 \\
Adjoint plus line search              & s / iter.      & 18,400 & 12.46  & 12.42  & 12.35  & 12.46  & 17.39 \\
All 25 adjoint sweeps                 & s / window     & 736    & 246.97 & 247.12 & 246.14 & 247.67 & 247.88 \\
All forward trials in line searches   & s / window     & 736    & 64.59  & 63.51  & 62.84  & 67.93  & 71.18 \\
Full solve with 25 L-BFGS iterations  & s / window     & 736    & 314.16 & 313.69 & 311.65 & 316.87 & 321.53 \\
Forward trials in line searches       & calls / window & 736    & 25.55  & 25.00  & 25.00  & 27.00  & 28.00 \\
Peak CUDA allocated memory            & GiB            & 736    & 13.69  & 13.72  & 13.59  & 13.73  & 13.73 \\
Peak CUDA reserved memory             & GiB            & 736    & 23.35  & 23.39  & 23.25  & 23.39  & 23.39 \\
\bottomrule
\end{tabular*}
\footnotetext{Total archive work comprises 18,400 adjoint sweeps and 18,802 line-search forward trials (cumulative solver time 64.23~h; amortized cost of 2.53~s per line-search forward trial). Solver timing includes the initial forward pass, all optimization iterations and final analysis scoring, excluding compilation/graph capture and I/O. Memory values use binary gibibytes ($1\;\text{GiB} = 2^{30}\;\text{bytes}$).}
\end{table}

Several operational characteristics stand out from Supplementary Table~\ref{si:tab:runtime-archive}.
A single 6-h nonlinear forward integration takes a median of 2.53~s (P05--P95: 2.51--2.54~s), whereas one complete 90-step adjoint sweep takes a median of 9.88~s (P05--P95: 9.83--9.92~s)---a backward-to-forward runtime ratio of $3.90\times$, firmly within the theoretical $3\text{--}5\times$ bound of reverse-mode automatic differentiation.
Line-search backtracking is infrequent: windows require a mean of 25.55 forward trials across 25 iterations (median 25, P95 27, maximum 28), confirming that the initial L-BFGS step is accepted on the first trial in the vast majority of iterations and keeping the median iteration cost at 12.42~s.
Across the full 25-iteration solve, total wall-clock time has a median of 313.69~s ($\approx 5\;\text{min}\;14\;\text{s}$; P05--P95: 311.65--316.87~s; maximum 321.53~s), of which adjoint backpropagation accounts for 78.6\% (mean 246.97~s) and line-search forward trials account for 20.6\% (mean 64.59~s).
GPU memory usage is highly stationary across the six-month cycling period, peaking at 13.73~GiB of live allocated tensors and 23.39~GiB of allocator-reserved memory, fitting comfortably on a single 32-GiB GPU without host-memory checkpoint offloading.

\subsubsection{Instrumented Cycle~1 replay and per-iteration stability}

To measure synchronized per-phase memory peaks and verify runtime reproducibility independently of the cycling loop, we ran an instrumented replay of Cycle~1 (2020-08-19 00:00~UTC) on the RTX 5090 with explicit CUDA synchronization around every forward and adjoint call (Supplementary Table~\ref{si:tab:runtime-replay}).
One-time CUDA Graph capture took 16.67~s with a warm compilation cache before the solver timer started.
The replay accepted all 25 L-BFGS iterations in 318.49~s (using 27 line-search forward trials), reducing the normalized cost $J$ from 4.270832 to 0.764056 (within 0.015\% of the archived Cycle~1 value of 0.763944), with phase peaks of 12.92~GiB allocated and 22.53~GiB reserved.

\begin{table}[!htbp]
\caption{\textbf{Phase-by-phase breakdown of an instrumented Cycle~1 replay on RTX 5090.}
Synchronized wall-clock times and peak CUDA memory recorded during an isolated reproduction of Cycle~1 (2020-08-19 00:00~UTC, 150,059 assimilated observations).}
\label{si:tab:runtime-replay}
\footnotesize
\setlength{\tabcolsep}{4pt}
\begin{tabular*}{\textwidth}{@{\extracolsep{\fill}}lrrrrr}
\toprule
Phase & Calls & Mean (s) & Total (s) & Peak allocated (GiB) & Peak reserved (GiB) \\
\midrule
Initial background forward evaluation & 1  & 2.51   & 2.51   & 12.21 & 21.66 \\
One complete adjoint sweep            & 25 & 9.90   & 247.54 & 12.85 & 22.53 \\
90-step forward in line search        & 27 & 2.52   & 68.12  & 12.92 & 22.53 \\
Full 25-iteration solve               & 1  & 318.49 & 318.49 & 12.92 & 22.53 \\
\bottomrule
\end{tabular*}
\footnotetext{Each call is bracketed by \texttt{torch.cuda.synchronize}. Phase memory peaks include model weights and persistent allocations present at phase entry. One-time CUDA Graph setup took 16.67~s (warm compilation cache) prior to starting the solver timer. The replay reduced $J$ from 4.270832 to 0.764056.}
\end{table}

Finally, Supplementary Table~\ref{si:tab:runtime-iter} details timing by L-BFGS iteration across all 736 archived windows alongside the instrumented Cycle~1 replay.
Adjoint sweep runtime exhibits virtually zero drift across the 25 iterations (iteration medians span 9.878--9.884~s with P05--P95 consistently around 9.83--9.92~s), and median line-search duration remains flat at 2.53~s per iteration (mean forward trials per iteration ranging from 1.000 at iteration~2 to 1.068 at iteration~6), confirming predictable, steady computational throughput throughout optimization.

\begin{table}[!htbp]
\caption{\textbf{Adjoint and line-search runtime by L-BFGS iteration.}
Summary across all 736 formal assimilation windows (median, P05 and P95 adjoint sweep time, median line-search time and mean forward trials per iteration) alongside the instrumented Cycle~1 replay.}
\label{si:tab:runtime-iter}
\footnotesize
\setlength{\tabcolsep}{3pt}
\begin{tabular*}{\textwidth}{@{\extracolsep{\fill}}rrrrrrrr}
\toprule
 & \multicolumn{5}{c}{Formal 736-window archive} & \multicolumn{2}{c}{Cycle~1 replay} \\
\cmidrule(lr){2-6}\cmidrule(lr){7-8}
Iter. & Adj.\ med. & Adj.\ P05 & Adj.\ P95 & Search med. & Mean & Adjoint & Search \\
 & (s) & (s) & (s) & (s) & trials & (s) & (s) \\
\midrule
1  & 9.879 & 9.833 & 9.919 & 2.532 & 1.035 & 9.945 & 5.024 \\
2  & 9.883 & 9.837 & 9.924 & 2.532 & 1.000 & 9.877 & 2.515 \\
3  & 9.881 & 9.830 & 9.916 & 2.532 & 1.001 & 9.878 & 2.516 \\
4  & 9.878 & 9.838 & 9.919 & 2.532 & 1.004 & 9.899 & 2.517 \\
5  & 9.882 & 9.836 & 9.922 & 2.532 & 1.004 & 9.880 & 2.526 \\
6  & 9.879 & 9.833 & 9.919 & 2.533 & 1.068 & 9.892 & 2.522 \\
7  & 9.882 & 9.835 & 9.919 & 2.532 & 1.011 & 9.874 & 2.513 \\
8  & 9.881 & 9.835 & 9.917 & 2.533 & 1.030 & 9.905 & 2.523 \\
9  & 9.880 & 9.835 & 9.920 & 2.532 & 1.035 & 9.900 & 2.531 \\
10 & 9.881 & 9.833 & 9.920 & 2.532 & 1.029 & 9.897 & 2.527 \\
11 & 9.880 & 9.833 & 9.919 & 2.532 & 1.042 & 9.878 & 2.529 \\
12 & 9.881 & 9.834 & 9.918 & 2.532 & 1.042 & 9.884 & 2.526 \\
13 & 9.882 & 9.833 & 9.919 & 2.532 & 1.019 & 9.926 & 5.065 \\
14 & 9.880 & 9.832 & 9.919 & 2.532 & 1.024 & 9.917 & 2.527 \\
15 & 9.883 & 9.834 & 9.921 & 2.532 & 1.027 & 9.883 & 2.526 \\
16 & 9.882 & 9.835 & 9.918 & 2.532 & 1.038 & 9.918 & 2.526 \\
17 & 9.883 & 9.834 & 9.920 & 2.532 & 1.015 & 9.907 & 2.535 \\
18 & 9.880 & 9.836 & 9.920 & 2.532 & 1.026 & 9.911 & 2.537 \\
19 & 9.883 & 9.833 & 9.920 & 2.532 & 1.016 & 9.908 & 2.532 \\
20 & 9.880 & 9.835 & 9.918 & 2.532 & 1.024 & 9.931 & 2.528 \\
21 & 9.884 & 9.836 & 9.918 & 2.532 & 1.016 & 9.900 & 2.522 \\
22 & 9.881 & 9.831 & 9.918 & 2.532 & 1.015 & 9.919 & 2.523 \\
23 & 9.882 & 9.831 & 9.920 & 2.531 & 1.004 & 9.896 & 2.531 \\
24 & 9.879 & 9.836 & 9.916 & 2.531 & 1.007 & 9.906 & 2.514 \\
25 & 9.883 & 9.833 & 9.919 & 2.527 & 1.012 & 9.906 & 2.530 \\
\bottomrule
\end{tabular*}
\footnotetext{Each archive row summarizes that iteration across all 736 formal windows. In the Cycle~1 replay, iterations~1 and~13 required two line-search forward trials ($\approx 5.0\;\text{s}$), whereas all remaining 23 iterations accepted the initial step on the first trial ($\approx 2.5\;\text{s}$).}
\end{table}

\clearpage
\subsection{Baseline methods}
\label{si:sec:baseline-methods}

\paragraph{3D-FGAT}
3D-FGAT\cite{fisher2001,lawless2010} retains the temporal fidelity of observation innovations along the evolving background forecast $\mathbf{x}_b(t) = \mathcal{M}_{0\to t}(\mathbf{x}_b)$, but approximates the analysis increment $\delta\mathbf{x} = \beta\mathbf{B}^{1/2}\mathbf{z}$ as stationary throughout the window (with prior scaling $\beta = 1.0$).
Replacing $\mathcal{M}_{0\to t}(\mathbf{x}_b + \delta\mathbf{x})$ with $\mathbf{x}_b(t) + \delta\mathbf{x}$ yields the variational objective
\begin{equation}
  J_{\mathrm{FGAT}}(\mathbf{z}) = \frac{1}{2N}\left[
    \sum_{t \in \{2,4,6\}\,\mathrm{h}}
    \left\| \mathbf{R}_t^{-1/2}\!\left[
      \mathcal{H}_t\!\left(\mathbf{x}_b(t) + \beta\mathbf{B}^{1/2}\mathbf{z}\right) - \mathbf{y}_t
    \right] \right\|_2^2
    + \|\mathbf{z}\|_2^2
  \right].
\end{equation}
Because $\mathbf{x}_b(t)$ is held fixed during minimization, $\nabla_{\mathbf{z}} J_{\mathrm{FGAT}}$ requires only the observation-operator transpose $\mathbf{H}_t^\top$ and $\mathbf{B}^{1/2\top}$, bypassing any model adjoint at the cost of static, flow-independent background-error covariances.
The L-BFGS optimizer is run for up to 50 iterations.
The resulting increment is added to the background state at the window midpoint (+3~h) and integrated nonlinearly to +6~h.

\paragraph{4D-LETKF}
4D-LETKF\cite{hunt2007} replaces adjoint backpropagation with an evolving ensemble of $k$ nonlinear forecasts to estimate flow-dependent, multivariate background-error covariances.
Each ensemble member $\mathbf{x}^{(i)}$ ($i = 1,\dots,k$) integrates across the 6-h window.
Let $\mathbf{X}_b$ hold the $k$ window-end (+6~h) state perturbations $\mathbf{x}_b^{(i)} - \bar{\mathbf{x}}_b$, let $\widehat{\mathbf{Y}}$ hold the $\sigma_o$-normalized observation perturbations $[\mathcal{H}(\mathbf{x}^{(i)}) - \overline{\mathcal{H}(\mathbf{x})}]/\sigma_o$ stacked across all assimilated observations in the window, and let $\bar{\mathbf{d}} = [\overline{\mathcal{H}(\mathbf{x})} - \mathbf{y}]/\sigma_o$ be the normalized mean innovation.
At each local grid point and vertical level, the LETKF computes analysis weights in the $k$-dimensional ensemble subspace,
\begin{equation}
  \widetilde{\mathbf{P}}_a = \left[\frac{k - 1}{\rho}\mathbf{I} + \widehat{\mathbf{Y}}^\top \boldsymbol{\Lambda}\widehat{\mathbf{Y}}\right]^{-1},
  \qquad
  \bar{\mathbf{w}} = -\widetilde{\mathbf{P}}_a \widehat{\mathbf{Y}}^\top \boldsymbol{\Lambda}\bar{\mathbf{d}},
  \qquad
  \mathbf{W}_a = \left[(k - 1)\widetilde{\mathbf{P}}_a\right]^{1/2},
\end{equation}
where $\rho$ is multiplicative prior inflation and $\boldsymbol{\Lambda}$ is the diagonal observation-error ($\mathbf{R}$) localization weight matrix.
The local analysis ensemble is then reconstructed as $\mathbf{x}_a^{(i)} = \bar{\mathbf{x}}_b + \mathbf{X}_b(\bar{\mathbf{w}} + \mathbf{w}_a^{(i)})$, where $\mathbf{w}_a^{(i)}$ is the $i$-th column of $\mathbf{W}_a$, transferring four-dimensional observational information across the window to the window-end state via ensemble temporal cross-covariances.
We run $k = 16$ full T170/L37 coupled members initialized by independent draws from $\mathbf{B}^{1/2}$, solving the local $k\times k$ eigendecompositions.
Observation-error localization uses a truncated Gaussian weight $\exp[-d^2 / (2L^2)]$ cut off at $2\sqrt{10/3}\,L$, with horizontal scale $L_h = 500\;\text{km}$ and vertical scale $L_v = 0.4$ in $\ln\sigma$.
Variable localization restricts atmospheric, SST and soil updates to their respective observation types (matching the block-diagonal structure of $\mathbf{B}$).
Prior inflation is set to $\rho = 1.0$, combined with Whitaker--Hamill relaxation-to-prior-spread (RTPS) posterior inflation\cite{whitaker2012} $\sigma_a \leftarrow (1 - \alpha)\sigma_a + \alpha\sqrt{\rho}\,\sigma_b$ with $\alpha = 0.75$.

\clearpage
\subsection{Historical simulations of PlaSTiC at T21/L10 resolution}
\label{si:sec:t21-historical}

Because our primary observing-system simulation experiments evaluate PlaSTiC within a synthetic twin framework over 6-h assimilation windows, an independent check of the PyTorch forward model's physical realism and multi-century numerical stability is essential.
To this end, we exercised the forward integration capability of PyTorch PlaSTiC at T21/L10 resolution ($32\times 64$ Gaussian grid, 10 vertical $\sigma$ levels, Gregorian calendar, 48-min coupled time step; 30 steps per day) to conduct multi-century pre-industrial cold-start spin-up runs followed by 165-year historical climate simulations (1850--2014) forced by observed atmospheric $\mathrm{CO_2}$ concentrations.

\subsubsection{Cold-start spin-up and historical experimental design}

Both experiments couple PlaSTiC's PyTorch spectral atmospheric dynamical core, explicit atmospheric physics (surface fluxes, vertical turbulent diffusion, shortwave and longwave radiation, convection and large-scale condensation), five-layer land-surface and snow-pack model, and thermodynamic sea-ice component to two alternative ocean formulations starting from the identical cold initial state:
\begin{enumerate}
  \item \emph{Native 50-m mixed-layer slab ocean.} The same 50-m mixed-layer slab-ocean component employed in the T170/L37 4D-Var experiments, run with zero prescribed external deep-ocean heat flux.
  \item \emph{16-layer three-dimensional ocean (O16).} A conservative PyTorch finite-volume 3D ocean model sharing the 50-m top mixed layer with the atmospheric and sea-ice interface and extending through 16 vertical layers (thicknesses of $50\;\text{m}$ in the surface layer and $50 + 40(l - 1)\;\text{m}$ for subsurface layers $l = 1,\dots,15$, totalling $5{,}000\;\text{m}$). Temperature and salinity are integrated in double precision (FP64) with daily deep-ocean transport (updated every 30 coupled steps from daily-mean freshwater and wind-stress fluxes), minmod-limited advection, depth-dependent vertical diffusion, convective adjustment, land runoff and exchange across three subgrid straits.
\end{enumerate}

During the cold-start spin-up phase, atmospheric $\mathrm{CO_2}$ was held fixed at its pre-industrial value of $284.316853\;\text{ppmv}$.
The slab-ocean configuration was spun up for 200 complete model years and continued to model years 210 and 220; end-of-year checkpoints at years 200, 210 and 220 define a three-member ($n = 3$) initial-condition ensemble.
To accommodate slower deep-ocean thermal adjustment, the coupled O16 configuration was spun up for 510 complete model years, with end-of-year checkpoints at years 490, 500 and 510 providing the corresponding three-member ($n = 3$) initial-condition ensemble.

From each spin-up checkpoint, a historical simulation was integrated for 165 years (1,980 months, January~1850 to December~2014).
External forcing was restricted solely to monthly, 12-latitude-band ($15^{\circ}$ zonal bands spanning $82.5^{\circ}\,\text{S}$ to $82.5^{\circ}\,\text{N}$) historical $\mathrm{CO_2}$ concentrations from input4MIPS\cite{meinshausen2017}, rising from $\sim 284\;\text{ppmv}$ in 1850 to $\sim 398\;\text{ppmv}$ in 2014 (Supplementary Fig.~\ref{si:fig:t21-historical}, inset); anthropogenic aerosols, volcanic eruptions, non-$\mathrm{CO_2}$ greenhouse gases and solar or land-use variations were omitted.
To match observational global surface temperature products, model global mean surface temperature is diagnosed as the Gaussian-area-weighted blend of near-surface air temperature over land and sea ice and sea surface temperature over open ocean (linearly weighted by sea-ice concentration on ocean grid cells).
Annual anomalies are computed for each member relative to its own 1850--1900 baseline mean and compared against four observational records: HadCRUT5\cite{morice2021}, Berkeley Earth\cite{rohde2020}, NOAAGlobalTemp\cite{yin2024} (v6.1.0) and GISTEMP\cite{lenssen2019} (v4, adjusted to the 1850--1900 reference via the 1880--1899 overlap with the other three series).

\subsubsection{Historical \texorpdfstring{$\mathrm{CO_2}$}{CO2}-forced warming response}

\begin{figure}[!htbp]
\centering
\includegraphics[width=\linewidth,height=\textheight,keepaspectratio]{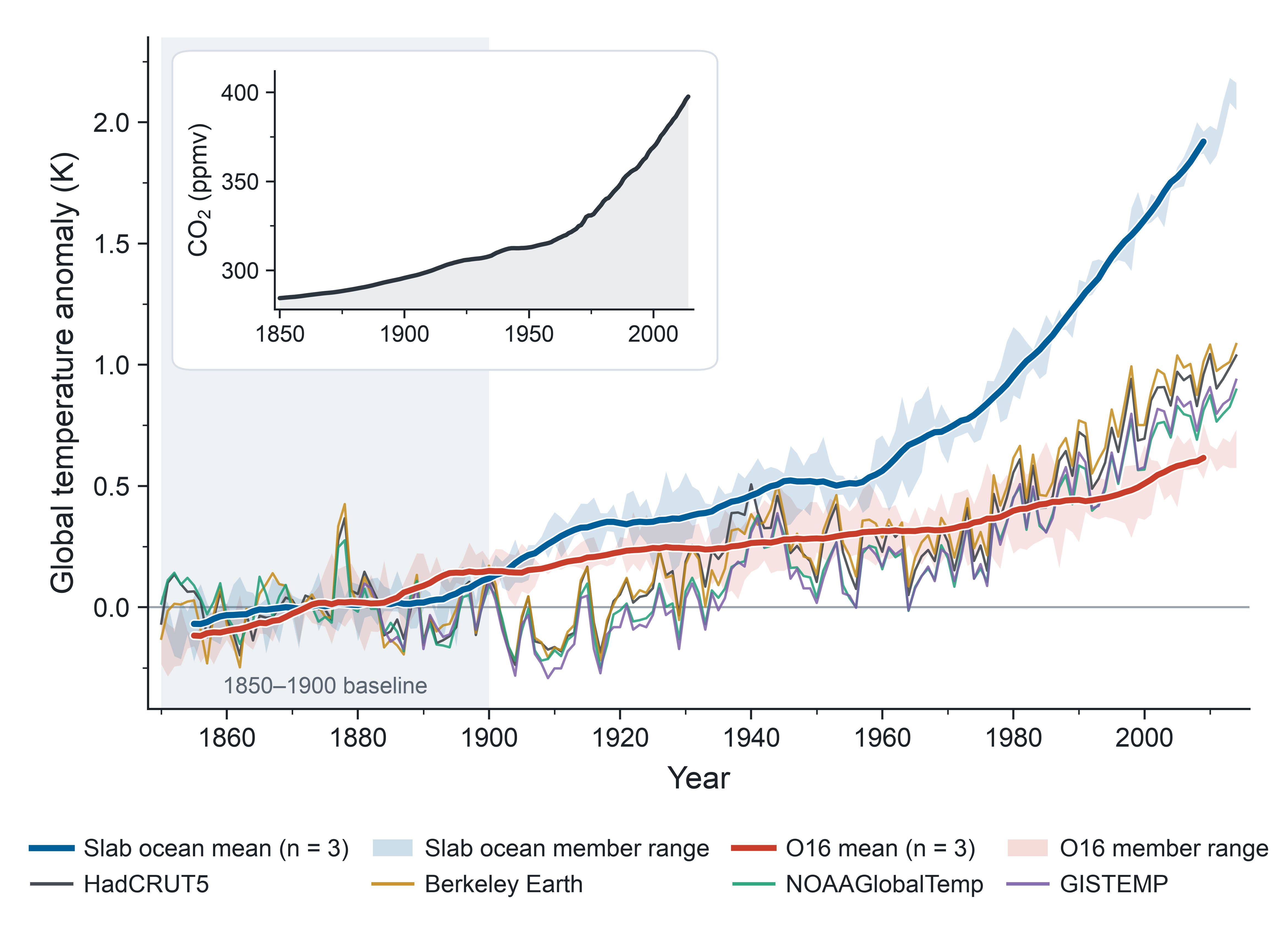}
\caption{\textbf{Historical global mean surface temperature response simulated by PyTorch PlaSTiC at T21/L10 resolution.}
Global blended surface temperature anomalies (K) from 1850 to 2014 relative to the 1850--1900 baseline (light grey shading) for three-member ($n = 3$) historical ensembles driven solely by monthly, latitude-banded input4MIPS $\mathrm{CO_2}$ forcing (upper-left inset, global-mean $\mathrm{CO_2}$ in ppmv).
Thick solid curves show 11-year centred running means of the three-member ensemble mean for the native 50-m slab ocean (blue; initialized from cold-start years 200, 210 and 220) and the coupled 16-layer 3D ocean O16 (red; initialized from cold-start years 490, 500 and 510); matching translucent envelopes span the annual minimum-to-maximum member range.
Thin coloured curves show annual anomalies from four observational datasets (HadCRUT5, Berkeley Earth, NOAAGlobalTemp and GISTEMP).}
\label{si:fig:t21-historical}
\end{figure}

Supplementary Fig.~\ref{si:fig:t21-historical} summarizes the transient global-mean surface temperature evolution across both model ensembles alongside the four observational records.
First, both coupled configurations remain numerically stable across centuries of cold-start integration and the full 1850--2014 transient run without drift blow-up or nonphysical excursions, and both reproduce sustained global-mean warming driven by rising $\mathrm{CO_2}$, with the warming rate accelerating markedly after the mid-twentieth century as $\mathrm{CO_2}$ growth steepens.

Second, the two ocean formulations bracket the observed late-twentieth- and early-twenty-first-century warming in a physically consistent manner.
Under the native 50-m slab ocean (blue curve), the global mean temperature anomaly rises steadily after 1900 and reaches $\sim 1.8\text{--}2.0\;\text{K}$ near the end of the record---stronger than the $\sim 0.9\text{--}1.1\;\text{K}$ observed warming.
This larger transient response is physically expected for two reasons: a shallow 50-m mixed layer has limited heat capacity and lacks deep-ocean heat sequestration, and the $\mathrm{CO_2}$-only protocol excludes the historical cooling contributions of anthropogenic aerosols and episodic volcanic eruptions.
When the same PyTorch atmosphere, land and sea-ice components are coupled to the 16-layer 3D ocean O16 (red curve), deep-ocean heat uptake and circulation substantially damp surface warming (reaching $\sim 0.6\;\text{K}$ in the 11-year centred ensemble mean by the end of the record), with all three ensemble members exhibiting a coherent upward trajectory and modest internal spread.

We note that these T21/L10 runs are idealized $\mathrm{CO_2}$-only simulations rather than fully forced historical attribution experiments, and that slow deep-ocean adjustment remains ongoing in the 500-year O16 spin-up.
Nonetheless, reproducing the sign, timing and ocean-heat-uptake sensitivity of $\mathrm{CO_2}$-driven global warming from a cold start demonstrates that the PyTorch implementation of PlaSTiC captures physically coherent radiative--convective and coupled energy-balance behaviour across climate timescales orders of magnitude longer than the 6-h 4D-Var assimilation window.

\clearpage
\subsection{ERA5-initialized medium-range forecasts of PlaSTiC at T170/L37 resolution}
\label{si:sec:t170-era5-forecast}

An essential complementary verification is whether PlaSTiC remains physically realistic when initialized directly from real-world atmospheric and surface analyses.
To test this, we performed five ten-day (240-h) free global forecasts initialized from ERA5 reanalysis\cite{hersbach2020} using the PyTorch forward integration of PlaSTiC at T170/L37 resolution and evaluated how closely the free-running model tracks the observed ERA5 synoptic trajectory.

\subsubsection{Experimental setup, ERA5 initialization and verification protocol}

All five forecasts used the identical PyTorch PlaSTiC configuration employed in the formal 4D-Var experiments: triangular spectral truncation T170 ($256\times 512$ Gaussian grid, 37 $\sigma$ vertical levels), $\Delta t = 240\;\text{s}$ coupled time step, 50-m mixed-layer slab ocean and thermodynamic sea-ice component.
Each forecast was integrated freely for 10~days (3,600 coupled steps, outputting every 90 steps / 6~h for 41 frames including $t = 0$) in FP32 with TF32 disabled on a single NVIDIA GeForce RTX 5090 GPU.
Following initialization, both the atmosphere and surface components evolved freely without further forcing or nudging, and subsequent ERA5 fields were used strictly for independent verification.

Initial conditions were constructed from WeatherBench~2\cite{rasp2024} $512\times 256$ conservatively regridded hourly ERA5 fields ($u, v, T, q, p_s$, sea surface temperature, sea-ice concentration, soil moisture and snow water equivalent).
Atmospheric variables were bilinearly interpolated to the T170 Gaussian grid, surface pressure was hydrostatically adjusted for orography differences between ERA5 and PlaSTiC, 3D fields were interpolated in $\ln p$ onto the 37 $\sigma$ levels, and prognostic variables were projected into T170 spectral space subject to the model's global-mean $\ln p_s$ constraint.
The leapfrog history time level was initialized equal to the current initial state, and initial cloud cover and cloud water were set to zero.
Land skin and soil temperatures were initialized from CDS ERA5 single-level data for the typhoon, winter and summer cases, and from ERA5 2-m air temperature transitioning toward monthly soil climatology at depth for the Ciara and heat-dome cases; sea-ice thickness used the model climatology with zero initial snow over sea ice.

The five hindcast origins span diverse seasons, hemispheres and high-impact weather regimes:
(1)~\texttt{typhoon2020} (2020-09-01 00:00~UTC), capturing Western North Pacific Typhoons Maysak and Haishen;
(2)~\texttt{ciara2020} (2020-02-07 00:00~UTC), capturing extratropical Storm Ciara crossing the North Atlantic beneath an intense 250-hPa jet;
(3)~\texttt{heatdome2021} (2021-06-24 00:00~UTC), capturing the 2021 Pacific Northwest blocking ridge and heat dome;
(4)~\texttt{winter2020} (2020-01-15 00:00~UTC), capturing East Asian midwinter trough--ridge and low-level thermal evolution; and
(5)~\texttt{summer2020} (2020-07-15 00:00~UTC), capturing East Asian summer monsoon low-level meridional moisture transport.

Paired verification was performed every 6~h against WeatherBench~2\cite{rasp2024} ERA5 interpolated onto the common T170 Gaussian grid using normalized Gaussian quadrature weights in latitude and uniform weights in longitude over common valid grid cells (excluding pressure surfaces below terrain or the lowest model level; mean sea-level pressure verification was restricted to cells where both ERA5 and model terrain are $\le 500\;\text{m}$).
An ERA5 persistence baseline was constructed by holding the initial ERA5 state fixed across all forecast leads.
Northern Hemisphere ($20^{\circ}\text{--}80^{\circ}\,\text{N}$) 500-hPa geopotential height ($Z_{500}$) zonal-eddy wave correlation was computed as the area-weighted correlation after removing each field's zonal mean at every latitude.
All 205 output frames across the five ten-day integrations passed finiteness checks without numerical instability; the peak retained-wavenumber horizontal advective CFL bound, $U_{\max}\sqrt{170\times 171}\,\Delta t_{\mathrm{dyn}}/R$, reached $0.932$ at +42~h of the typhoon case.

\subsubsection{Global synoptic forecast skill}

\begin{table}[!htbp]
\caption{\textbf{Five-case mean global forecast skill of ERA5-initialized PyTorch PlaSTiC at T170/L37 resolution.}
Verification metrics are averaged across the five 10-day free forecasts (\texttt{typhoon2020}, \texttt{ciara2020}, \texttt{heatdome2021}, \texttt{winter2020} and \texttt{summer2020}) against 6-h ERA5 reanalysis on the T170 Gaussian grid.
Northern Hemisphere (NH, $20^{\circ}\text{--}80^{\circ}\,\text{N}$) $Z_{500}$ wave correlation is computed on zonally demeaned height fields.}
\label{si:tab:t170-era5-skill}
\footnotesize
\setlength{\tabcolsep}{3.5pt}
\begin{tabular*}{\textwidth}{@{\extracolsep{\fill}}lrrrrrrr}
\toprule
Lead time & \multicolumn{2}{c}{Global $Z_{500}$ RMSE (m)} & RMSE & \multicolumn{2}{c}{NH $Z_{500}$ wave corr.} & $T_{500}$ RMSE & $U_{250}$ / MSLP RMSE \\
\cmidrule(lr){2-3}\cmidrule(lr){5-6}
 & PlaSTiC & Persistence & red.\ (\%) & PlaSTiC & Persistence & (K) & ($\text{m}\,\text{s}^{-1}$ / hPa) \\
\midrule
Day~1 (+24~h)  & 13.2 &  62.5 & 78.9 & 0.993 & 0.805 & 0.86 &  3.58 / 1.51 \\
Day~3 (+72~h)  & 31.6 & 101.0 & 68.7 & 0.946 & 0.453 & 1.57 &  6.54 / 3.14 \\
Day~5 (+120~h) & 53.0 & 108.3 & 51.0 & 0.832 & 0.319 & 2.40 &  9.63 / 5.26 \\
Day~7 (+168~h) & 72.8 & 112.2 & 35.1 & 0.656 & 0.305 & 3.10 & 12.60 / 7.30 \\
Day~10 (+240~h) & 93.8 & 111.2 & 15.6 & 0.396 & 0.204 & 3.74 & 14.77 / 8.78 \\
\bottomrule
\end{tabular*}
\footnotetext{At Day~3 (+72~h), individual-case global $Z_{500}$ RMSE spans 28.7--36.6~m (PlaSTiC) versus 92.1--109.2~m (persistence); at Day~5 (+120~h), 46.5--63.5~m versus 99.5--124.0~m. The five-case mean NH $Z_{500}$ zonal-eddy correlation crosses $0.6$ at 7.5~days for PlaSTiC compared with 2.0~days for ERA5 persistence.}
\end{table}

\begin{figure}[!htbp]
\centering
\includegraphics[width=\linewidth,height=\textheight,keepaspectratio]{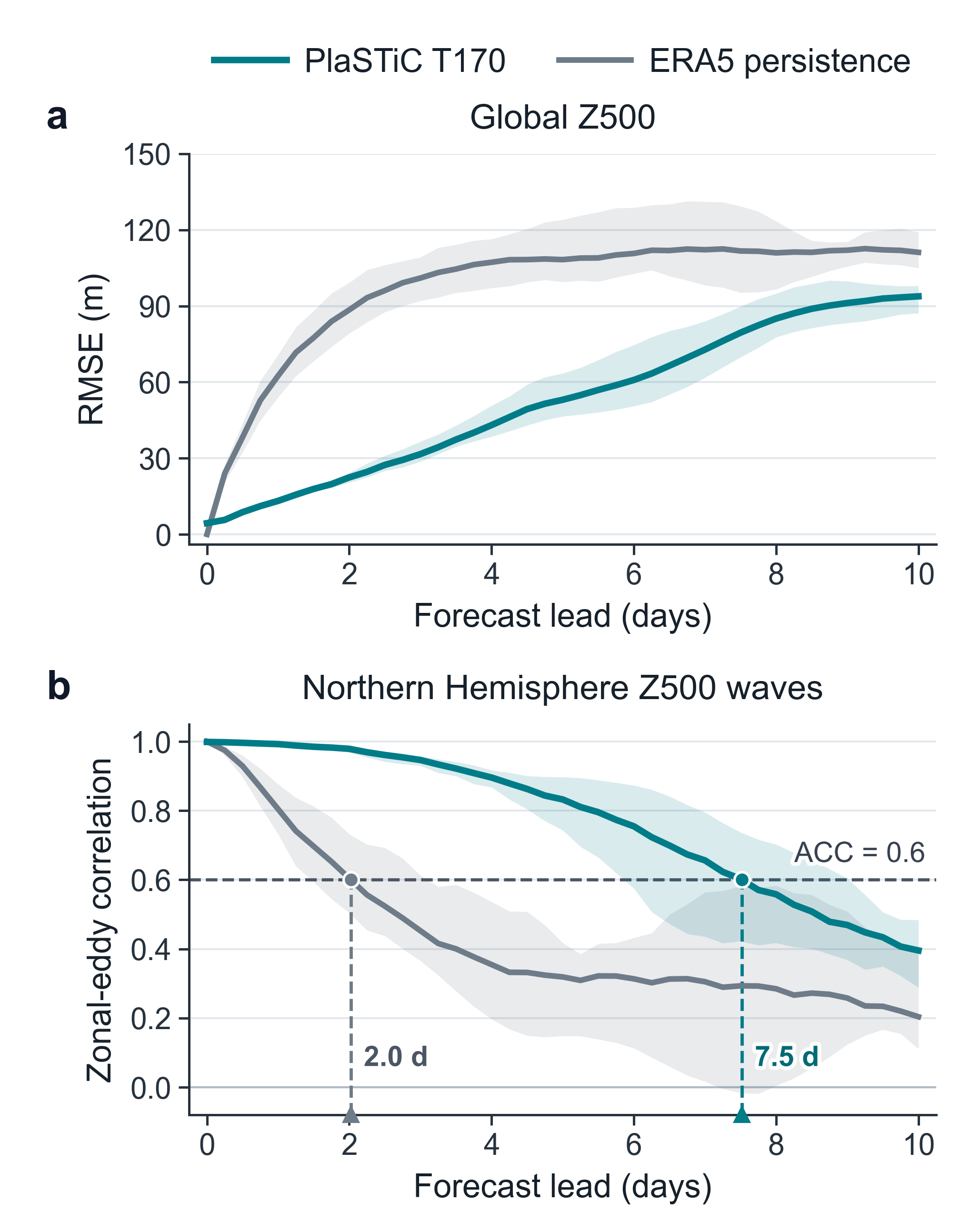}
\caption{\textbf{Global synoptic forecast skill of ERA5-initialized PyTorch PlaSTiC at T170/L37 resolution.}
\textbf{a}, Global 500-hPa geopotential height ($Z_{500}$) RMSE (m) over forecast leads of 0--10~days for PlaSTiC T170 (teal) and ERA5 persistence (grey).
\textbf{b}, Northern Hemisphere ($20^{\circ}\text{--}80^{\circ}\,\text{N}$) $Z_{500}$ zonal-eddy correlation, with dashed vertical markers showing where the five-case mean crosses the 0.6 skill threshold (7.5~days for PlaSTiC versus 2.0~days for persistence).
Solid curves show five-case means and shading spans the minimum-to-maximum range across the five hindcast origins.}
\label{si:fig:t170-synoptic-skill}
\end{figure}

Supplementary Table~\ref{si:tab:t170-era5-skill} and Supplementary Fig.~\ref{si:fig:t170-synoptic-skill} quantify the global medium-range forecast skill across all five cases.
Starting from a small initial-projection residual of 4.4~m in global $Z_{500}$ RMSE at $t = 0$, PlaSTiC exhibits smooth, physically well-behaved error growth across the 10-day window, holding five-case mean global $Z_{500}$ RMSE to 13.2~m at Day~1, 31.6~m at Day~3, 53.0~m at Day~5, 72.8~m at Day~7 and 93.8~m at Day~10.
These represent RMSE reductions relative to ERA5 persistence of 78.9\%, 68.7\%, 51.0\%, 35.1\% and 15.6\%, respectively, with every individual case outperforming its persistence baseline through Day~7 (Day-3 range 28.7--36.6~m; Day-5 range 46.5--63.5~m).

Comparing $Z_{500}$ tendency fields relative to each case's initial state yields a Day-3 change RMSE of 33.2~m against an ERA5 root-mean-square change amplitude of 101.0~m, confirming that PlaSTiC genuinely predicts synoptic wave propagation and amplification rather than relying on persistence.
Accordingly, the five-case mean Northern Hemisphere $Z_{500}$ zonal-eddy correlation remains at 0.993 at Day~1, 0.946 at Day~3, 0.832 at Day~5 and 0.656 at Day~7, maintaining correlation above the canonical 0.6 synoptic-skill threshold out to 7.5~days versus 2.0~days for persistence (Supplementary Fig.~\ref{si:fig:t170-synoptic-skill}b).

\subsubsection{High-impact weather systems and regional synoptic evolution}

\begin{figure}[!htbp]
\centering
\includegraphics[width=0.90\linewidth,height=0.68\textheight,keepaspectratio]{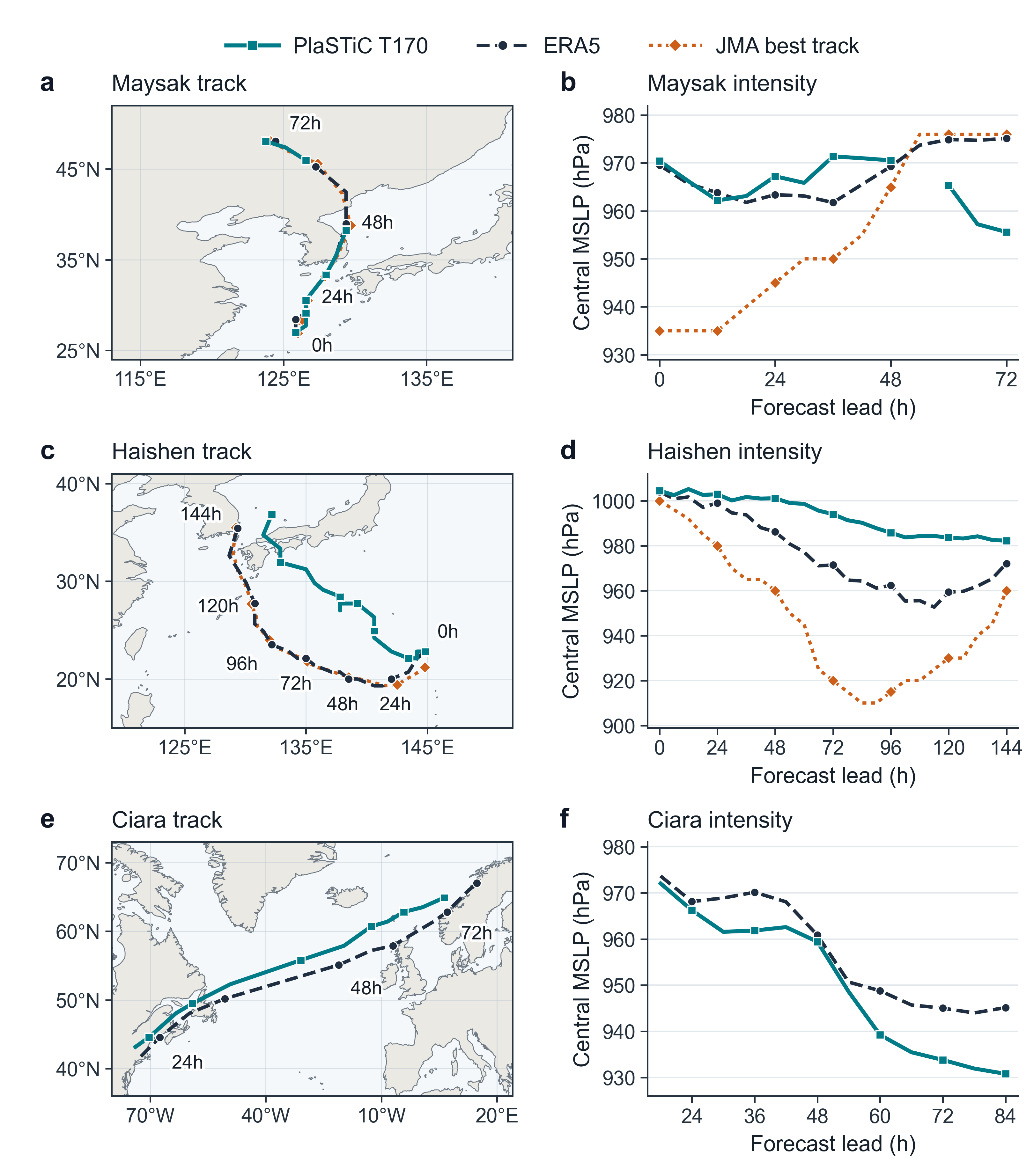}
\caption{\textbf{Closed-isobar cyclone tracks and central pressure evolution in ERA5-initialized PlaSTiC T170 forecasts.}
Left column (\textbf{a},\textbf{c},\textbf{e}): tracked closed-low centre trajectories for PlaSTiC T170 (teal squares), ERA5 (navy dashed circles) and, for tropical cyclones, Japan Meteorological Agency (JMA) best track (orange dotted diamonds).
Right column (\textbf{b},\textbf{d},\textbf{f}): corresponding central mean sea-level pressure (hPa) versus forecast lead time.
Rows show Typhoon Maysak (\textbf{a},\textbf{b}; 0--72~h) and Typhoon Haishen (\textbf{c},\textbf{d}; 0--144~h) from \texttt{typhoon2020} (initialized 2020-09-01 00:00~UTC), and extratropical Storm Ciara (\textbf{e},\textbf{f}; 18--84~h) from \texttt{ciara2020} (initialized 2020-02-07 00:00~UTC).}
\label{si:fig:t170-cyclone-tracks}
\end{figure}

\begin{figure}[!htbp]
\centering
\includegraphics[width=\linewidth,height=\textheight,keepaspectratio]{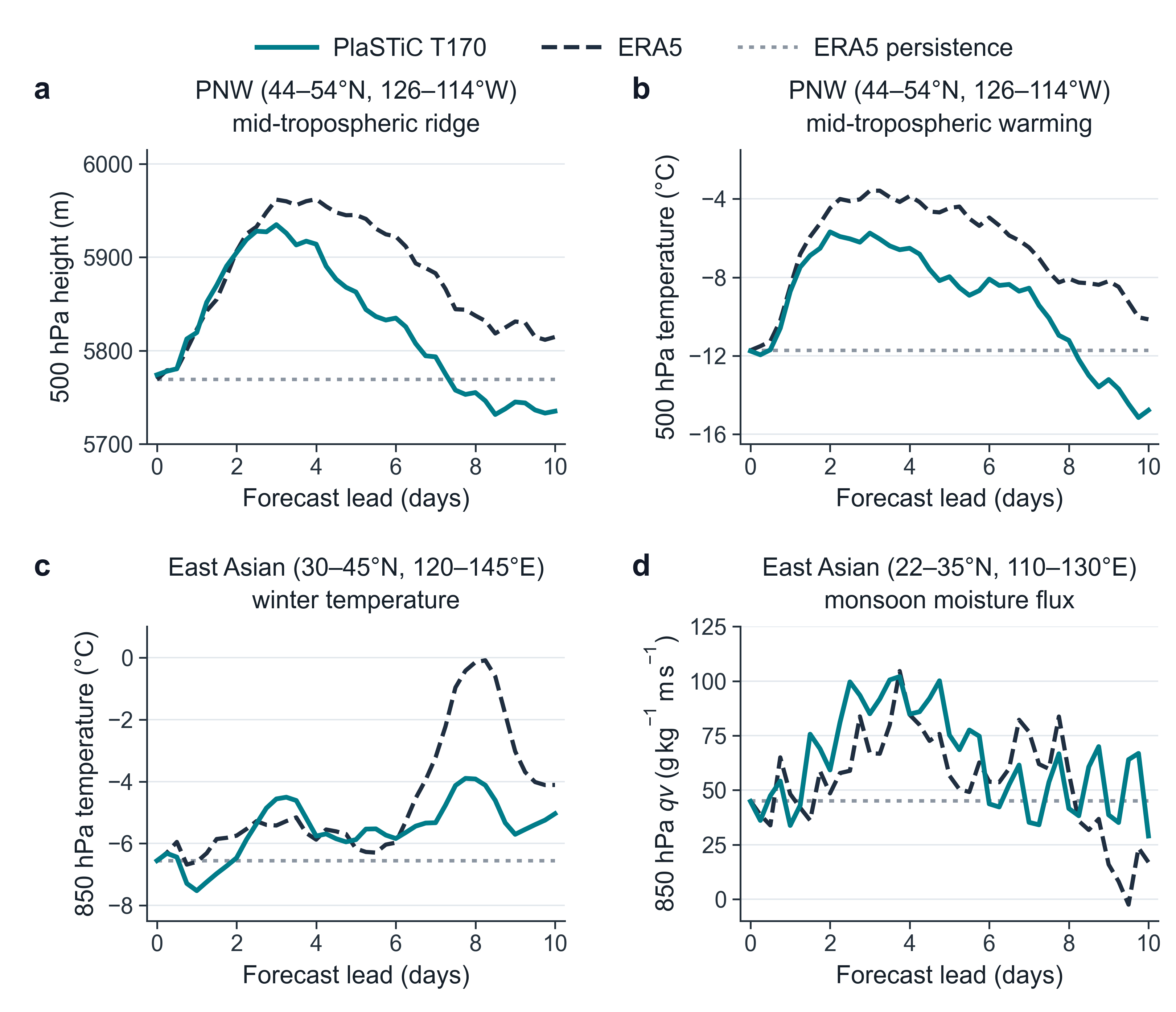}
\caption{\textbf{Regional synoptic evolution across the Pacific Northwest heat dome and East Asian seasonal circulation cases.}
Area-averaged time series over fixed common valid-cell masks comparing PlaSTiC T170 (solid teal), ERA5 (dashed navy) and ERA5 persistence (dotted grey) across 0--10~days.
\textbf{a},\textbf{b}, Pacific Northwest ($44^{\circ}\text{--}54^{\circ}\,\text{N}$, $126^{\circ}\text{--}114^{\circ}\,\text{W}$) 500-hPa geopotential height (\textbf{a}) and 500-hPa temperature (\textbf{b}) during \texttt{heatdome2021}.
\textbf{c}, East Asian ($30^{\circ}\text{--}45^{\circ}\,\text{N}$, $120^{\circ}\text{--}145^{\circ}\,\text{E}$) 850-hPa temperature during \texttt{winter2020}.
\textbf{d}, East Asian ($22^{\circ}\text{--}35^{\circ}\,\text{N}$, $110^{\circ}\text{--}130^{\circ}\,\text{E}$) 850-hPa northward moisture flux ($qv$) during \texttt{summer2020}.}
\label{si:fig:t170-regional-evolution}
\end{figure}

\begin{figure}[p]
\centering
\includegraphics[width=0.95\linewidth,height=0.68\textheight,keepaspectratio]{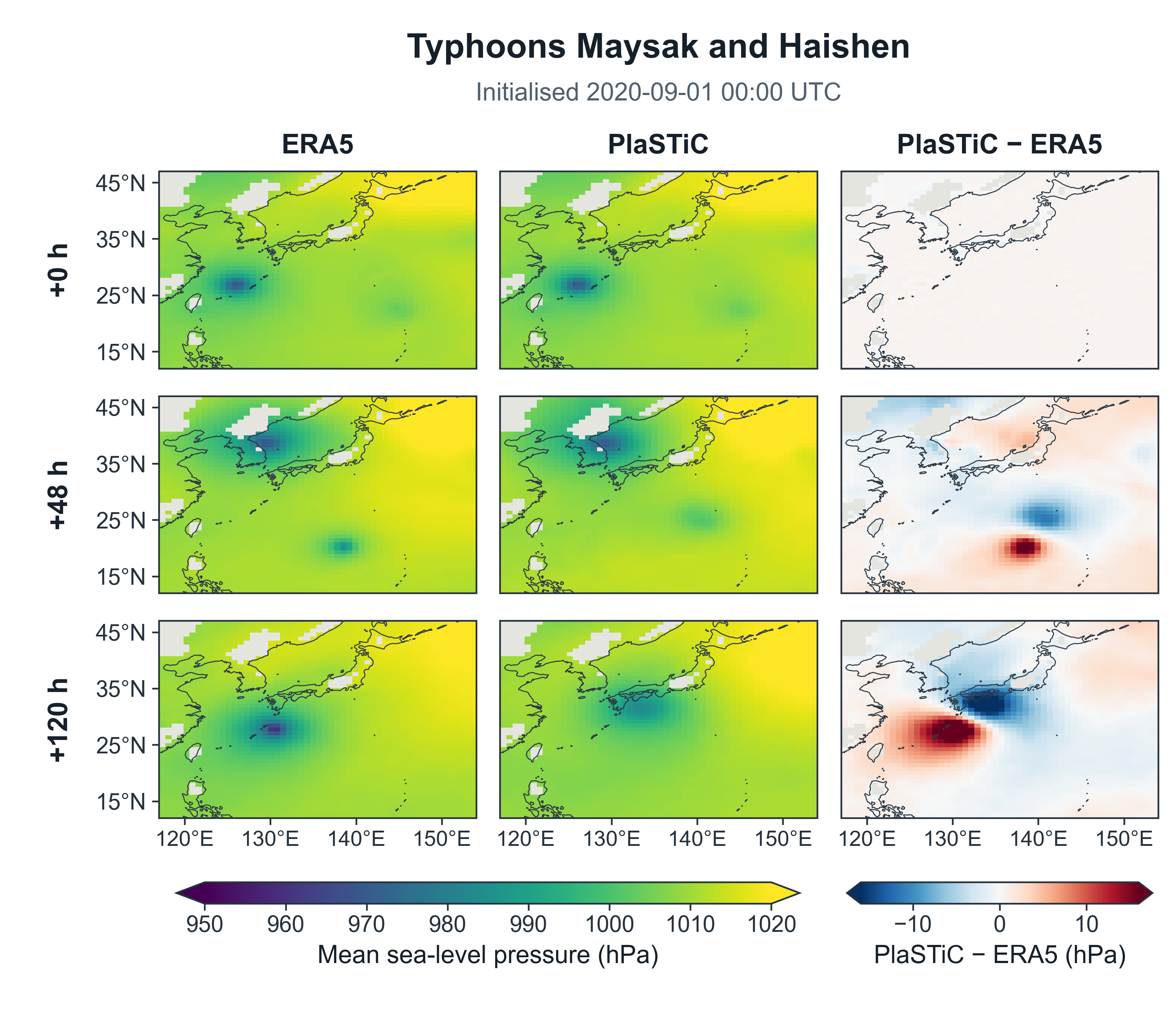}
\caption{\textbf{Spatial evolution of mean sea-level pressure in the \texttt{typhoon2020} forecast (Typhoons Maysak and Haishen).}
Columns compare ERA5, PlaSTiC T170 and their difference (PlaSTiC $-$ ERA5) on the common T170 Gaussian grid at +0~h, +48~h and +120~h from initialization (2020-09-01 00:00~UTC).
Grey shading masks high terrain above 500~m.}
\label{si:fig:t170-state-typhoon}
\end{figure}

\begin{figure}[p]
\centering
\includegraphics[width=0.95\linewidth,height=0.68\textheight,keepaspectratio]{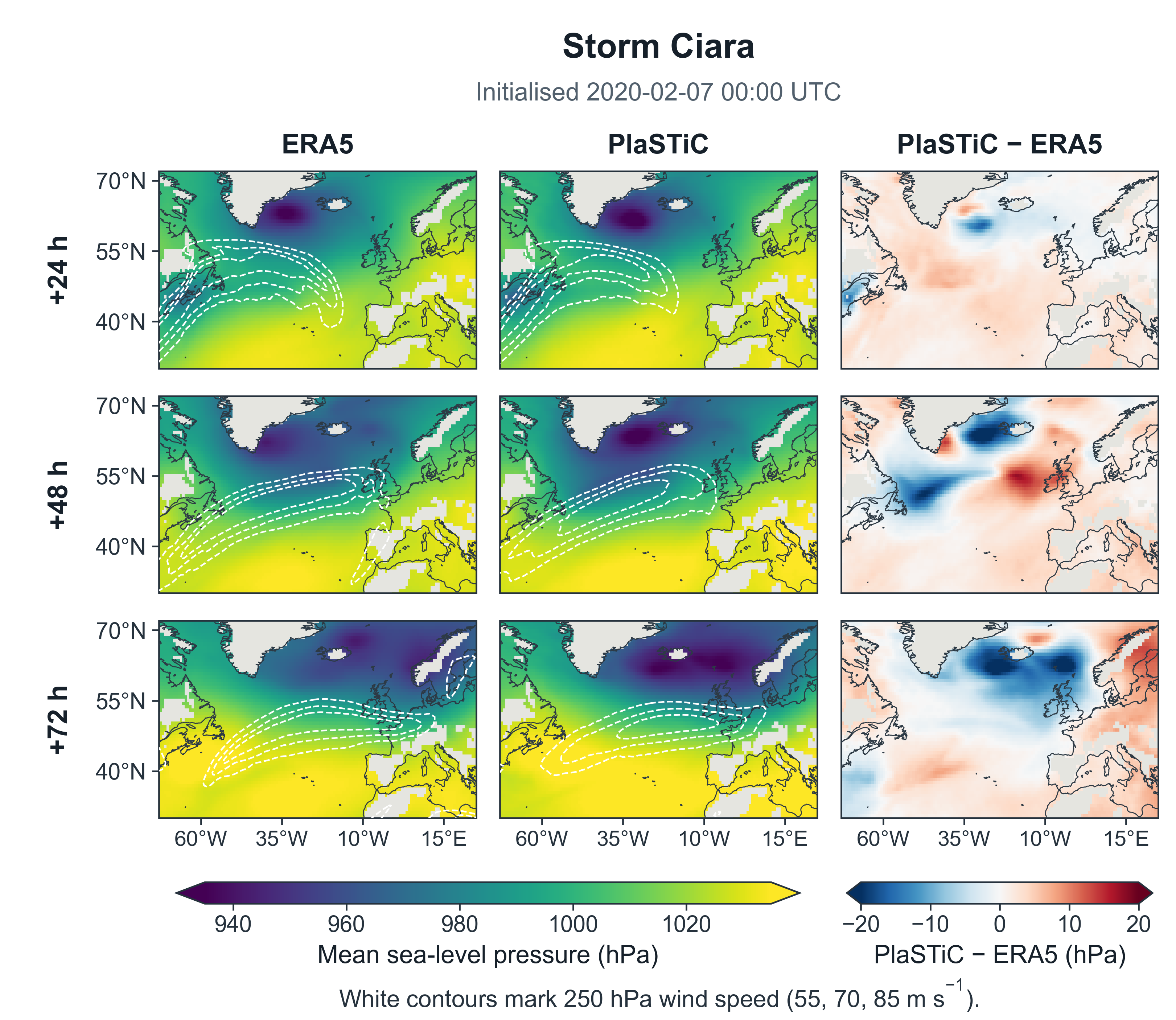}
\caption{\textbf{Spatial evolution of mean sea-level pressure and the 250-hPa jet in the \texttt{ciara2020} forecast (Storm Ciara).}
Columns compare ERA5, PlaSTiC T170 and PlaSTiC $-$ ERA5 MSLP (shading) at +24~h, +48~h and +72~h from initialization (2020-02-07 00:00~UTC); white dashed contours mark 250-hPa wind speed at 55, 70 and $85\;\text{m}\,\text{s}^{-1}$.
Grey shading masks high terrain above 500~m.}
\label{si:fig:t170-state-ciara}
\end{figure}

\begin{figure}[p]
\centering
\includegraphics[width=0.95\linewidth,height=0.68\textheight,keepaspectratio]{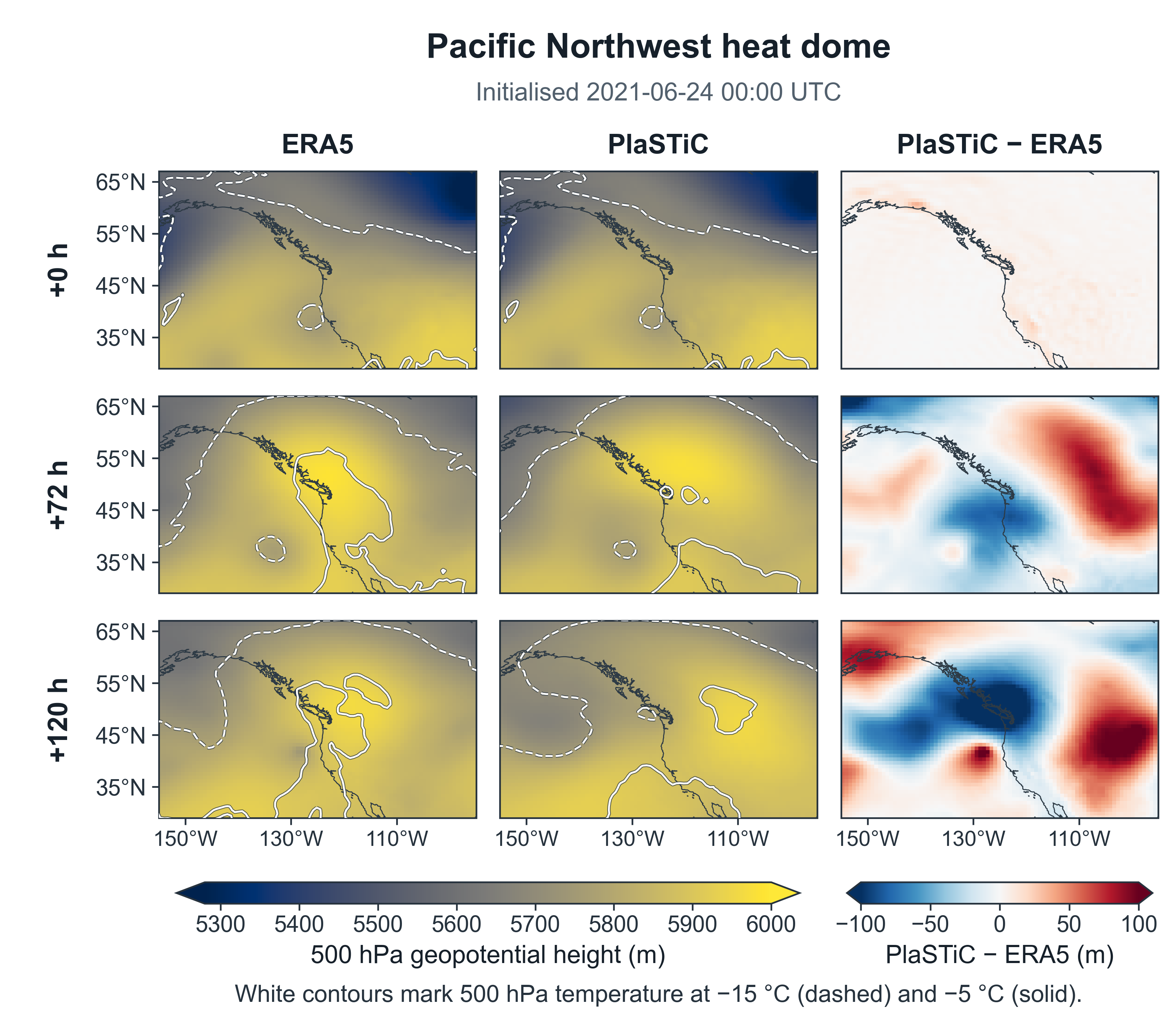}
\caption{\textbf{Spatial evolution of geopotential height and temperature at 500~hPa in the \texttt{heatdome2021} forecast (Pacific Northwest heat dome).}
Shading shows 500-hPa geopotential height for ERA5 and PlaSTiC T170, and their difference (PlaSTiC $-$ ERA5), at +0~h, +72~h and +120~h from initialization (2021-06-24 00:00~UTC).
White contours show 500-hPa temperature at $-15\,^{\circ}\text{C}$ (dashed) and $-5\,^{\circ}\text{C}$ (solid) in the ERA5 and PlaSTiC columns.}
\label{si:fig:t170-state-heatdome}
\end{figure}

\begin{figure}[p]
\centering
\includegraphics[width=0.95\linewidth,height=0.68\textheight,keepaspectratio]{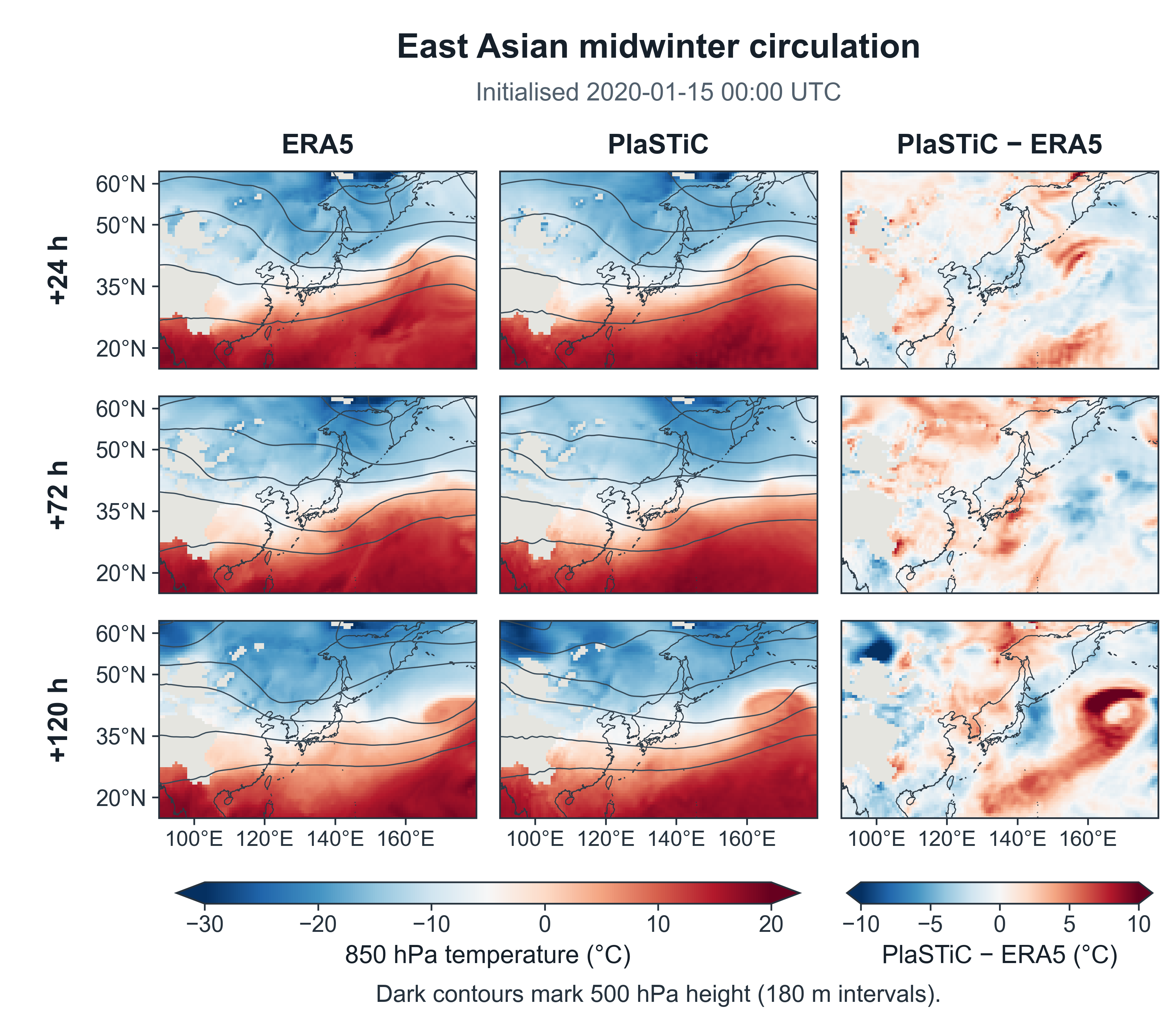}
\caption{\textbf{Spatial evolution of 850-hPa temperature and 500-hPa height in the \texttt{winter2020} forecast (East Asian midwinter circulation).}
Columns compare ERA5, PlaSTiC T170 and PlaSTiC $-$ ERA5 850-hPa temperature (shading) at +24~h, +72~h and +120~h from initialization (2020-01-15 00:00~UTC); dark contours mark 500-hPa geopotential height at 180-m intervals.
Grey shading masks grid cells where 850~hPa lies below terrain.}
\label{si:fig:t170-state-winter}
\end{figure}

\begin{figure}[p]
\centering
\includegraphics[width=0.95\linewidth,height=0.68\textheight,keepaspectratio]{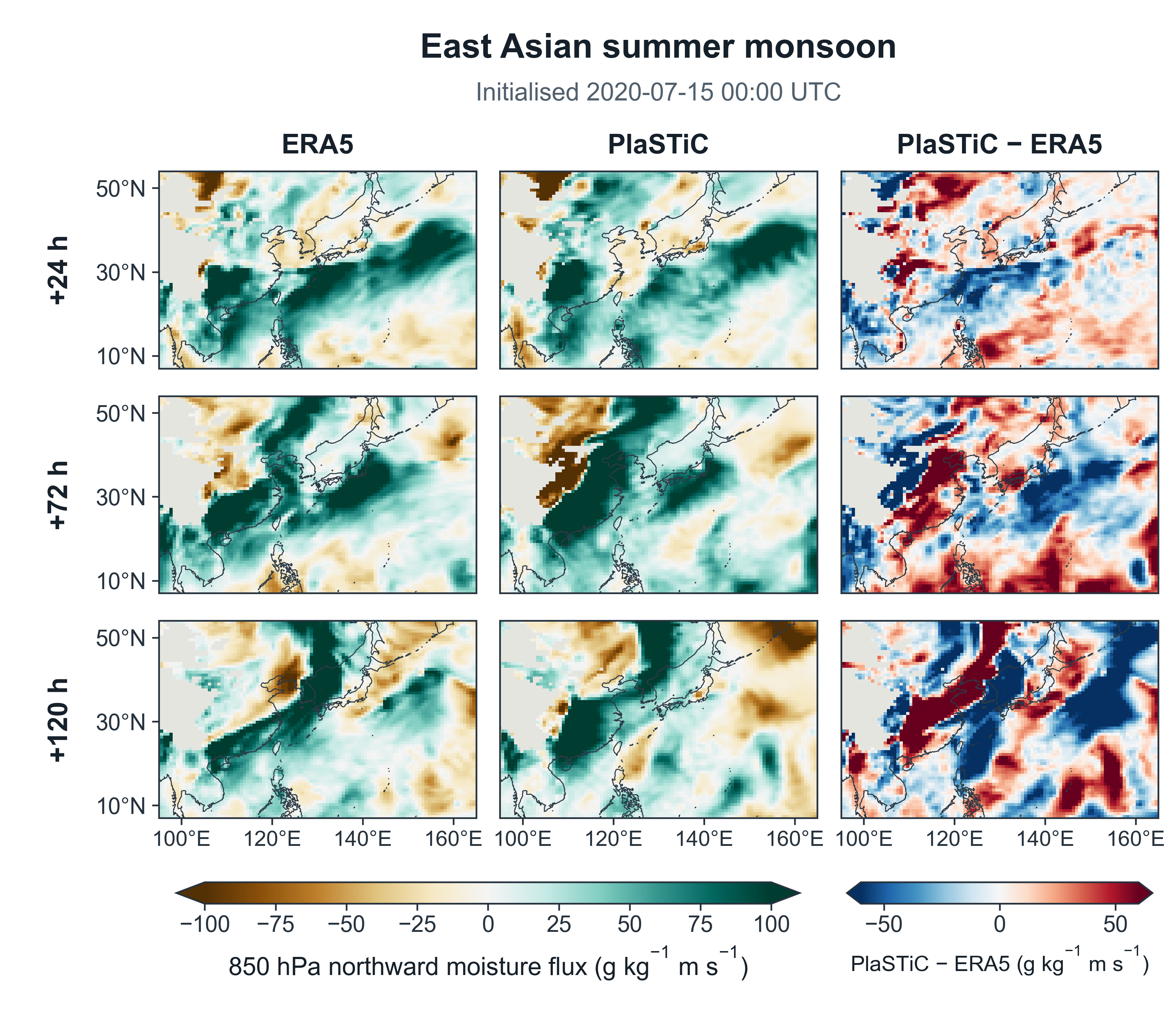}
\caption{\textbf{Spatial evolution of 850-hPa northward moisture flux in the \texttt{summer2020} forecast (East Asian summer monsoon).}
Columns compare ERA5, PlaSTiC T170 and PlaSTiC $-$ ERA5 850-hPa meridional moisture flux ($qv$, positive northward) at +24~h, +72~h and +120~h from initialization (2020-07-15 00:00~UTC).
Grey shading masks grid cells where 850~hPa lies below terrain.}
\label{si:fig:t170-state-summer}
\end{figure}

To examine whether bulk global skill translates into coherent representation of real-world synoptic systems, we tracked closed-isobar cyclone centres (Supplementary Fig.~\ref{si:fig:t170-cyclone-tracks}), regional weather-regime indices (Supplementary Fig.~\ref{si:fig:t170-regional-evolution}) and paired spatial weather maps across all five cases (Supplementary Figs.~\ref{si:fig:t170-state-typhoon}--\ref{si:fig:t170-state-summer}).

In the cyclone tracking diagnostics (Supplementary Fig.~\ref{si:fig:t170-cyclone-tracks}), candidate centres were required to form closed sea-level isobars within a physical displacement bound, cleanly separating Storm Ciara from a deeper secondary low to its north.
For Typhoon Maysak (Supplementary Fig.~\ref{si:fig:t170-cyclone-tracks}a,b), PlaSTiC closely reproduces the northward trajectory across the East China Sea, Korean Peninsula and Northeast China: across the 11 matched non-zero lead times (+6 to +72~h, with a single unclosed step at +54~h during land interaction), the mean centre distance from ERA5 is only 43~km (42~km from the Japan Meteorological Agency RSMC Tokyo best track, \url{https://www.jma.go.jp/jma/jma-eng/jma-center/rsmc-hp-pub-eg/besttrack.html}), although central pressure remains deeper than ERA5 at +72~h (956 vs 975~hPa).
For Typhoon Haishen (Supplementary Fig.~\ref{si:fig:t170-cyclone-tracks}c,d), PlaSTiC captures the general northwestward recurvature toward Japan and Korea but shifts east of the observed track (mean distance 511~km over 24 non-zero leads) and underestimates deep convective intensification (minimum central pressure 982~hPa vs 953~hPa in ERA5 and 910~hPa in JMA).
For extratropical Storm Ciara (Supplementary Fig.~\ref{si:fig:t170-cyclone-tracks}e,f), PlaSTiC captures rapid baroclinic propagation and deepening across the North Atlantic toward northern Europe (+18 to +84~h mean track offset 506~km, with slightly slower eastward translation and deeper minimum pressure of 931~hPa vs 944~hPa in ERA5).

Regional time-series diagnostics (Supplementary Fig.~\ref{si:fig:t170-regional-evolution}) confirm coherent mid- and lower-tropospheric evolution across both extreme-event and seasonal-circulation cases.
During the Pacific Northwest heat dome, PlaSTiC reproduces the rapid amplification of the 500-hPa blocking ridge from 5,774~m to a peak of 5,935~m at +72~h compared with 5,962~m at +96~h in ERA5 (0--5~day temporal correlation $r = 0.905$; Supplementary Fig.~\ref{si:fig:t170-regional-evolution}a).
In PlaSTiC, the regional mean temperature at 500~hPa rose from $-11.8^{\circ}\text{C}$ at initialization to a peak of $-5.7^{\circ}\text{C}$ at +48~h. In ERA5, the temperature peaked at $-3.6^{\circ}\text{C}$ at +78~h (0--5~day $r = 0.950$; Supplementary Fig.~\ref{si:fig:t170-regional-evolution}b).
In the East Asian midwinter case (Supplementary Fig.~\ref{si:fig:t170-regional-evolution}c), PlaSTiC tracks the multi-day 850-hPa temperature fluctuations across Days~0--6 (0--5~day $r = 0.833$) and captures the timing of the Day-8 warming peak with damped amplitude ($-3.9^{\circ}\text{C}$ vs $-0.1^{\circ}\text{C}$ in ERA5).
In the East Asian summer monsoon case (Supplementary Fig.~\ref{si:fig:t170-regional-evolution}d), PlaSTiC captures the strengthening of low-level 850-hPa northward moisture transport ($qv$) over Days~1--4, peaking at $102.1\;\text{g}\,\text{kg}^{-1}\,\text{m}\,\text{s}^{-1}$ at +90~h in close agreement with ERA5 ($104.6\;\text{g}\,\text{kg}^{-1}\,\text{m}\,\text{s}^{-1}$ at +90~h; 0--5~day $r = 0.767$), before weakening relative to ERA5 near Day~7.

Finally, the paired regional weather maps in Supplementary Figs.~\ref{si:fig:t170-state-typhoon}--\ref{si:fig:t170-state-summer} show side-by-side ERA5, PlaSTiC and difference (PlaSTiC $-$ ERA5) fields on identical grids and colour scales at three forecast lead times for every case.
Across all five regimes, PlaSTiC preserves realistic synoptic structures through Days~3--5.

Naturally, as an intermediate-complexity GCM with modified Kuo convection, simplified cloud physics and a 50-m slab ocean, PlaSTiC exhibits growing phase and intensity errors at longer leads.
Nevertheless, the ability to launch directly from real-world ERA5 analyses and maintain close synoptic agreement with ERA5 trajectories for 3--7~days across tropical cyclones, explosive extratropical cyclogenesis, blocking ridges and monsoon regimes confirms that the PyTorch implementation of PlaSTiC at T170/L37 is physically sound and possesses genuine medium-range forecasting capability.

\FloatBarrier
\clearpage
\subsection{Supplementary figures}

\begin{figure}[!htbp]
\centering
\includegraphics[width=0.92\linewidth,height=0.58\textheight,keepaspectratio]{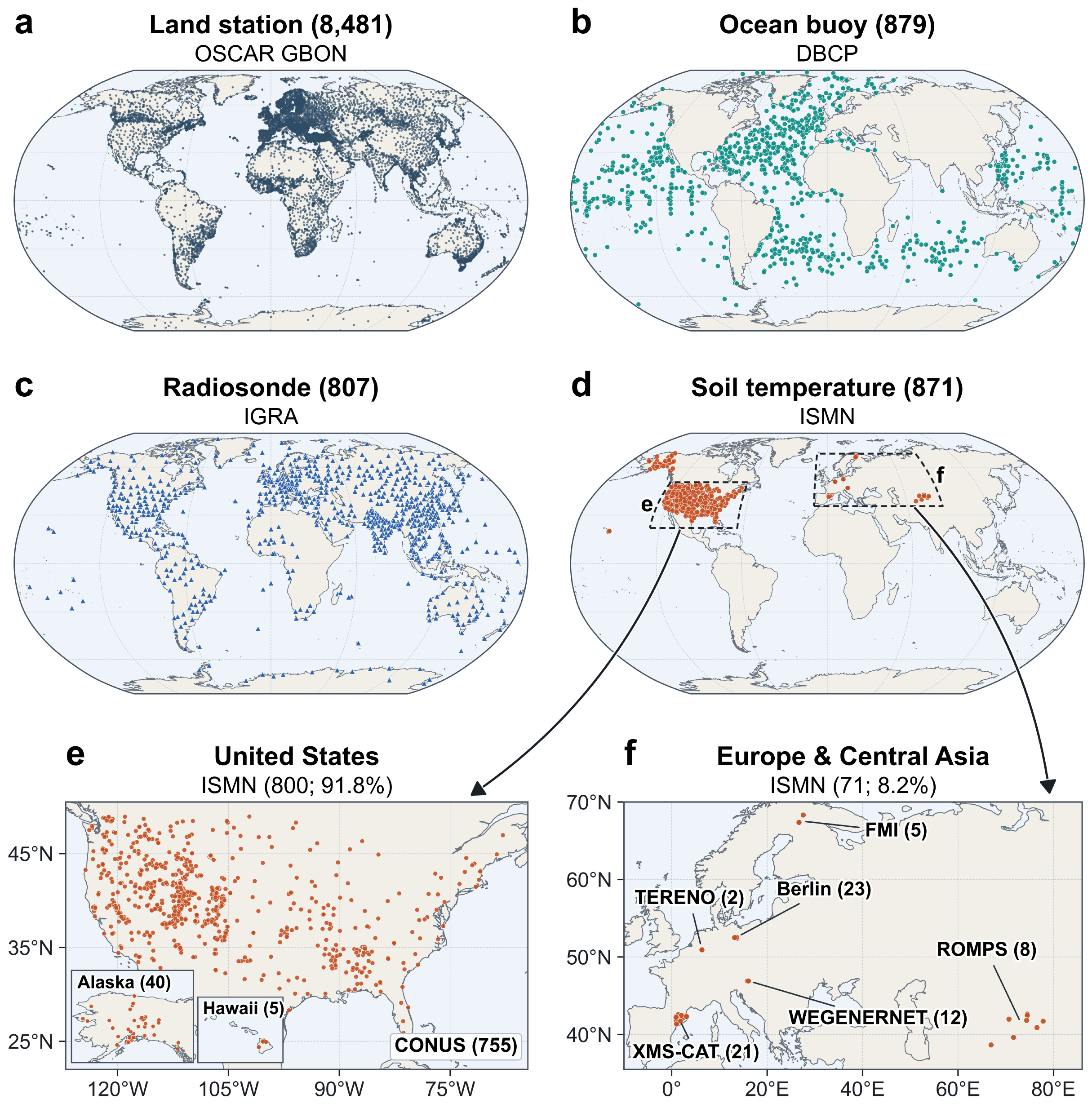}
\caption{\textbf{Spatial distribution of the real-world observing networks used in the T170/L37 assimilation experiments.}
\textbf{a}--\textbf{d}, Global distributions of the four station networks deduplicated within a 1-km great-circle radius: WMO OSCAR Global Basic Observing Network (GBON) land surface stations (8,481 sites; \textbf{a}), Data Buoy Cooperation Panel (DBCP) ocean buoys (879 sites, of which 832 ice-free open-ocean sites within $|\phi| \le 66^{\circ}$ also report sea surface temperature; \textbf{b}), active NOAA Integrated Global Radiosonde Archive (IGRA) radiosonde stations (807 sites; \textbf{c}) and near-real-time International Soil Moisture Network (ISMN) soil-temperature sites matched to the non-glacier T170 land grid (871 sites; \textbf{d}).
Dashed boxes and arrows in \textbf{d} mark the regional zooms in \textbf{e} and \textbf{f}.
\textbf{e}, Regional view of ISMN soil-temperature sites in the United States (800 sites; 91.8\% of the network), showing the contiguous United States (CONUS; 755 sites) alongside insets for Alaska (40 sites) and Hawaii (5 sites).
\textbf{f}, Regional view of ISMN sites across Europe and Central Asia (71 sites; 8.2\%), annotating the six constituent networks: Berlin (23), XMS-CAT (21), WEGENERNET (12), ROMPS (8), FMI (5) and TERENO (2).
In the formal cycling experiments, 10\% of sites in each network are randomly withheld for independent verification.}
\label{si:fig:observation-network}
\end{figure}

\begin{figure}[!htbp]
\centering
\includegraphics[width=\linewidth,height=\textheight,keepaspectratio]{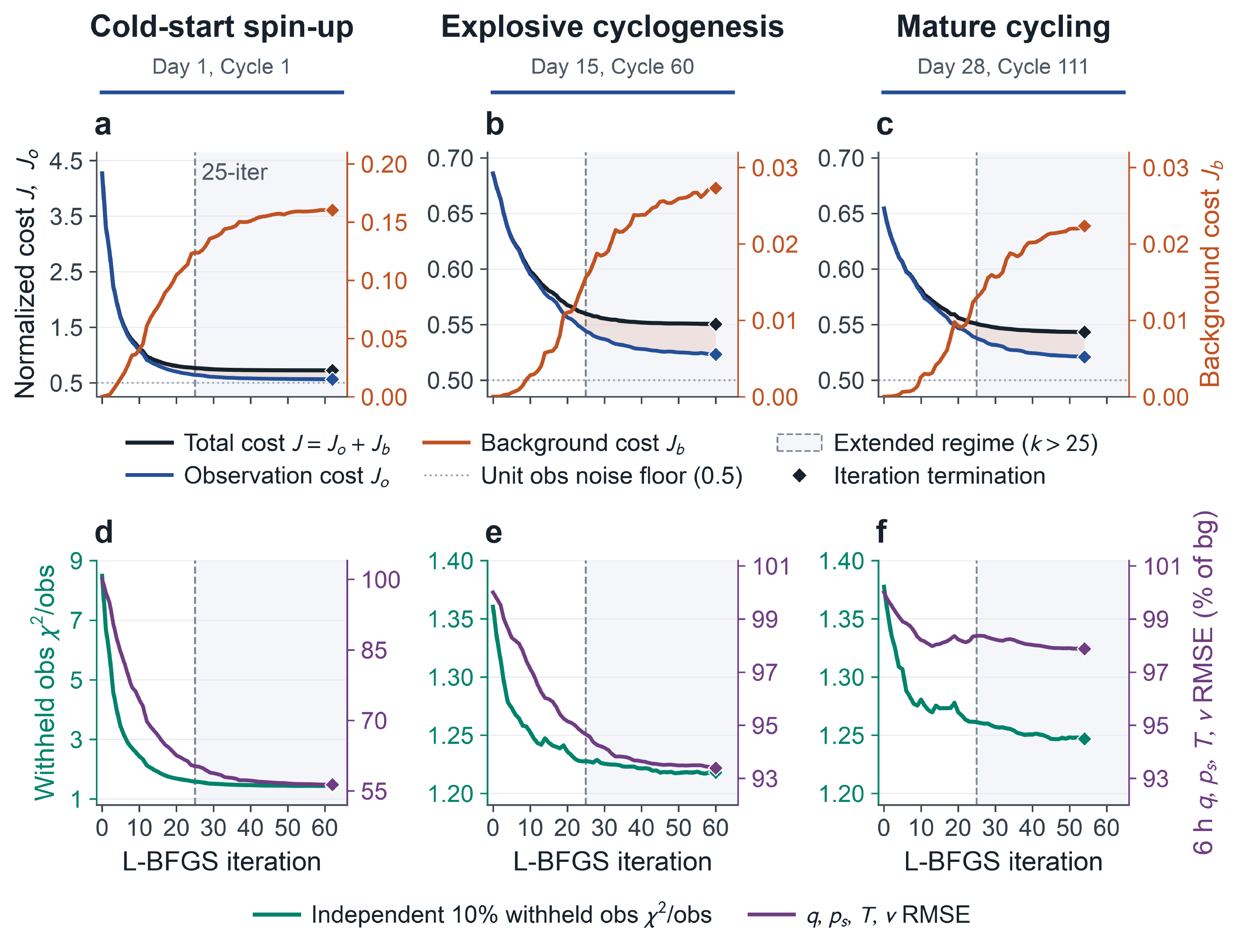}
\caption{\textbf{4D-Var optimization convergence in three selected windows.}
\textbf{a}--\textbf{c}, Normalized total ($J = J_o + J_b$), observation ($J_o$) and background ($J_b$) costs across limited-memory Broyden--Fletcher--Goldfarb--Shanno (L-BFGS) iterations during cold-start spin-up (Day~1, Cycle~1; \textbf{a}), explosive cyclogenesis (Day~15, Cycle~60; \textbf{b}) and mature cycling (Day~28, Cycle~111; \textbf{c}).
\textbf{d}--\textbf{f}, Corresponding fit to the 10\% independent withheld observations ($\chi^2/\text{obs}$) and mean normalized window-end atmospheric RMSE across $q, p_s, T$ and $\mathbf{v}$ (percentage of the background value).
Dashed vertical lines mark the 25-iteration cycling budget, with extended diagnostic iterations ($k > 25$) shaded.}
\label{si:fig:convergence}
\end{figure}

\begin{figure}[!htbp]
\centering
\includegraphics[width=\linewidth,height=\textheight,keepaspectratio]{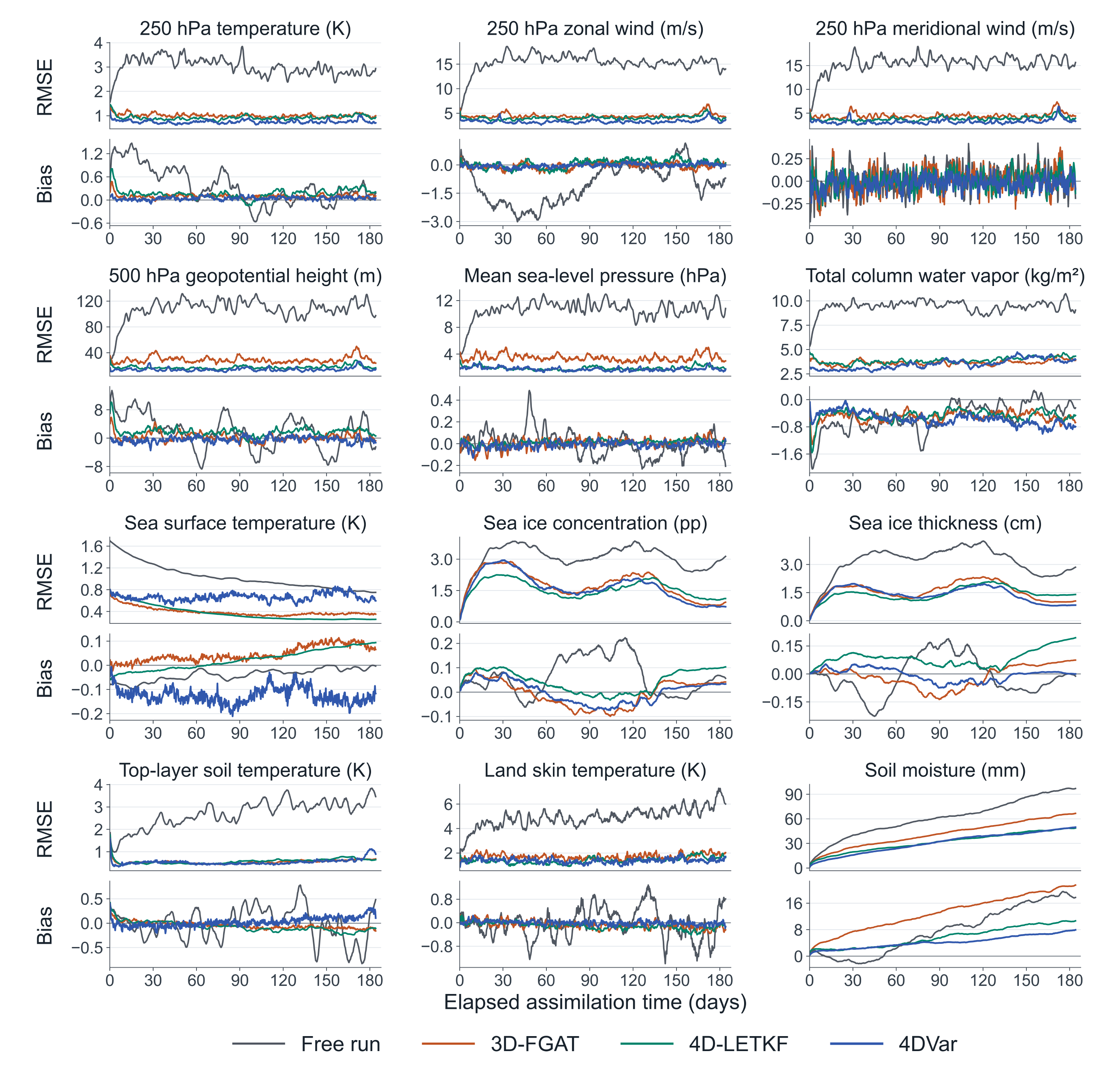}
\caption{\textbf{Window-end errors for additional atmospheric and coupled non-atmospheric variables across the cycling experiment.}
Area-weighted root-mean-square error (RMSE) and signed bias relative to the reference truth are shown across the six-hour assimilation windows for the free run, 3D-FGAT, 4D-LETKF and 4D-Var.
Top two rows: upper-tropospheric fields at 250~hPa (temperature, zonal wind and meridional wind) together with 500-hPa geopotential height, mean sea-level pressure and total column water vapour.
Bottom two rows: coupled non-atmospheric fields over ocean grid cells (sea surface temperature, sea-ice concentration in percentage points (pp) and sea-ice thickness) and land grid cells (top-layer soil temperature, land skin temperature and soil moisture).
Pressure-level scores use the above-ground grid cells common to all methods; sea-ice variables, land skin temperature and soil moisture are not directly assimilated and evolve solely through coupled model dynamics.}
\label{si:fig:window-end-si}
\end{figure}

\begin{figure}[p]
\centering
\includegraphics[width=\linewidth,height=0.74\textheight,keepaspectratio]{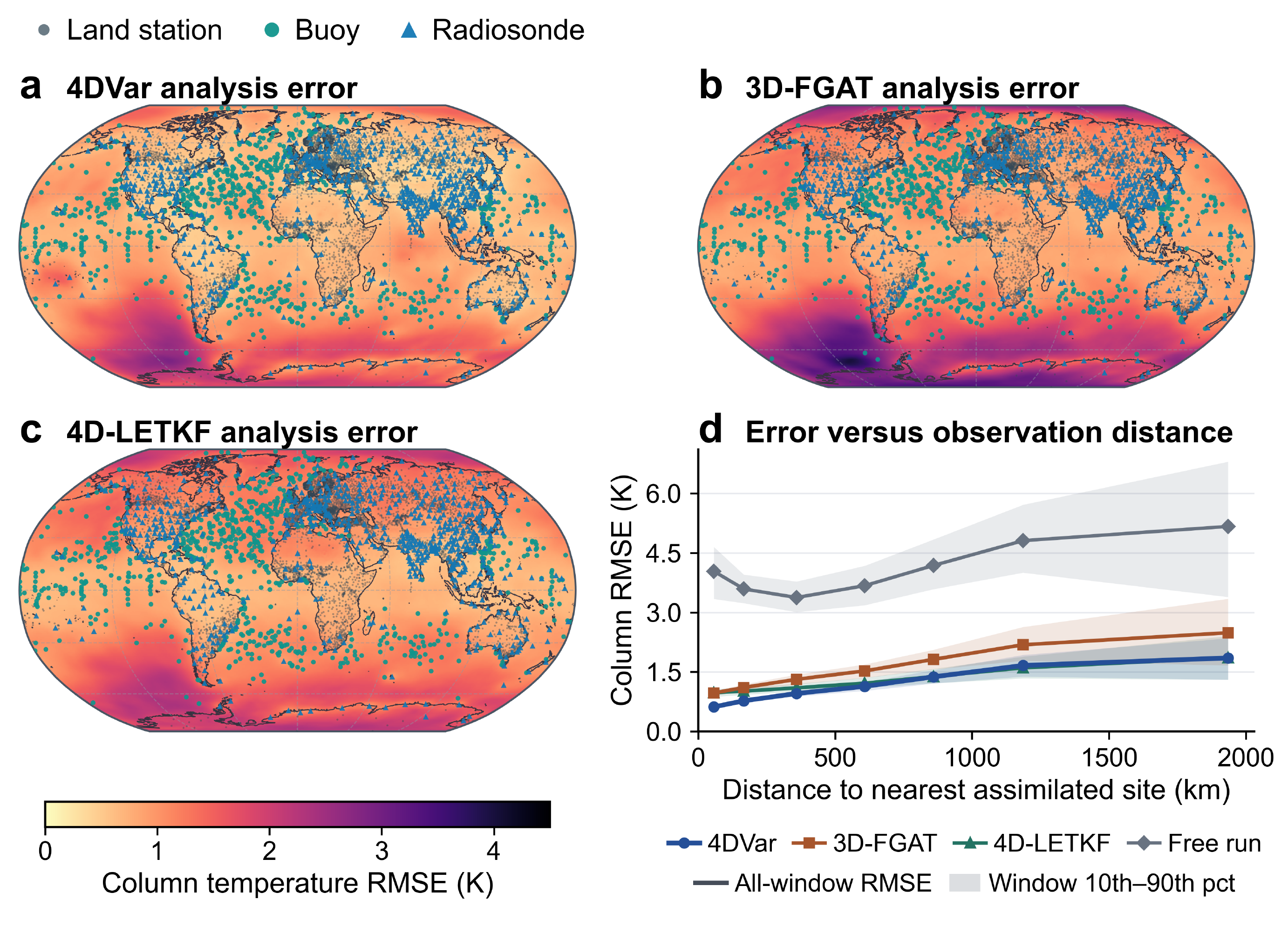}
\caption{\textbf{Temperature analysis error and distance to observations.}
\textbf{a}--\textbf{c}, Global maps of column temperature RMSE for 4D-Var (\textbf{a}), 3D-FGAT (\textbf{b}) and 4D-LETKF (\textbf{c}), overlaid with assimilated land stations, ocean buoys and radiosondes.
\textbf{d}, All-window pooled column temperature RMSE (lines) and the 10th--90th percentile range across windows (shading) as a function of distance to the nearest assimilated site for all four experiments.}
\label{si:fig:distance}
\end{figure}

\begin{figure}[p]
\centering
\includegraphics[width=\linewidth,height=0.74\textheight,keepaspectratio]{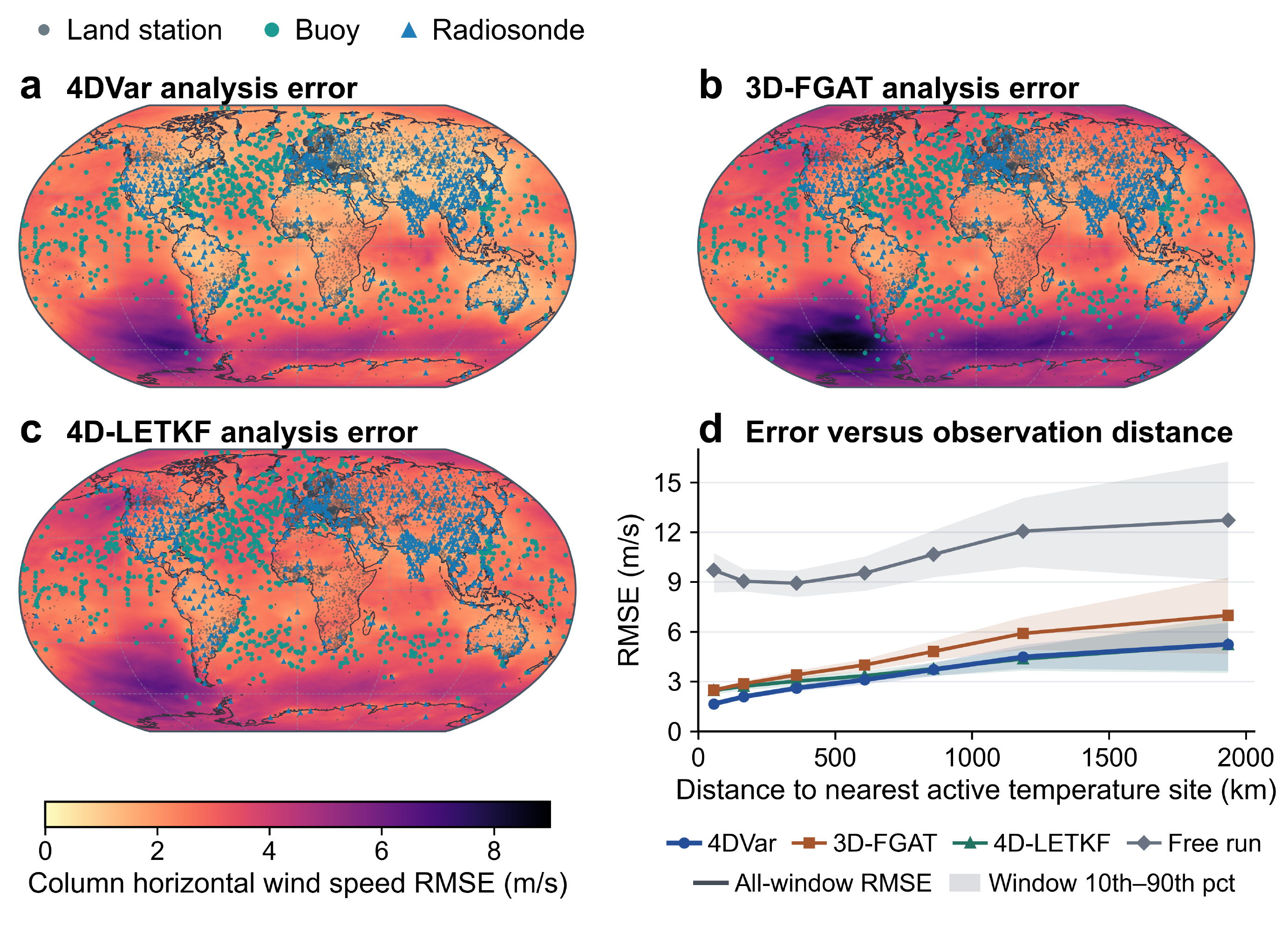}
\caption{\textbf{Horizontal wind speed analysis error and distance to observations.}
\textbf{a}--\textbf{c}, Global RMSE relative to the reference truth for 4D-Var, 3D-FGAT and 4D-LETKF, respectively, across 736 six-hour window ends from 19 August 2020 to 19 February 2021.
The horizontal wind speed is $\sqrt{u^2+v^2}$ at each native model layer, and its squared differences from the reference truth are weighted by $\Delta\sigma$ over the 37 native model layers before pooling across windows. Markers show sites that supplied assimilated temperature observations at one or more window ends.
\textbf{d}, Gaussian-area-weighted pooled RMSE (lines) and the 10th--90th percentile range of individual window RMSEs (shading), including the free run. Distances are great-circle distances to the nearest site with an assimilated air-temperature observation at that window end, as in Supplementary Fig.~\ref{si:fig:distance}. Supplementary Figs.~\ref{si:fig:distance-pressure} and \ref{si:fig:distance-z500} use the same distance reference and statistical summaries.}
\label{si:fig:distance-wind}
\end{figure}

\begin{figure}[p]
\centering
\includegraphics[width=\linewidth,height=0.74\textheight,keepaspectratio]{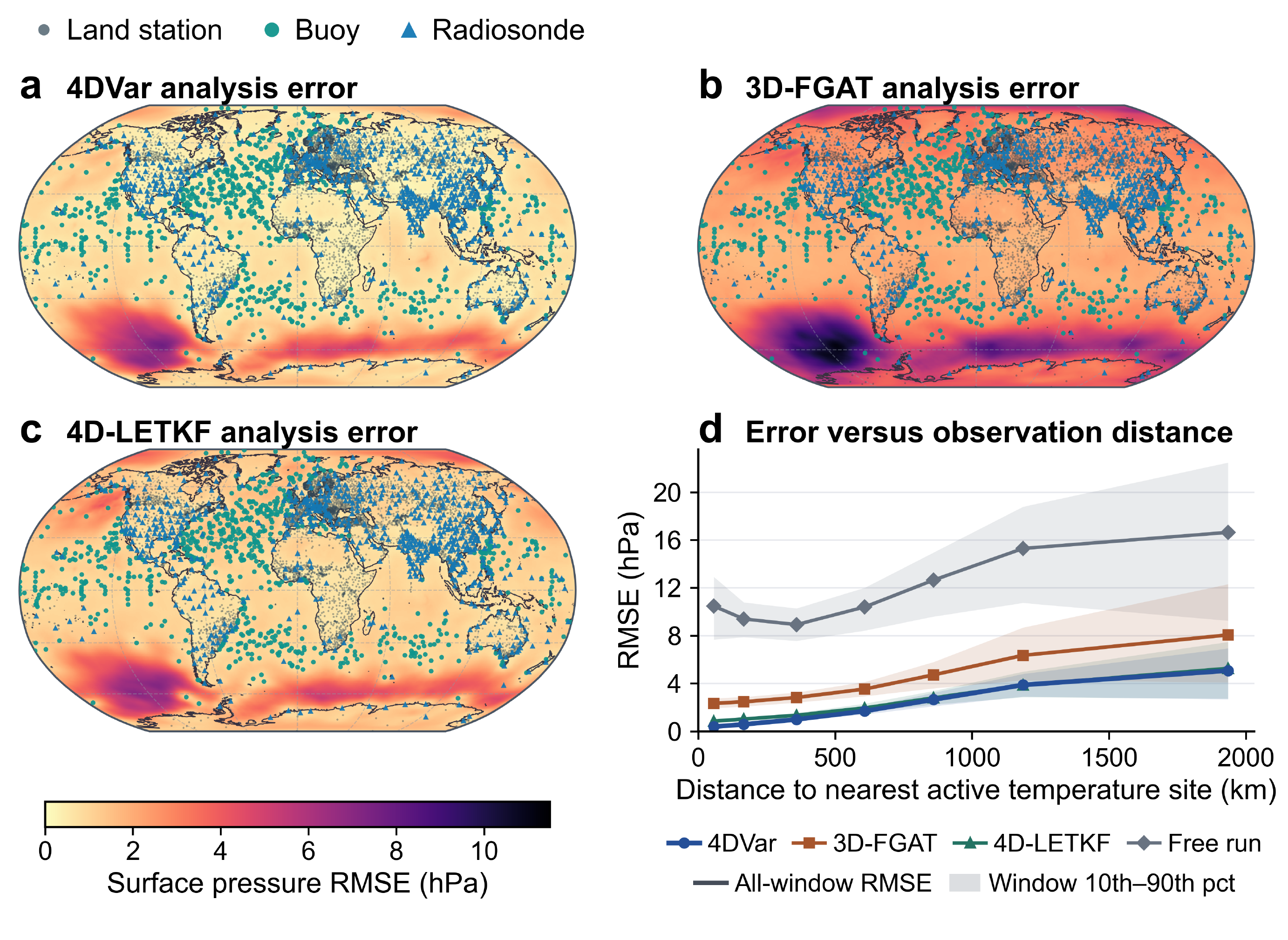}
\caption{\textbf{Surface pressure analysis error and distance to observations.}
Panels and distance bins follow Supplementary Fig.~\ref{si:fig:distance-wind} for the same 736 window ends, using surface pressure at the model terrain.}
\label{si:fig:distance-pressure}
\end{figure}

\begin{figure}[p]
\centering
\includegraphics[width=\linewidth,height=0.74\textheight,keepaspectratio]{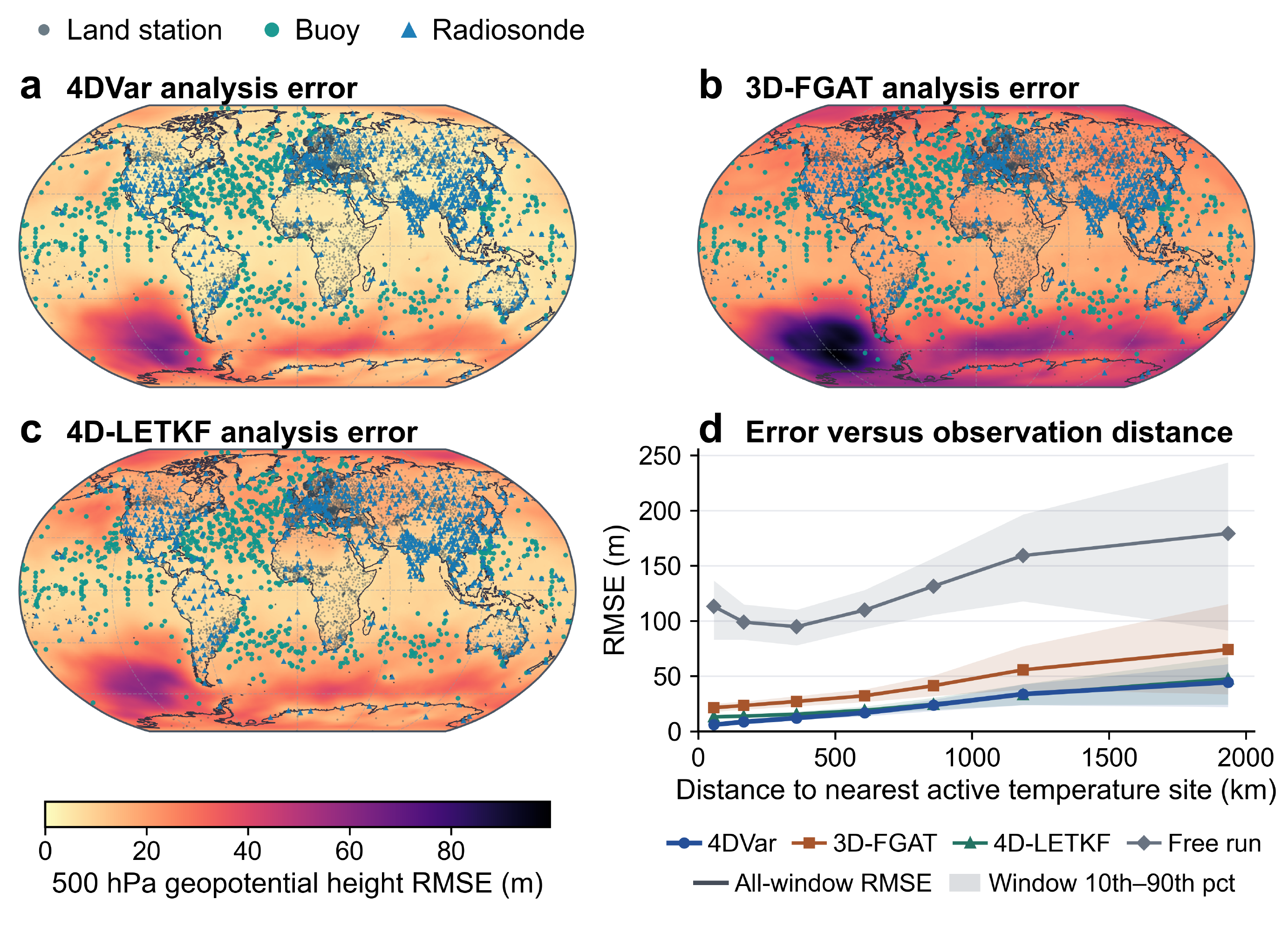}
\caption{\textbf{500-hPa geopotential height analysis error and distance to observations.}
Panels and distance bins follow Supplementary Fig.~\ref{si:fig:distance-wind} for the same 736 window ends. Geopotential height is calculated by hydrostatic integration from the model terrain using virtual temperature and interpolated to 500~hPa in $\ln p$. Scores at each window end use grid cells where 500~hPa lies within the model column in the reference truth and all four experiments.}
\label{si:fig:distance-z500}
\end{figure}

\begin{figure}[p]
\centering
\includegraphics[width=\linewidth,height=0.76\textheight,keepaspectratio]{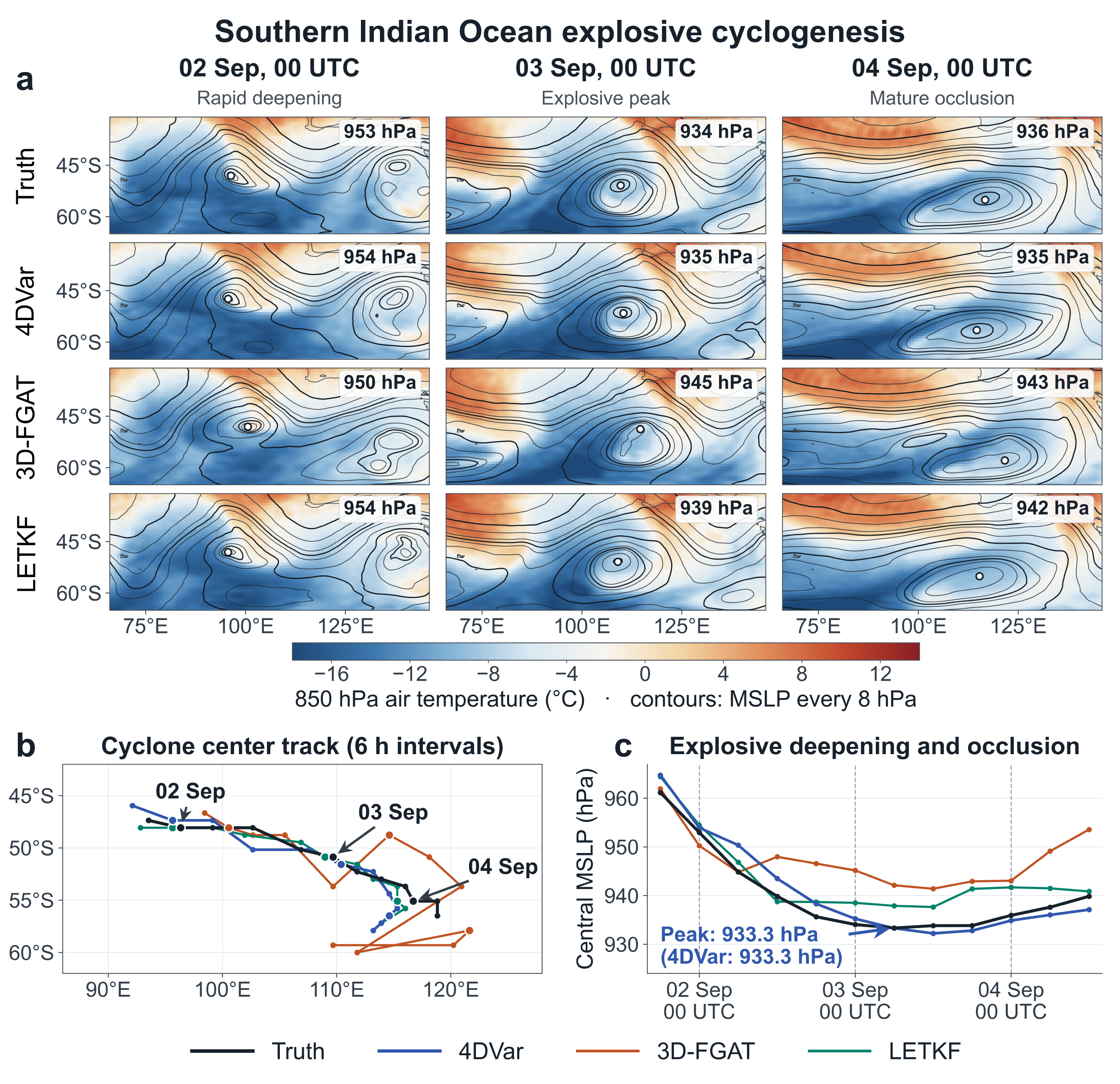}
\caption{\textbf{Reconstruction of simulated Southern Indian Ocean explosive cyclogenesis.}
\textbf{a}, Air temperature at the model level nearest 850~hPa ($\sigma \approx 0.85$; shading) and mean sea-level pressure (MSLP; contours every 8~hPa, with bold contours every 20~hPa from 940 to 1,020~hPa) across rapid-deepening (02~September 2020, 00~UTC), explosive-peak (03~September, 00~UTC) and mature-occlusion (04~September, 00~UTC) stages for reference truth, 4D-Var, 3D-FGAT and 4D-LETKF; white circles mark tracked cyclone centres and inset boxes give central MSLP.
\textbf{b}, Six-hourly cyclone centre tracks from 01~September, 18~UTC to 04~September, 12~UTC (66~h), with larger circles highlighting the three snapshot times in \textbf{a}.
\textbf{c}, Six-hourly evolution of central MSLP across the 66-h life cycle, showing 4D-Var matching the 933.3-hPa reference minimum closely while 3D-FGAT and 4D-LETKF under-deepen the cyclone.}
\label{si:fig:case-cyclone}
\end{figure}

\begin{figure}[p]
\centering
\includegraphics[width=\linewidth,height=0.76\textheight,keepaspectratio]{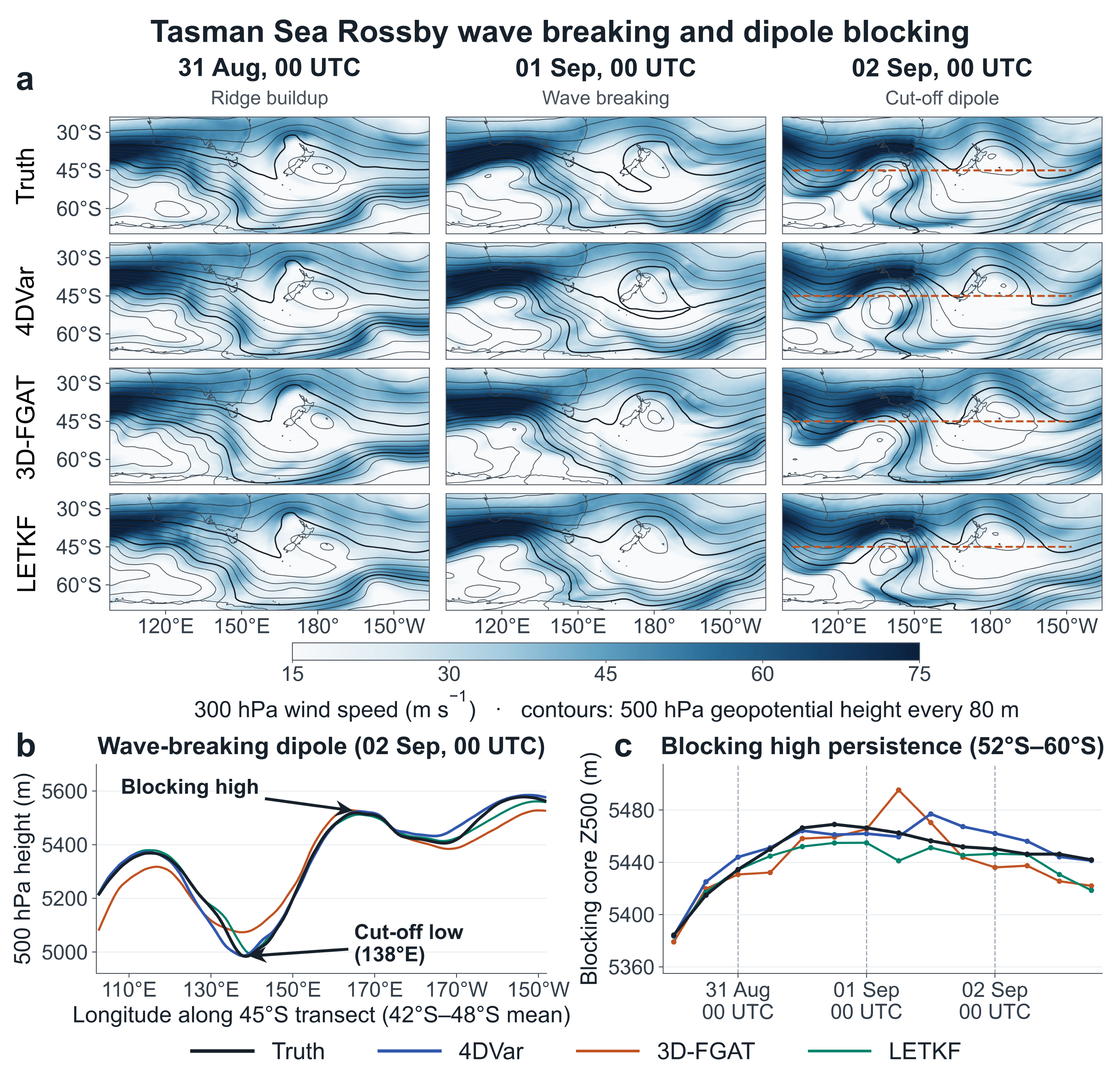}
\caption{\textbf{Reconstruction of simulated Tasman Sea Rossby wave breaking and dipole blocking.}
\textbf{a}, Wind speed at the model level nearest 300~hPa ($\sigma \approx 0.30$; shading) and 500-hPa geopotential height ($Z_{500}$; contours every 80~m, with bold contours at 5,120 and 5,520~m) across ridge-buildup (31~August 2020, 00~UTC), wave-breaking (01~September, 00~UTC) and cut-off dipole (02~September, 00~UTC) stages for reference truth, 4D-Var, 3D-FGAT and 4D-LETKF; dashed lines mark the $45^{\circ}\,\text{S}$ transect at 02~September, 00~UTC.
\textbf{b}, Zonal $Z_{500}$ profile along $45^{\circ}\,\text{S}$ (meridional mean over $42^{\circ}\text{--}48^{\circ}\,\text{S}$) at 02~September, 00~UTC, spanning the cut-off low near $138^{\circ}\,\text{E}$ and the downstream blocking high.
\textbf{c}, Six-hourly evolution of blocking-anticyclone core $Z_{500}$ averaged over $52^{\circ}\text{--}60^{\circ}\,\text{S}$, $168^{\circ}\text{--}184^{\circ}\,\text{E}$ from 30~August, 12~UTC to 02~September, 18~UTC (78~h).}
\label{si:fig:case-blocking}
\end{figure}

\begin{figure}[p]
\centering
\includegraphics[width=\linewidth,height=0.76\textheight,keepaspectratio]{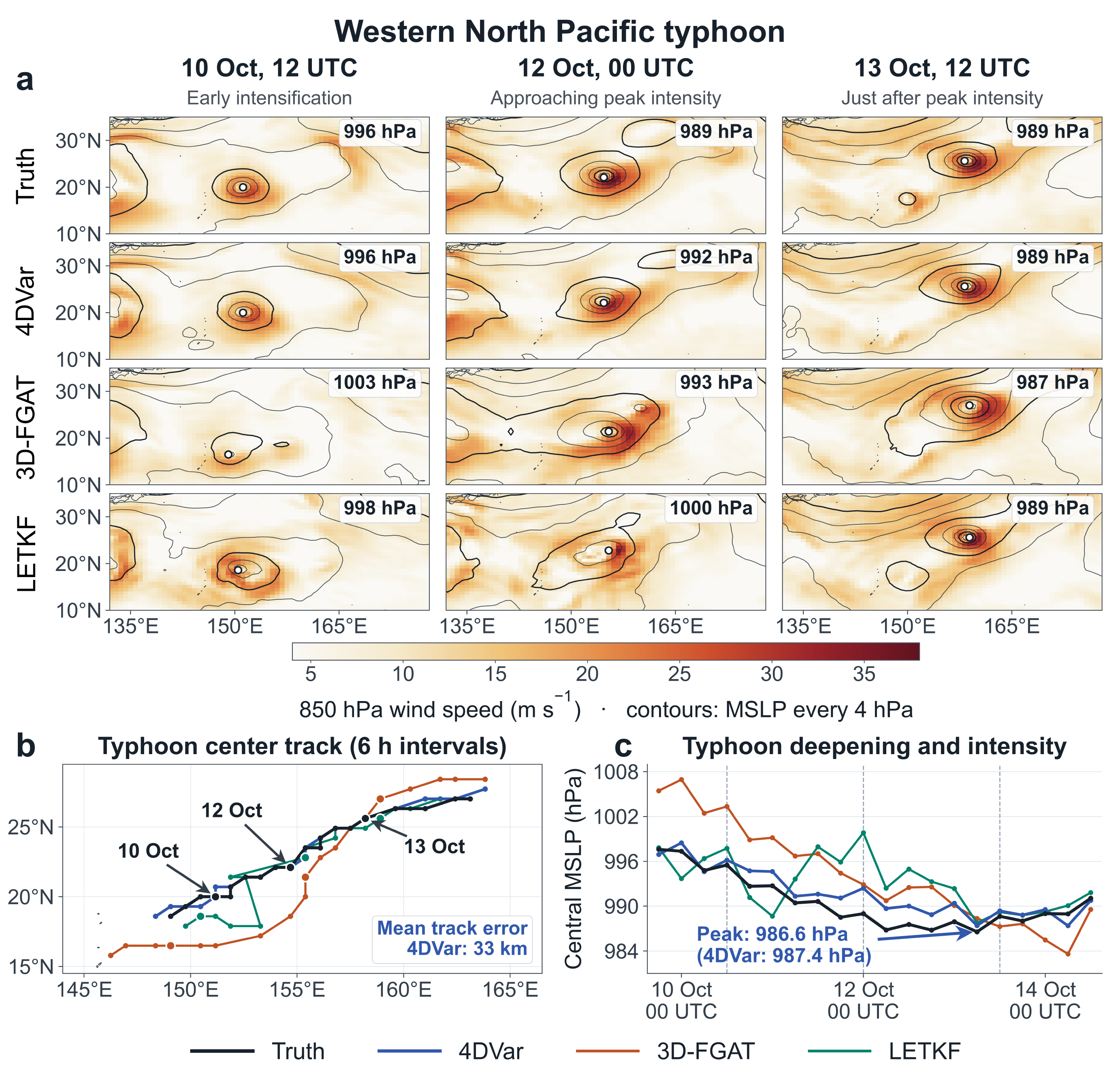}
\caption{\textbf{Reconstruction of a simulated Western North Pacific typhoon.}
\textbf{a}, Wind speed at the model level nearest 850~hPa ($\sigma \approx 0.85$; shading) and mean sea-level pressure (MSLP; contours every 4~hPa, with bold contours every 12~hPa from 984 to 1,020~hPa) for reference truth, 4D-Var, 3D-FGAT and 4D-LETKF.
The snapshots show early intensification (10~October 2020, 12~UTC), the approach to peak intensity (12~October, 00~UTC) and the period just after peak intensity (13~October, 12~UTC).
Peak intensity is defined by the minimum central MSLP in the reference truth.
White circles mark tracked typhoon centres, and inset boxes give central MSLP.
\textbf{b}, Six-hourly typhoon centre tracks from 09~October, 18~UTC to 14~October, 12~UTC (114~h), with larger circles highlighting the three snapshot times in \textbf{a}. The 4D-Var mean track error relative to the reference truth is 33~km.
\textbf{c}, Six-hourly evolution of central MSLP across the 114-h life cycle. At the reference minimum of 986.6~hPa, the 4D-Var central MSLP is 987.4~hPa.}
\label{si:fig:case-typhoon}
\end{figure}

\begin{figure}[p]
\centering
\includegraphics[width=\linewidth,height=0.76\textheight,keepaspectratio]{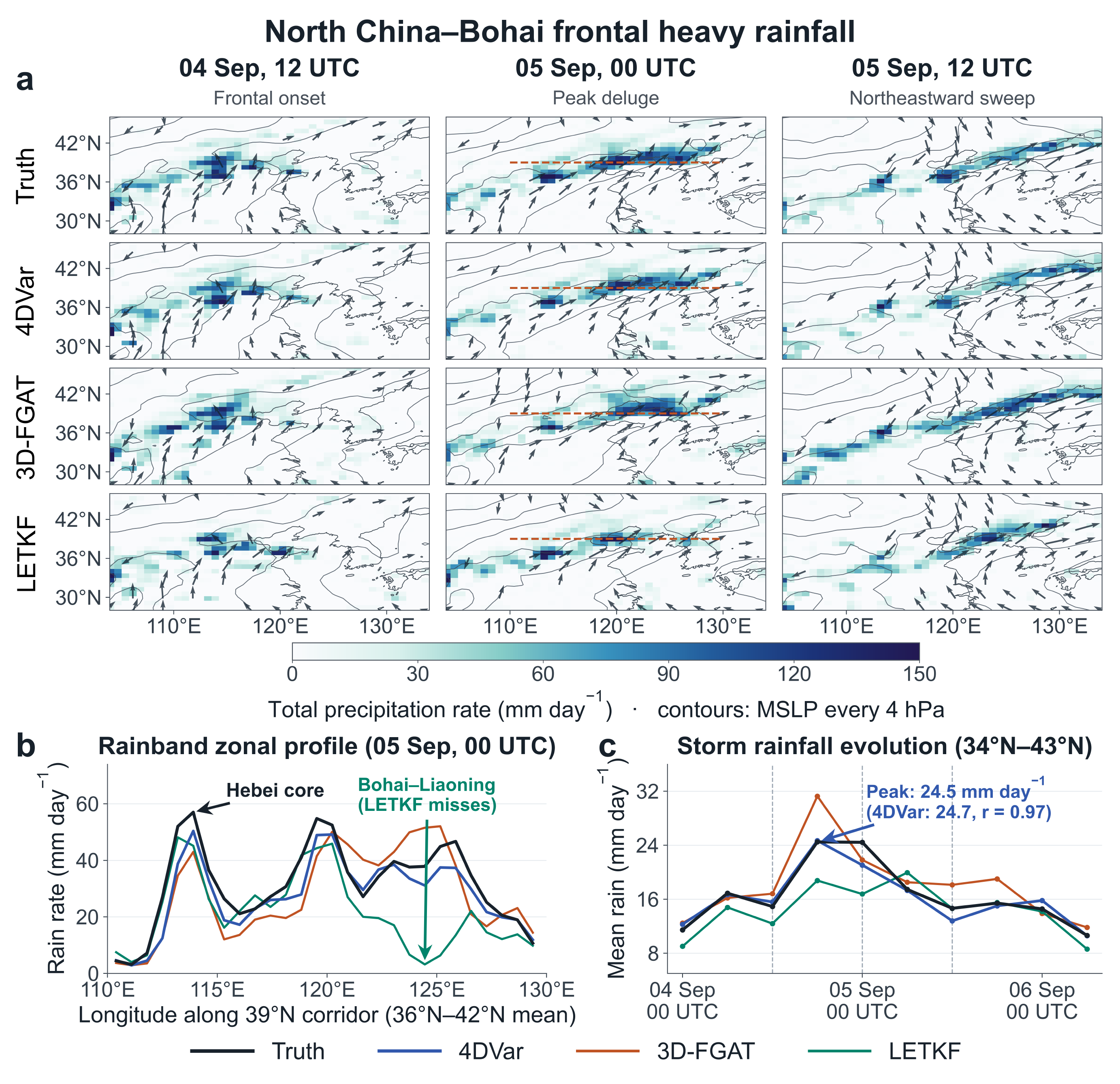}
\caption{\textbf{Reconstruction of simulated North China--Bohai frontal heavy rainfall.}
\textbf{a}, Total precipitation rate ($\text{mm}\,\text{day}^{-1}$; shading, diagnosed from one model step), mean sea-level pressure (MSLP; contours every 4~hPa) and low-level ($\sigma \approx 0.85$) winds exceeding $8\;\text{m}\,\text{s}^{-1}$ (arrows) across frontal-onset (04~September 2020, 12~UTC), peak-deluge (05~September, 00~UTC) and northeastward-sweep (05~September, 12~UTC) stages for reference truth, 4D-Var, 3D-FGAT and 4D-LETKF; dashed lines mark the $39^{\circ}\,\text{N}$ corridor at 05~September, 00~UTC.
\textbf{b}, Zonal precipitation-rate profile along the $39^{\circ}\,\text{N}$ corridor (meridional mean over $36^{\circ}\text{--}42^{\circ}\,\text{N}$) at 05~September, 00~UTC, capturing both the Hebei core and the Bohai--Liaoning rainband (which 4D-LETKF misses).
\textbf{c}, Six-hourly evolution of area-averaged precipitation rate over North China--Bohai ($34^{\circ}\text{--}43^{\circ}\,\text{N}$, $111^{\circ}\text{--}128^{\circ}\,\text{E}$) from 04~September, 00~UTC to 06~September, 06~UTC (54~h), with 4D-Var matching the peak regional rainfall ($24.7$ versus $24.5\;\text{mm}\,\text{day}^{-1}$ in reference truth; spatial correlation $r = 0.97$).}
\label{si:fig:case-heavy-rain}
\end{figure}

\begin{figure}[p]
\centering
\includegraphics[width=\linewidth,height=\textheight,keepaspectratio]{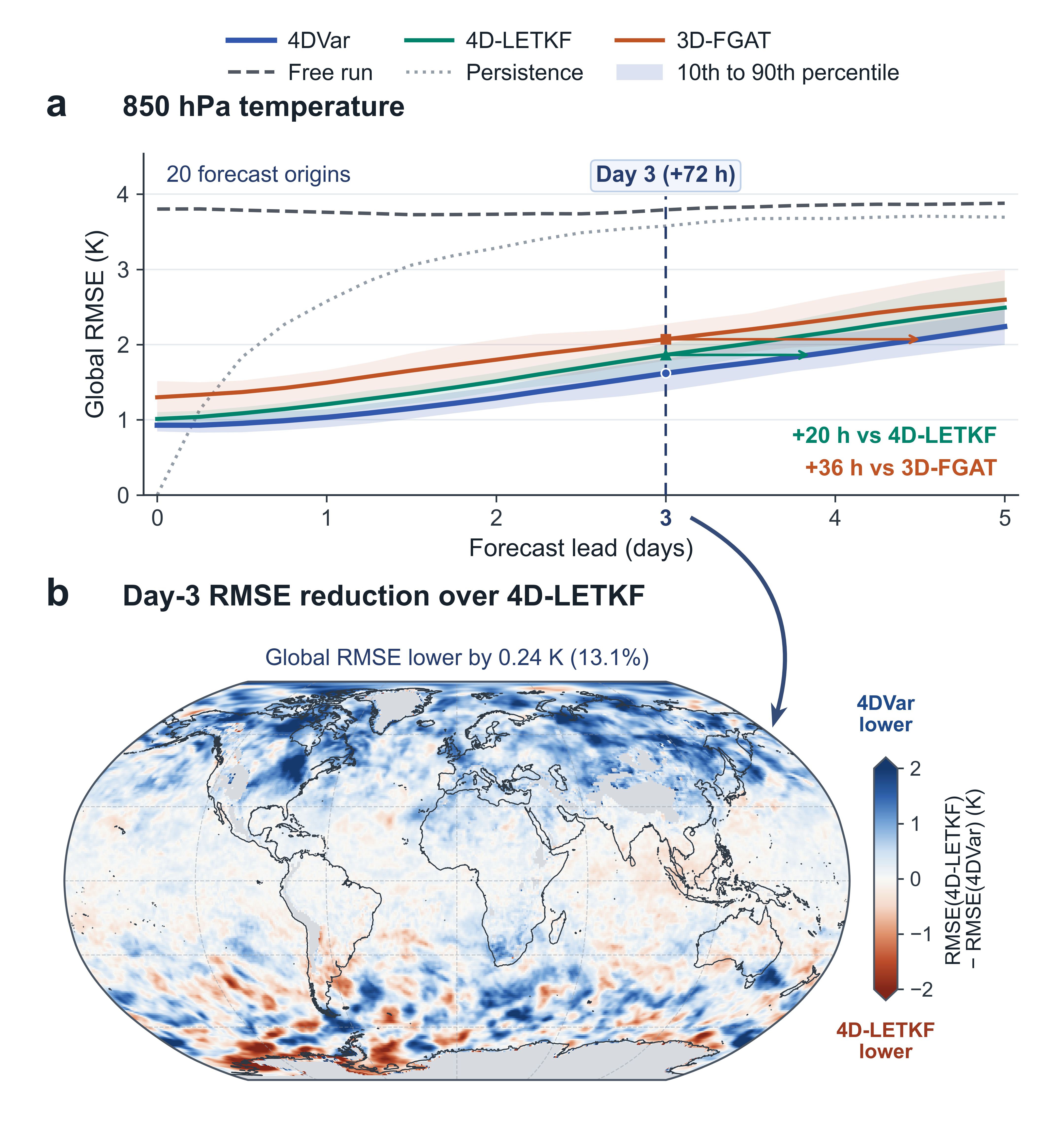}
\caption{\textbf{Medium-range forecast skill for 850-hPa temperature.}
\textbf{a}, Global area-weighted RMSE verified every 6~h against the reference truth for the same 20 forecast origins as in Fig.~\ref{fig:forecast-skill}. At each lead time, lines show the square root of the mean of squared RMSEs across origins, and shading spans the 10th--90th percentiles for the three assimilation methods. Persistence holds the reference field fixed at initialization. Arrows show the additional lead time before the 4D-Var curve reaches each baseline's 72-h RMSE, estimated by linear interpolation. Pressure-level verification uses grid cells valid in all forecasts and the reference truth.
\textbf{b}, Day-3 difference between the 4D-LETKF and 4D-Var RMSEs at each grid cell, calculated by pooling squared errors across the matched forecast origins and taking the square root for each method before subtraction. Blue indicates lower 4D-Var error and orange indicates lower 4D-LETKF error. Grey marks cells with no valid 850-hPa verification. The annotation above the map gives the reduction in the pooled global RMSE.}
\label{si:fig:forecast-t850}
\end{figure}

\begin{figure}[p]
\centering
\includegraphics[width=\linewidth,height=\textheight,keepaspectratio]{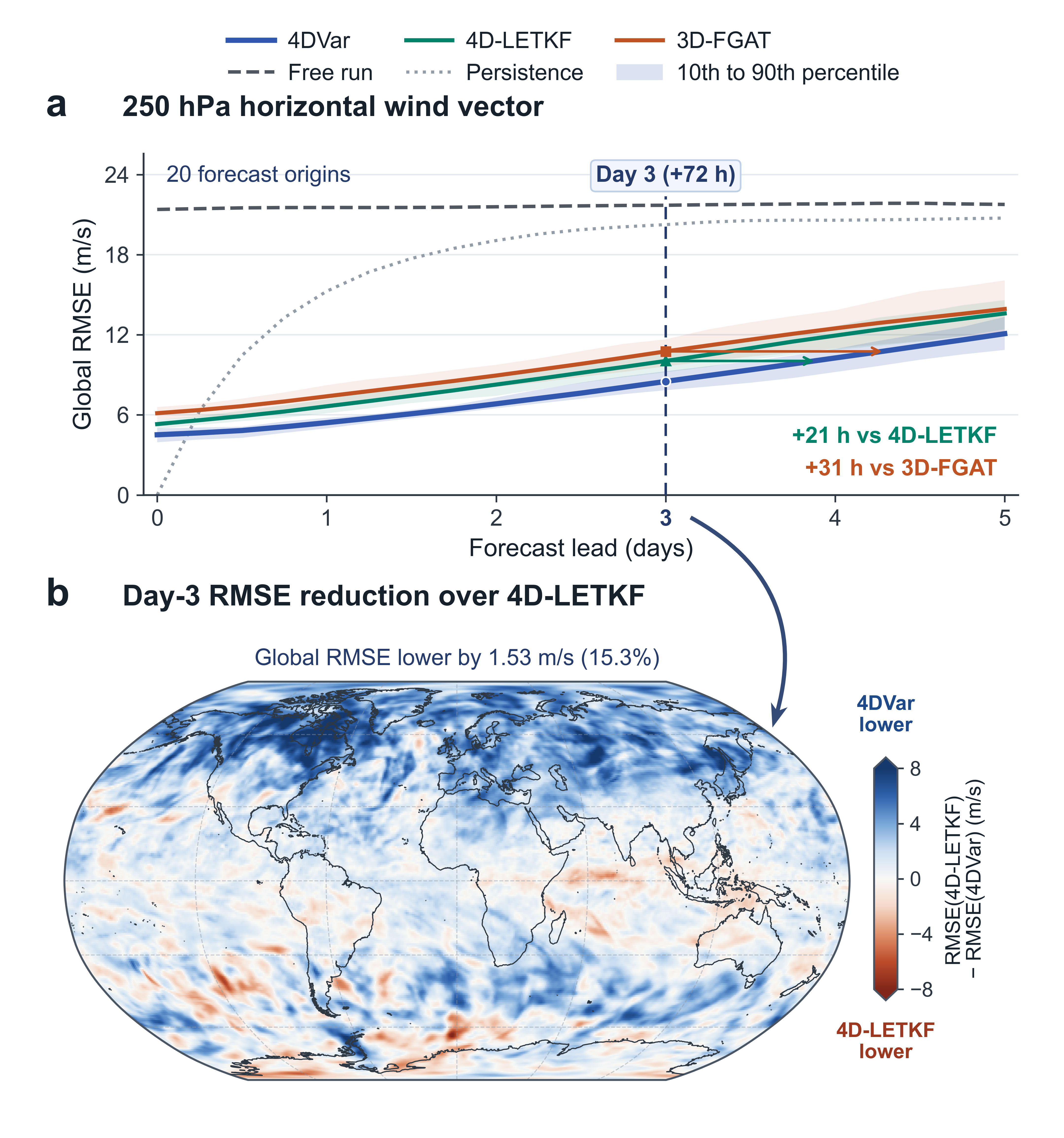}
\caption{\textbf{Medium-range forecast skill for the 250-hPa horizontal wind vector.}
\textbf{a}, Global area-weighted RMSE across the 20 forecast origins, following Supplementary Fig.~\ref{si:fig:forecast-t850}. The wind-vector score sums squared zonal and meridional wind errors before area averaging and taking the square root. Shading spans the 10th--90th percentiles across origins, and arrows show the additional lead time before 4D-Var reaches each baseline's 72-h RMSE.
\textbf{b}, Day-3 grid-point RMSE difference for the horizontal wind vector, computed as 4D-LETKF minus 4D-Var with the same pooling and sign convention as in Supplementary Fig.~\ref{si:fig:forecast-t850}.}
\label{si:fig:forecast-w250}
\end{figure}

\begin{figure}[p]
\centering
\includegraphics[width=\linewidth,height=\textheight,keepaspectratio]{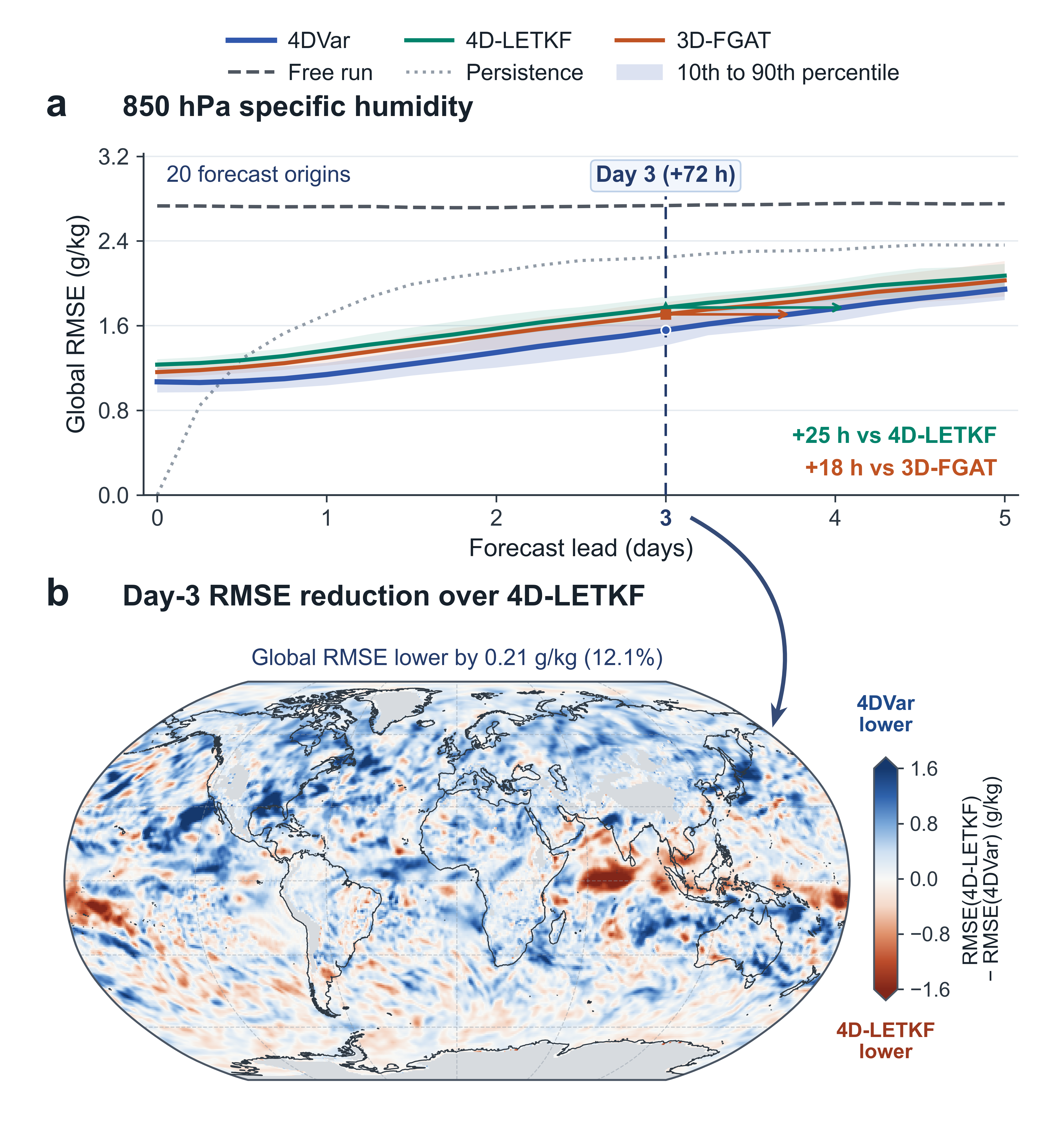}
\caption{\textbf{Medium-range forecast skill for 850-hPa specific humidity.}
\textbf{a}, Global area-weighted RMSE across the 20 forecast origins, following Supplementary Fig.~\ref{si:fig:forecast-t850}. Shading spans the 10th--90th percentiles across origins, and arrows show the additional lead time before 4D-Var reaches each baseline's 72-h RMSE.
\textbf{b}, Day-3 grid-point RMSE difference for specific humidity, computed as 4D-LETKF minus 4D-Var. Grey marks cells with no valid 850-hPa verification.}
\label{si:fig:forecast-q850}
\end{figure}

\begin{figure}[p]
\centering
\includegraphics[width=\linewidth,height=\textheight,keepaspectratio]{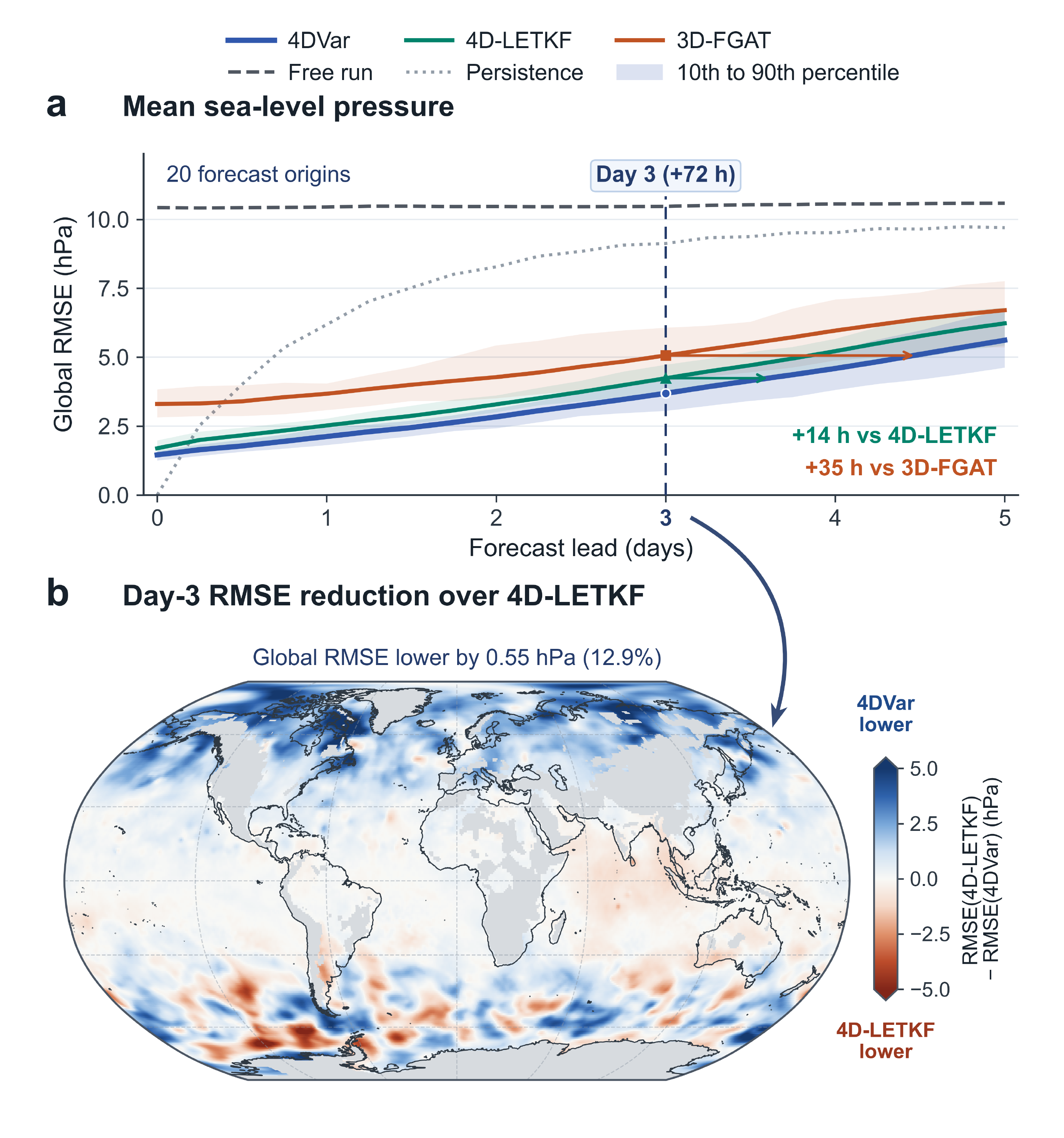}
\caption{\textbf{Medium-range forecast skill for mean sea-level pressure.}
\textbf{a}, Global area-weighted RMSE across the 20 forecast origins, following Supplementary Fig.~\ref{si:fig:forecast-t850}. Verification is restricted to grid cells with model terrain at or below 500~m. Shading spans the 10th--90th percentiles across origins, and arrows show the additional lead time before 4D-Var reaches each baseline's 72-h RMSE.
\textbf{b}, Day-3 grid-point RMSE difference for mean sea-level pressure, computed as 4D-LETKF minus 4D-Var. Grey marks grid cells where model terrain exceeds 500~m.}
\label{si:fig:forecast-mslp}
\end{figure}

\clearpage
\stopsupplementarycontents

\end{document}